\documentclass[a4paper,11pt]{article}
\usepackage{jheppub}
\makeatletter
\renewcommand{\@fpheader}{\phantom{Prepared for submission to JHEP}}
\makeatother
\usepackage{tikz}
\usepackage{subcaption}
\usepackage{comment}
\usepackage{mathtools}
\usepackage{upgreek}
\usetikzlibrary{arrows.meta}
\usetikzlibrary{decorations.pathreplacing}
\usepackage{mathrsfs,bm}
\usepackage{pgfplots}
\pgfplotsset{compat=1.17}
\usetikzlibrary{patterns}
\usetikzlibrary{decorations.pathreplacing}
\usetikzlibrary{shadows.blur}
\usetikzlibrary{intersections}\usepackage{amsmath,amssymb}
\definecolor{lineA}{RGB}{60,60,70}
\definecolor{lineB}{RGB}{185,30,45}
\definecolor{tcol}{RGB}{35,85,175}
\usepackage[T1]{fontenc} %
\usepackage{braket}
\def\Tr{\mathrm{Tr}}
\def\tr{\mathrm{tr}}

\def\be{\begin{equation}}
\def\ee{\end{equation}}

\def\la{\langle}
\def\hat{\widehat}
\usepackage{xcolor}
\newcommand{\R}{\mathbb{R}}

\newcommand{\cQ}{\mathcal{Q}}
\newcommand{\cP}{\mathcal{P}}
\newcommand{\RR}{\text{R}}
\newcommand{\NS}{\text{NS}}

\renewcommand{\d}{\mathrm{d}}
\renewcommand{\i}{\mathrm{i}}

\newcommand{\C}{\mathbb{C}}
\newcommand{\X}{\mathfrak{X}}
\newcommand{\Z}{\mathbb{Z}}

\newcommand{\cN}{\mathcal{N}}
\newcommand{\cA}{\mathcal{A}}
\newcommand{\cB}{\mathcal{B}}
\newcommand{\cD}{\mathcal{D}}
\newcommand{\cJ}{\mathcal{J}}

\newcommand{\cF}{\mathcal{F}}
\newcommand{\cW}{\mathcal{W}}

\newcommand{\fF}{\mathscr{F}}
\newcommand{\fB}{\mathscr{B}}
\newcommand{\fO}{\mathscr{O}}
\newcommand{\sfQ}{\mathsf{Q}}
\newcommand{\sfP}{\mathsf{P}}

\newcommand{\sfD}{\mathsf{D}}
\newcommand{\sfH}{\mathsf{H}}

\newcommand{\sfN}{\mathsf{N}}
\newcommand{\sfL}{\mathsf{L}}

\newcommand{\sfE}{\mathsf{E}}
\newcommand{\sfS}{\mathsf{S}}
\newcommand{\sfM}{\mathsf{M}}
\newcommand{\sfK}{\mathsf{K}}
\newcommand{\Dir}{\mathrm{Dir}}
\newcommand{\Neu}{\mathrm{Neu}}
\newcommand{\sfKK}{\mathsf{K}^+}
\newcommand{\sfT}{\mathsf{T}}

\newcommand{\sS}{\mathscr{S}}
\newcommand{\DIF}{\Delta I_{\mathscr{F}}}
\newcommand{\DIB}{\Delta I_{\mathscr{B}}}
\newcommand{\DIFn}{\Delta I_{n,\mathscr{F}}}
\newcommand{\DIBn}{\Delta I_{n,\mathscr{B}}}

\usepackage{amsthm}

\theoremstyle{definition}

\theoremstyle{remark}

\renewcommand{\Re}{\operatorname{Re}}
\renewcommand{\Im}{\operatorname{Im}}
\newcommand{\bc}{\mathrm{bc}}

\title{\boldmath\scalebox{0.95}{Disjoint-Interval Entanglement in the Compact Boson}}

\author{Clay Córdova,}
\author{Taeyeon Kim, and}
\author{Badis Labbedi}

\affiliation{Leinweber Institute for Theoretical Physics \& Enrico Fermi Institute, University of Chicago, Chicago, Illinois 60637, USA}

\emailAdd{clayc@uchicago.edu}
\emailAdd{taeyeonkim@uchicago.edu}
\emailAdd{badis@uchicago.edu}

\abstract{Entanglement of disconnected regions in the $(1+1)$-dimensional compact boson probes its momentum and winding sectors. We determine the vacuum mutual information of two intervals exactly for arbitrary cross ratio at squared radius $\eta=2$, with the self-dual point normalized to $\eta=1$. This theory is dual to a Dirac fermion with gauged fermion parity and describes the continuum limit of the critical XX spin chain. We derive the result directly from the reduced state using folding, fermionic triality, and an entropic certainty relation, and independently by analytic continuation of replica moments. More generally, we construct reduced density matrices on the modified Villain lattice with Dirichlet and Neumann entangling cuts exchanged by T-duality. This construction retains the compact sectors explicitly and reproduces the known integer R\'enyi entropies for any number of disjoint intervals. We also develop a large-radius expansion about the noncompact theory and obtain a one-dimensional integral for the quadratic variation of the two-interval mutual information in $\log\eta$ about the self-dual point.}

\begin{document}
\maketitle
\flushbottom

\section{Introduction}\label{sec:Intro}

Entanglement provides a probe of quantum field theory that is sensitive both to local dynamics and to the global organization of its degrees of freedom. Even in the vacuum, the correlations between spatial regions contain universal information about the theory. Applications include entropic descriptions of renormalization group irreversibility \cite{Casini:2004bw}, diagnostics of topological order \cite{Kitaev:2005dm,Levin:2005mit}, and geometric descriptions of entropy in theories with semiclassical gravitational duals \cite{Ryu:2006bv}. See \cite{Arxiv09054013,Arxiv09052562,Arxiv220113310} for reviews. In this work we study the compact boson in $1+1$ dimensions. Our main interest is the information carried by its compact sectors, which becomes visible in the entanglement of disconnected regions.

To set the stage, consider a spatial region $A$ and its complement $A^c$. With an ultraviolet regulator and a prescription for dividing the degrees of freedom at their boundary, restriction of the vacuum defines a normalized reduced density matrix $\rho_A$. Its von Neumann and R\'enyi entropies are
\begin{equation}\label{eq:introEntropyDefinitions}
 S(A)=-\Tr(\rho_A\log\rho_A)\,,\qquad
 S_n(A)=\frac{1}{1-n}\log\Tr\,\rho_A^n\,,\qquad
 S(A)=\lim_{n\to1}S_n(A)\,.
\end{equation}
Here $n>0$, with $n\ne1$ in the middle expression, and logarithms are natural. Since the vacuum is pure, these quantities characterize entanglement between $A$ and $A^c$. Varying $n$ probes different parts of the spectrum of $\rho_A$ \cite{Li:2008EntanglementSpectrum,Calabrese:2008EntanglementSpectrum}. Integer moments are also accessible experimentally, through interference of copies of a state or randomized measurements \cite{Arxiv150901160,Arxiv180605747}.

In a continuum theory, entanglement entropy is ultraviolet divergent because of correlations across the entangling surface \cite{Srednicki:1993im}. Nevertheless, its dependence on macroscopic scales can be universal. For the vacuum of a two-dimensional conformal field theory (CFT) on the infinite line, the entropy of an interval of length $\ell$ is \cite{Holzhey:1994we,Calabrese:2004eu}
\begin{equation}\label{eq:introSingleInterval}
 S_n([0,\ell])=\frac{c}{6}\left(1+\frac{1}{n}\right)
 \log\frac{\ell}{\epsilon}+b_n+o(1)\,.
\end{equation}
We assume equal left- and right-moving central charges, denoted by $c$, and $\epsilon$ is a short-distance cutoff. The constant $b_n$ depends on the regulator and boundary prescription; $o(1)$ vanishes as $\epsilon/\ell\to0$. Thus the universal length dependence measures the central charge, but cannot distinguish CFTs with the same $c$.

Disconnected regions provide more detailed probes. For two separated intervals $A_1$ and $A_2$, the mutual information is
\begin{equation}\label{eq:introMutualInformation}
 I(A_1:A_2)=S(A_1)+S(A_2)-S(A_1\cup A_2)\,.
\end{equation}
The endpoint divergences cancel, giving a finite continuum observable for a specified choice of regional operator algebras. Mutual information measures total correlations, both classical and quantum, and bounds connected correlators of bounded operators in the two regions \cite{Wolf:2008MutualInformation}. Replacing $S$ with $S_n$ defines the R\'enyi combination $I_n$, which need not share the general positivity properties of $I$.

The standard calculation of integer moments uses the replica construction \cite{Calabrese:2004eu,Arxiv08084094}. For integer $n\ge2$, one sews $n$ copies of the Euclidean path integral cyclically along $A$. If $Z_n(A)$ is the resulting partition function and $Z_1$ the unreplicated one, with the same regulator, then $\Tr\,\rho_A^n=Z_n(A)/Z_1^n$. In two dimensions this sewing is implemented by twist operators at the endpoints, with conformal weights $h_n=\bar h_n=c(n-n^{-1})/24$. A single interval gives a two-point function fixed by conformal symmetry. Two intervals require a four-point function whose operator product expansion probes the spectrum and operator product coefficients of the theory \cite{Calabrese:2009ez,Calabrese:2010he}. For $k$ intervals, the replica surface has genus $g=(n-1)(k-1)$ \cite{Coser:2013qda}. Vacuum entanglement therefore accesses partition functions on nontrivial topology.

The compact boson is a useful setting in which to understand this additional information. It describes a continuous family of $c=1$ CFTs and the low-energy physics of Luttinger liquids, including critical spin chains. Varying the radius changes the momentum and winding spectrum while preserving the central charge. Disjoint-interval mutual information detects this variation \cite{Furukawa:2008uk}. Although the action is quadratic, the compact sectors contain information absent from a calculation using only noncompact Gaussian oscillators.\footnote{Related winding sums and relations between compact and noncompact reduced states also arise in disk entanglement for three-dimensional Maxwell theory \cite{Arxiv13104886}.}

The compact-boson R\'enyi entropies are known for all integer $n\ge2$ in terms of higher-genus theta functions, for two \cite{Furukawa:2008uk,Calabrese:2009ez} and multiple intervals \cite{Coser:2013qda}. Exact Coulomb-gas representations of related Ising and Dirac replica partition functions have also been obtained \cite{Grava:2021yjp}. Extracting the von Neumann entropy is more difficult because the genus, and hence the dimension of the theta function, changes with $n$. Analytic answers are available in the decompactification limit and the leading long-distance expansion \cite{Calabrese:2009ez,Calabrese:2010he}. Beyond these regimes, direct lattice calculations \cite{Arxiv11033166}, conformal-block approximations \cite{Arxiv180505975}, and reconstruction from integer moments \cite{DeNobili:2015dla,DHoker:2020bcv} provide complementary approaches. Recent stabilized analytic-continuation methods \cite{Arxiv251102912} have also been applied to compact-boson mutual information \cite{Raj:2026Renyi}.

A different approach starts directly from the reduced state. Exact continuum calculations are possible for the massless Dirac fermion \cite{Casini:2005rm,Casini:2009Multicomponent} and the chiral current algebra \cite{Arias:2018tmw}; the latter also determines an exact mutual-information difference between a pair of scalars and a Maxwell field in four dimensions \cite{Arxiv251104742}. More generally, modular flow has been used to resum contributions to the long-distance expansion of mutual information \cite{Arxiv240901406,Arxiv260419860}. A recent construction combines sewing of the density matrix with modular response to derive this expansion to all orders without replica continuation \cite{Arxiv261103630}. Our aim is to obtain exact von Neumann entropies and perturbative expansions at finite separation by retaining the compact sectors directly in the reduced state.

A further lesson is that disconnected-region entropy depends on the global definition of the theory. Bosonization must account for fermion parity and the spin structures summed over on the replica surface \cite{Headrick:2012fk,Coser:2015dvp}, as illustrated also by two-interval calculations in the massless Thirring model \cite{Arxiv230911889}. On the lattice, the Jordan--Wigner transformation introduces a string through the gap between separated blocks \cite{Fagotti:2010yr,Fagotti:2011ij}. The operator algebra assigned to a disconnected region is therefore essential. Changes in mutual information under restriction of this algebra measure correlations carried by charged operators and their neutral products across the intervals \cite{Casini:2019kex}. Recent replica calculations express these entropic order parameters through averages of twisted partition functions \cite{Shachar:2026mjv}, while related second-R\'enyi observables with symmetry lines probe defect spectra and anomalies \cite{Umasankar:2026xow}. Charge-sensitive replica moments also resolve entanglement into symmetry sectors for two and multiple intervals \cite{Arxiv220601534,Arxiv231014186}.

Finally, the reduced state depends on a prescription at the entangling cuts. Constraints can obstruct a naive tensor product of regional Hilbert spaces \cite{Casini:2013rba}. In CFT, boundary conditions and factorization maps make this choice explicit \cite{Ohmori:2014eia,Arxiv191211201}. For the compact boson, these choices affect boundary contributions to the entropy \cite{Michel:2016fex} and organize the entanglement spectrum and its charge resolution \cite{Cardy:2016fqc,Arxiv200414370,DiGiulio:2022jjd}.\footnote{For related compact-boson calculations with physical Dirichlet and Neumann boundaries, see \cite{Arxiv230800614}. More general changes of absolute entropies under duality are discussed in \cite{Arxiv161105920}.} Our analysis starts from the modified Villain lattice \cite{Fazza:2022fss}, where the compact sectors and T-duality are explicit. Constructing the regional states in this description recovers known replica results and gives new von Neumann entropies. We now summarize these results and fix our conventions.

\subsection{Summary of results}\label{sec:summary}

We study the vacuum entanglement of the compact boson with Euclidean action
\begin{equation}\label{eq:introBosonAction}
 S=\frac{\eta}{4\pi}\int d^2x\,(\partial\phi)^2\,,\qquad
 \phi\sim\phi+2\pi\,,\qquad \eta>0\,.
\end{equation}
Here $\eta$ is the squared compactification radius in our normalization. T-duality acts as $\eta\mapsto\eta^{-1}$, exchanging momentum and winding, and $\eta=1$ is the self-dual point. The lattice coupling used in Section~\ref{sec:2} is $J=\eta/(2\pi)$.

For two disjoint intervals $A_1=[u_1,v_1]$ and $A_2=[u_2,v_2]$ in the vacuum on the infinite line, with $u_1<v_1<u_2<v_2$, we write the mutual information as 
\begin{equation}
\begin{gathered}
    I(A_1:A_2)=-\frac{1}{3}\log(1-\X)+f(\eta,\X)\, ,\\[.5em]
\X=\frac{(v_1-u_1)(v_2-u_2)}{(u_2-u_1)(v_2-v_1)}\, ,\qquad 0<\X<1\, .
\end{gathered}
\end{equation}
The first term is the mutual information of a free Dirac fermion \cite{Casini:2005rm}. The function $f$ carries all the radius dependence. It obeys $f(\eta,\X)=f(\eta^{-1},\X)$ and $f(\eta,\X)=f(\eta,1-\X)$, and it vanishes at $\eta=1$. We normalize the corresponding R\'enyi function by $I_n(A_1:A_2)=-\frac{1}{6}(1+1/n)\log(1-\X)+\log\cF_n(\eta,\X)/(n-1)$. For integer $n\ge2$, it is known in closed form in terms of the Riemann theta function \cite{Calabrese:2009ez,Furukawa:2008uk}
\begin{equation}\label{eq:Fn}
\begin{aligned}
\cF_n(\eta,\X)
&=
\frac{
\Theta\!\left(0\middle|\eta\,\Gamma_n(\X)\right)
\Theta\!\left(0\middle|\eta^{-1}\Gamma_n(\X)\right)
}{
\Theta\!\left(0\middle|\Gamma_n(\X)\right)^2
}\,,
\\[.5em]
\Theta(z|\Omega)
&=
\sum_{ m\in\mathbb Z^g}
\exp\!\left(
i\pi  m^{\!\mathsf T}\Omega\, m+2\pi i m^{\!\sfT}z
\right)\,.
\end{aligned}
\end{equation}
Here $g=n-1$, $z\in\C^g$, and $\Omega$ is a symmetric $g\times g$ matrix with positive-definite imaginary part. The period matrix entering the entropy is
\begin{align}\label{eq:Gamma_n}
\left(\Gamma_n(\X)\right)_{rs}
=
\frac{2i}{n}
\sum_{j=1}^{n-1}
\sin\!\left(\frac{\pi j}{n}\right)
\frac{
F_{j/n}(1-\X)
}{
F_{j/n}(\X)
}
\cos\!\left(\frac{2\pi j(r-s)}{n}\right)\,,
\end{align}
for $r,s=1,\dots,n-1\,$ and $F_\alpha(\X)\coloneqq{}_2F_1(\alpha,1-\alpha;1;\X)$.

The von Neumann correction is obtained from the physical continuation as $f(\eta,\X)=\partial _n \log \cF_n(\eta,\X)\big|_{n=1}$. However, the dimension of $\Gamma_n$, and hence of the theta function, changes with $n$. Thus, this representation does not directly give the von Neumann answer at general radius and cross ratio. Here we determine $f$ exactly at $\eta=2$ and obtain an explicit integral formula for its quadratic variation near $\eta=1$.

To define the reduced state, we must also choose a prescription at the entangling cuts. In the gauge-redundant modified Villain description, the physical Hilbert space does not naturally factorize across a cut. We implement this choice through explicit factorization maps, following the general framework of \cite{Ohmori:2014eia}.

Our approach is to construct the reduced density matrix, on the modified Villain lattice \cite{Fazza:2022fss}, before taking a continuum limit or introducing replicas. 
Its variables are real site fields $\phi_x$ and integer link fields $n_x$. Integer site shifts $k_x\in\Z$ act by the redundancy $(\phi_x,n_x)\sim (\phi_x+2\pi k_x,n_x+k_x-k_{x+1})$. This formulation keeps the compact integers and realizes T-duality exactly at finite lattice spacing. The prescription at the cut, therefore, becomes part of the construction. Compact sectors can be followed through the partial trace: some labels remain classical, while others retain quantum coherence. Sewing the resulting density matrix computes its integer moments, and working with the state itself gives access to the von Neumann entropy.

In Section \ref{sec:2}, we construct factorization maps and reduced density matrices for Dirichlet and (spatial) Neumann cuts, which are related by finite-lattice T-duality. For one interval, the construction recovers the continuum entropy with its radius-dependent boundary term \cite{Michel:2016fex}, and the regional winding sectors are exactly equipartitioned. For any number of intervals, sewing the lattice state yields the continuum Rényi entropies and the period matrices of the replica surface, with the boundary terms retained \cite{Coser:2013qda}.

For the von Neumann entropy of $k$ intervals, let $q$ be the integer label of the total regional charge, and let $a,b$ label the remaining $k-1$ component charges in the region and its complement, respectively; windings for Dirichlet cuts and momenta for Neumann ones. Conditioned on these labels, the state is a translate of a common Gaussian core $\rho_0$. If every label were a classical alternative, the entropy would be the Shannon entropy $H(\mathsf{q,a,b})$ of their distribution plus $S(\rho_0)$.\footnote{Throughout, we use sans-serif letters for random variables to distinguish them from their realizations.} The actual state differs from this in two ways, which we separate exactly as
\begin{align}\label{eq:introS}
 S(\rho_A)=H(\mathsf {q,a,b})+ S(\rho_0)-\Delta_\mathrm{deph}-\Delta_\mathrm{mix}\,.
\end{align}
Both corrections are nonnegative: $\Delta_\mathrm{deph}$ accounts for the coherence between different $a$ sectors, and $\Delta_\mathrm{mix}$ for the overlap between the translated Gaussian states labeled by $b$. For two intervals, their continuum integer-moment ratios are exchanged by complementation $\X\leftrightarrow 1-\X$. We use the corresponding relation between the entropy corrections subject to the continuation and limit assumptions stated in Section~\ref{sec:2.4}. Beyond an explicit $\pm \frac{1}{2}\log \eta$ term, all of the radius dependence of $f$ sits in their sum $\Delta_\mathrm{cpt}$. The continuum limits of these ingredients lead to Riemann--Hilbert-type problems, which are solved in Appendix \ref{app:A}.

In Section \ref{sec:perturbative}, we evaluate $\Delta_\mathrm{cpt}$ in two regimes. At large radius and fixed $0<\X<1$, the compact sectors become distinguishable and both corrections are exponentially suppressed. We expand the entropy in the off-diagonal blocks of the Gram operator, without continuing in replica number. Each order is a sum over closed sequences of compact shifts, weighted by overlaps of translated Gaussian states. We compare the resulting approximations with the exact values at $\eta=\frac{1}{2},1,2$ and with a numerical Newton-series continuation of the integer moments, calibrated at $\eta=2$ and described in Appendix \ref{app:B}.

Near the self-dual point, T-duality makes the expansion even in $s=\log \eta$: $f(e^s,\X)=c_2(\X)s^2+O(s^4)$. Expanding in the radius before taking the replica limit reduces $c_2$ to the mean and variance of a quadratic charge energy. At $\eta=1$, these are current correlators of a free chiral fermion on the replica surface. The resulting replica sums continue explicitly, giving $c_2$ as a one-dimensional integral involving hypergeometric functions and complete elliptic integrals. The coefficient $c_2$ is positive and largest at $\X=1/2$, so at fixed cross ratio the mutual information increases to quadratic order on either side of the self-dual radius.

\begin{figure}[ht!]
\centering
\begin{tikzpicture}[x=7.5cm,y=3.6cm]
\def\hwidth{0.11}
\begin{scope}
  \clip (0,0) rectangle (\hwidth,1);
  \foreach \y in {-0.3,-0.228,...,1.3}{\draw[lineA!55,line width=0.55pt] (\hwidth,\y+0.10)--(0,\y);}
\end{scope}
\begin{scope}
  \clip (1-\hwidth,0) rectangle (1,1);
  \foreach \y in {-0.3,-0.228,...,1.3}{\draw[lineA!55,line width=0.55pt] (1-\hwidth,\y+0.10)--(1,\y);}
\end{scope}
\def\rcorner{0.26}\def\ry{0.288}
\begin{scope}
  \clip (1,0) -- (1-\rcorner,0) arc[start angle=180,end angle=90,x radius=\rcorner,y radius=\ry] -- cycle;
  \foreach \y in {-0.3,-0.228,...,0.7}{\draw[tcol!80,line width=0.6pt] (1-0.3,\y+0.276)--(1,\y);}
\end{scope}
\draw[line width=0.7pt,black!70] (0,0) rectangle (1,1);
\draw[lineA,line width=1.8pt] (0,0)--(0,1);
\draw[lineB,line width=1.8pt] (0.5,0)--(0.5,1);
\draw[lineA,line width=1.8pt] (1,0)--(1,1);
\node[rotate=90,font=\small,fill=white,inner sep=2pt,text=lineA] at (\hwidth/2,0.42) {perturbation};
\node[rotate=90,font=\small,fill=white,inner sep=2pt,text=lineA] at (1-\hwidth/2,0.42) {perturbation};
\node[rotate=90,font=\small,fill=white,inner sep=2pt,text=lineB] at (0.5,0.75) {exact};
\node[rotate=90,font=\small,fill=white,inner sep=2pt,text=lineA] at (0,0.75) {exact};
\node[rotate=90,font=\small,fill=white,inner sep=2pt,text=lineA] at (1,0.75) {exact};
\node[font=\small,text=tcol,fill=white,inner sep=1.5pt] at (1-\rcorner+0.005,0.15) {fixed $t$};
\foreach \u/\l in {0/1,0.5/2,1/\infty}{\draw[line width=0.7pt] (\u,0)--(\u,-0.035); \node[below,font=\small] at (\u,-0.035) {$\l$};}
\foreach \v/\l in {0/0,0.5/\tfrac12,1/1}{\draw[line width=0.7pt] (0,\v)--(-0.018,\v); \node[left,font=\small] at (-0.018,\v) {$\l$};}
\node[font=\small] at (0.5,-0.22) {$\eta$};
\node[font=\small] at (-0.11,0.5) {$\mathfrak X$};
\end{tikzpicture}
\caption{Explored von Neumann entropy landscape of the compact boson.}
\label{fig:regimes}
\end{figure}
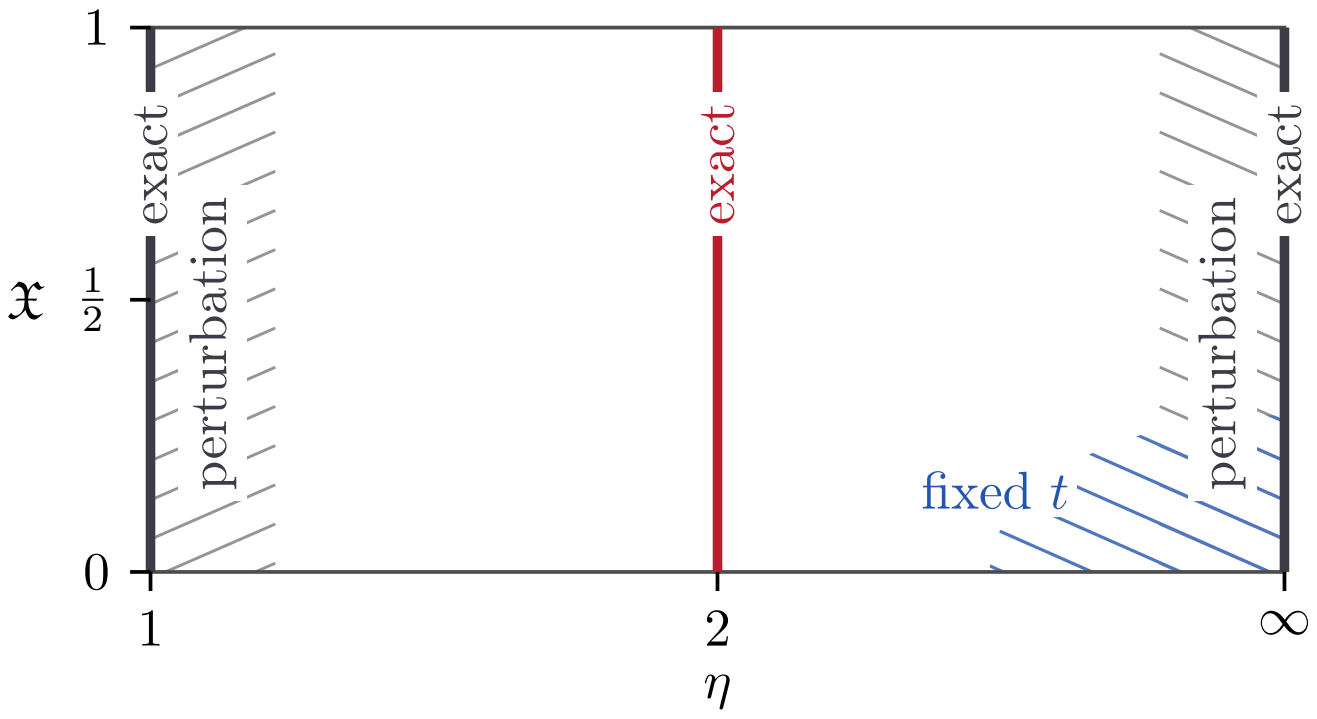

Appendix \ref{app:C} reports a different exact result in a large-radius regime in which the intervals are separated as the theory decompactifies, $\eta\to \infty$ with $t=\log(1/\X)/\eta>0$ fixed:
\begin{equation}
    \lim_{\substack{\eta\to \infty \\ \X=e^{-\eta t}}}f(\eta,\X)=\int_0^{2\pi}\frac{d\theta}{2\pi}\ \vartheta_3\!\left(\frac{\theta}{2\pi};e^{-t/2}\right)\log \vartheta_3 \!\left(\frac{\theta}{2\pi};e^{-t/2}\right)\,,
\end{equation}
for $\vartheta_3(z;q)=\sum_{m\in \Z}q^{m^2}e^{2\pi imz}$. Figure \ref{fig:regimes} summarizes the regimes addressed in this paper.

In Section \ref{sec:GaugedFermion}, we find the two-interval mutual information exactly at $\eta=2$. There the compact boson is dual to the Dirac fermion with gauged fermion parity \cite{Headrick:2012fk}, and it is the continuum limit of the critical XX spin chain. As at every radius, integer Rényi entropies are known in closed form, but their $n\to 1$ continuation has long remained open \cite{DHoker:2020bcv,Shachar:2026mjv,Fagotti:2011ij}.

The gauging changes the two-interval algebra \cite{Headrick:2012fk}. It removes fermion bilinears that connect the two intervals, and it adds intertwiners that carry half-integer charge, in the fermionic normalization, from one interval to the other. Averaging over a $\Z_2$ line wrapped around one interval removes the corresponding charged correlations: the \textit{fermion-parity line} removes the odd bilinears, while its \textit{dual line} removes the intertwiners. Denote the respective entropy increases by $\DIF$ and $\DIB$. The radius-dependent part of the mutual information is their difference, $f(2,\X)=\DIB-\DIF$ \cite{Casini:2019kex}.

We compute $\DIF$ directly at $n=1$. Folding the two intervals onto a single arc, followed by a triality rotation of the folded fermions, turns the average over the parity line into a change in the occupation of a single mode of a one-interval state. The scalar Riemann--Hilbert resolvent of \cite{Klich:2015ina} then evaluates its entropy.\footnote{Related recent calculations of relative entropy for mixtures of compact-boson vertex states appear in \cite{Arxiv261202581}.} On the other hand, we do not compute $\DIB$ directly. Instead, an entropic certainty relation \cite{Magan:2020ake,Hollands:2020owv} fixes $\DIB(\X)+\DIB(1-\X)=\log 2$. Together with purity, this determines
\begin{equation}\label{eq:introf(2,X)}
    f(2,\X)=\frac{\log 2}{2}-\frac{1}{2}\int_0^\infty \frac{ds }{e^s-1}\left[\mu\tanh \frac{\mu s}{2}+(1-\mu)\tanh \frac{(1-\mu)s}{2}\right]\,,
\end{equation}
where $\mu= \frac{2}{\pi}\arcsin \sqrt{\X}$, and it returns $\DIB$ exactly.

Placing the same lines on the two families of cycles of the replica surface gives an independent derivation. With $r_k=(k+\frac{1}{2})/n$, the integer moments become a finite product,
\begin{equation}
    \cF_n(2,\X)=2^{(n-1)/2}\prod^{n-1}_{k=0}\Bigg\{\cos \left[\pi \mu\left(r_k-\frac{1}{2}\right)\right] \cos \left[\pi(1- \mu)\left(r_k-\frac{1}{2}\right)\right] \Bigg\}^{1/2}\,,
\end{equation}
whose continuation to $n=1$ reproduces \eqref{eq:introf(2,X)} without the certainty relation. Complementation sends $\mu\leftrightarrow1-\mu$, which makes the $\X\leftrightarrow1-\X$ symmetry of both answers explicit.

At long distances, $f(2,\X)\simeq \frac{\pi}{8}\sqrt{\X}$. This is the contribution of the dimension-1/4 transverse spin of the XX chain, carried across the gap by the Jordan--Wigner string, and it dominates the fermion's $\DIF\simeq \X/3$. Our results agree with exact XX-chain calculations, with no fitted parameters. In accompanying work \cite{CKL2}, a variant of this construction, with complex weights on the parity line, gives the two-interval negativity of the Dirac fermion, equivalently of the self-dual boson.

\section{Entanglement in the modified Villain model}\label{sec:2}

\begin{figure}[ht]
\centering
\begin{tikzpicture}[x=1.9cm,y=1cm,site/.style={circle,fill=black,inner sep=1.7pt}]
  \foreach \i in {0,...,5}{\node[site] (s\i) at (\i,0) {};}
  \foreach \i [evaluate=\i as \j using int(\i+1)] in {0,...,4}{\draw[line width=1pt] (s\i)--(s\j);}
  \draw[line width=1pt,dotted] (-0.5,0)--(s0);
  \draw[line width=1pt,dotted] (s5)--(5.5,0);
  \foreach \i/\l in {1/{x-1},2/{x},3/{x+1},4/{x+2}}{\node[below=4pt] at (\i,0) {$\phi_{\l}$};}
  \foreach \i/\l in {1/{x-1},2/{x},3/{x+1}}{\node[above=3pt,font=\small] at (\i+0.5,0) {$n_{\l}$};}
  \draw[decorate,decoration={brace,amplitude=5pt,mirror}] (2,-0.75)--(3,-0.75)
    node[midway,below=6pt,font=\small] {$h_x=\phi_{x+1}-\phi_x+2\pi n_x$};
\end{tikzpicture}
\caption{The modified Villain chain.}
\label{fig:mv-chain}
\end{figure}
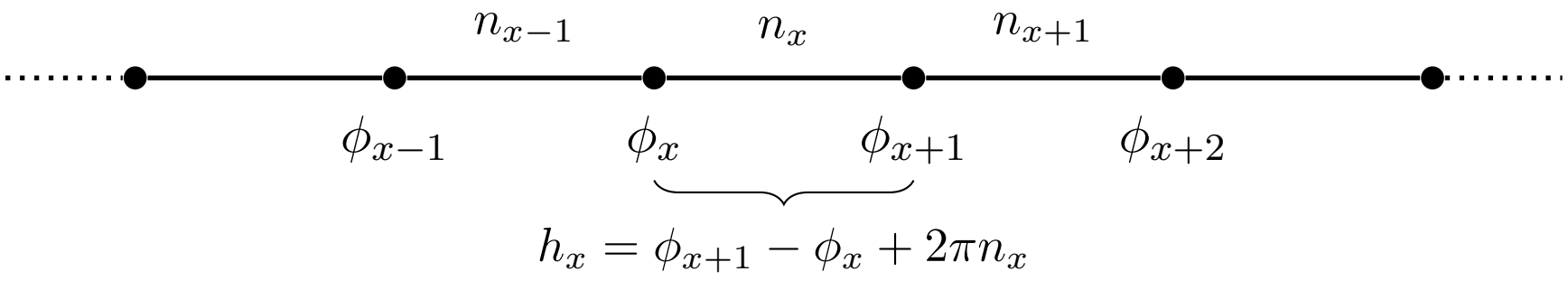

We use the Hamiltonian formulation of the modified Villain model \cite{Fazza:2022fss}. On a periodic chain of $N$ sites with spacing $a$, each site carries a real field $\phi_x\in \R$ and its conjugate momentum $\pi_x$ with $[\phi_x,\pi_y]=i\delta_{xy}$. Each link carries an integer variable $n_x\in \Z$ conjugate to $\tilde \phi_x\sim \tilde \phi_x+2\pi$, i.e. $[\tilde\phi_x,n_y]=i\delta_{xy}$. The Hamiltonian is
\begin{align}\label{eq:HamiltonianMV}
H=\sum_{x=0}^{N-1}\Bigg[\frac{1}{2Ja}\pi_x^2+\frac{J}{2a}(\phi_{x+1}-\phi_x+2\pi n_x)^2\Bigg]\,,\qquad x\sim x+N\,.
\end{align}
Compactness is implemented by the redundancy 
\begin{equation}\label{eq:redundancy}
    (\phi_x,n_x) \sim (\phi_x+2\pi k_x, n_x+k_x-k_{x+1})\,,\qquad k_x\in \Z\,.
\end{equation}
 Thus $h_x=\phi_{x+1}-\phi_x+2\pi n_x$ is gauge invariant and $w=\sum_xn_x$ labels winding (Figure~\ref{fig:mv-chain}). 
The continuum action is $S=\frac{J}{2}\int d^2x\, (\partial\phi)^2$. Unlike the conventional XY discretization, this lattice model preserves T-duality. The relations
\begin{equation}
    \pi_x=\frac{\tilde\phi_x-\tilde \phi_{x-1}+2\pi \tilde n_x}{2\pi}\,, \qquad \tilde \pi_x=\frac{\phi_{x+1}- \phi_{x}+2\pi  n_x}{2\pi}\,,\qquad \tilde n_x\in \Z
\end{equation}
exchange the kinetic and gradient terms under $J\mapsto (4\pi^2 J)^{-1}$. With $\eta=2\pi J$, duality sends $\eta\mapsto \eta^{-1}$ and exchanges momentum with winding. Fixing the original or dual field value at the boundary will similarly relate the Dirichlet and Neumann cuts below.

The vacuum, with zero shift charge $m=\sum_x\pi _x$ and zero winding, is
\begin{align}\label{Psi_0}
\Psi_0[\phi,n]=\cN\, \delta_{\sum_x n_x,0}\,\exp\left[-\frac{\eta}{4\pi}\sum_{x,y}h_x\,\mathsf K_{x,y}^+\,h_y\right]\, ,\qquad \mathsf K=\sqrt{-\Delta}=\sqrt{\sfD^\sfT\sfD}\,,
\end{align}
where $\sfD_{x,y}=\delta_{x+1,y}-\delta_{x,y}$ is the forward lattice difference, and $\Delta=-\sfD^\sfT\sfD$ is the lattice Laplacian. Here $\sfKK$ is the Moore--Penrose pseudoinverse of $\sfK$. The nonzero Fourier eigenvalues of $\sfK$ and $\sfKK$ are $\{2\sin (\pi p/N)\}_{p=1}^{N-1}$ and their reciprocals, respectively; explicitly,
\begin{align}
\mathsf K^+_{x,y}=\frac{1}{N}\sum_{p=1}^{N-1}\frac{\cos\left({2\pi p(x-y)}/{N}\right)}{2\sin ({\pi p}/{N})}\, .
\end{align}
This is the ground state of the harmonic chain with the gradient $\sfD\phi$ replaced by the gauge-invariant $h=\sfD\phi+2\pi n$.
The vacuum is Gaussian in $h$, but retains the integer variables responsible for compactness.

\subsection{Factorization map and boundary conditions}

To define the entanglement entropy, we need Hilbert spaces for the complementary regions $A$ and $B=A^c$. The physical Hilbert space does not naturally factorize across a cut, since a site gauge transformation also acts on adjacent links. Following \cite{Ohmori:2014eia}, we specify boundary conditions (bc) at the entangling surface and a factorization map
\begin{align}
\iota_\mathrm{bc}\colon\ \mathcal H\to \mathcal H_{A}^\bc\otimes \mathcal H_{B}^{\bc}\, .
\end{align}
Here $\mathcal H_{A}^\mathrm{bc}$ consists of wavefunctions of the variables in $A$ that are invariant under the gauge transformations at the interior sites of $A$, and similarly for $B$; the explicit spaces are given below.
The choice of boundary condition is part of the definition of the subregion state. Given this map, the reduced state is
\begin{align}
\rho_{A}^\bc=\frac{\Tr_{\mathcal H_{B}^\bc}\Big(\iota_\bc|\Psi\rangle\langle\Psi|\iota_\bc^\dag\Big)}{\langle \Psi|\iota_\bc^\dag\iota_\bc|\Psi\rangle}\, .
\end{align}
The denominator is necessary because the factorization map need not preserve norms.

A Dirichlet cut fixes a site field, $\mathrm{Dir}^\theta_x \colon\phi_x=\theta $. This is the direct lattice counterpart of fixing $\phi$ at the continuum entangling surface. (Spatial) Neumann boundary conditions, $\partial_x\phi=0$, require more care. The naive lattice condition $h_x=0$ involves both adjacent sites and the intervening link, rather than a variable belonging to a site or link. Instead, the continuum relation $\partial_t\tilde \phi=\eta\, \partial_x\phi$ identifies spatial Neumann boundary conditions with a fixed dual field. The dual field lives on a link, so we impose $\mathrm{Neu}^{\tilde\theta}_x\colon  \tilde\phi_x=\tilde\theta $. Its eigenstate is the superposition
\begin{align}
|\tilde\phi_x\rangle = \sum_{n_x} e^{-in_x\tilde\phi_x}|n_x\rangle\, .
\end{align}
Thus, the two prescriptions evaluate a site coordinate or Fourier transform a link integer, respectively. The elementary maps are
\begin{align}
\begin{aligned}
\mathrm{Dir}_x^\theta\colon\ |\Psi\rangle \mapsto   \langle \phi_x=\theta|\Psi\rangle\, ,\qquad
\mathrm{Neu}_x^{\tilde\theta}\colon\ |\Psi\rangle \mapsto   \langle \tilde\phi_x=\tilde\theta|\Psi\rangle\, .
\end{aligned}
\end{align}
Combining these partial inner products specifies the cuts; interior gauge transformations remain allowed.

This is how compact sectors enter the entropy. Since the Dirichlet condition fixes $\phi_x$, the gauge transformation at the cut site is no longer available. The total winding of each region, which could otherwise be moved across the cut, then becomes a physical label of the regional Hilbert space. The Neumann condition does the same for the momentum of each region. The entropy therefore contains a classical part, from the distribution of these labels, and a quantum part, from the Gaussian fields and from the coherence between labels.

\subsection{Entropy of a single interval} \label{sec:2.2}

We first work out one interval. Its charge sectors separate from  a common Gaussian spectrum, reproducing the continuum boundary dependence of CFT~\cite{Michel:2016fex}.

\subsubsection{Dirichlet cut}\label{sec:2.2.1}
Take $\bc=(\mathrm {Dir}^{\theta_1}_0,\mathrm {Dir}^{\theta_2}_\ell)$ with $0<\ell<N$. Define the interior sites $A=\{1,\dots,\ell-1\}$ and $B=\{\ell+1,\dots,N-1\}$, the endpoints $E=\{0,\ell\}$, and the total interior $I=A\cup B$. The links in $A$ and $B$ run from $0$ to $\ell-1$ and from $\ell$ to $N-1$, respectively. The factorization map and the resulting wavefunction are
\begin{equation}\label{iota_Dir}
\begin{gathered}
\iota_\Dir \colon\ |\Psi\rangle \mapsto  \langle\phi_0=\theta_1,\phi_\ell=\theta_2|\Psi\rangle\, ,\\[.5em]
(\iota_\Dir\Psi)[\phi_A,n_A;\phi_B,n_B]\,=\,\Psi[(\theta_1,\phi_A,\theta_2,\phi_B),(n_A,n_B)]\, .
\end{gathered}
\end{equation}

After factorization, gauge transformations are still allowed at the interior sites. They redistribute the link integers but preserve the regional winding charges
\begin{equation}
\begin{aligned}
w_A&=\frac{1}{2\pi}\sum_{x=0}^{\ell-1} h_x=n_0+\cdots +n_{\ell-1}+\delta\,\in\,\mathbb Z+\delta\, ,\\
w_B&=\frac{1}{2\pi}\sum_{x=\ell}^{N-1} h_x=n_\ell+\cdots+ n_{N-1}-\delta\,\in\,\mathbb Z-\delta\,,
\end{aligned}
\end{equation}
where $\delta=(\theta_2-\theta_1)/2\pi$.
We fix the gauge by collecting the link integer onto a single link, choosing $n_A=(w_A-\delta)\,e_0$ and $n_B=(w_B+\delta)\,e_\ell$, where $(e_x)_y=\delta_{xy}$. The gauge-fixed real fields remain unrestricted, and $|w_A,\phi_A\rangle,\ |w_B,\phi_B\rangle $ form bases of the two regional Hilbert spaces,
\begin{equation}
\mathcal H_{A}^{\Dir}=L^2\bigg(\frac{\R^{\ell-1}\times \Z^{\ell}}{\Z^{\ell-1}}\bigg)\simeq L^2((\Z+\delta)\times \R^{\ell-1})\,,
\end{equation}
and similarly for $B$. The integers are retained as physical regional labels, not removed by this gauge choice.
In particular, the regional Hilbert spaces admit the charge-sector decomposition
\begin{equation}
\mathcal H_A^\Dir=\bigoplus_{w_A\in\mathbb Z+\delta}\mathcal H_A^{(w_A),\Dir}\,,\qquad
\mathcal H_A^{(w_A),\Dir}\simeq L^2(\mathbb R^{\ell-1})\,,
\end{equation}
and similarly for $B$.
Since the vacuum has vanishing total winding, the regional charges satisfy $w_A-\delta=-w_B-\delta=q\in \Z$, 
where we have introduced the integer sector label $q$.
Thus, the factorized vacuum lies in the subspace
\begin{equation}
\iota_\Dir|\Psi_0\rangle \in\, \bigoplus_{q\in\mathbb Z}\Big(\mathcal H_A^{(q+\delta),\Dir}\otimes\mathcal H_B^{(-q-\delta),\Dir}\Big)\,.
\end{equation}

In each sector, we introduce an integer-valued vector $\nu^q\in\mathbb Z^N$ such that $\sfD \nu^q=n$ with $\nu_0^q=0$, and define the lifted field $\xi^q=\phi+2\pi \nu^q$. Then $h =\sfD \xi$ and $h^\sfT \sfKK h=\xi^\sfT \sfK\,\xi$. With the gauge choice above, $\nu_x^q=q$ on $1\le x\le \ell$ and $\nu_x^q=0$ on $B$, so the endpoint values are $\xi_E^q=(\theta_1,\theta_2+2\pi q)$. Partitioning $\xi$ and $\sfK$ into endpoint and interior blocks and completing the square gives
\begin{align}
\begin{aligned}
\xi^\mathsf T\mathsf K\,\xi
&=(\xi_I+(\mathsf K_{II})^{-1}\mathsf K_{IE}\,\xi_E)^\mathsf T\mathsf K_{II}\,(\xi_I+(\mathsf K_{II})^{-1}\mathsf K_{IE}\,\xi_E)
\\[.5em]
&\qquad+\xi_E^\mathsf T\,(\mathsf K_{EE}-\mathsf K_{EI}(\mathsf K_{II})^{-1}\mathsf K_{IE})\,\xi_E \, .
\end{aligned}
\end{align}
The second line depends only on the fixed endpoint values and the winding label. The first is an interior Gaussian with a charge-dependent center. We define the Schur complement $\mathsf K/\mathsf K_{II}$ and the Gaussian shift $c^q$:
\begin{equation}\label{eq:M,c,xi,p}
    \mathsf K/\mathsf K_{II}=\mathsf K_{EE}-\mathsf K_{EI}(\mathsf K_{II})^{-1}\mathsf K_{IE}\, ,
    \qquad
    c^q= 2\pi \nu_I^q+(\mathsf K_{II})^{-1}\mathsf K_{IE}\,\xi_E^q\,.
\end{equation}
Thus the normalized cut state is
\begin{equation}\label{psi_q}
|\hat\Psi^\Dir_0\rangle\coloneqq\frac{\iota_\Dir|\Psi_0\rangle}{\|\iota_\Dir|\Psi_0\rangle\|}=\sum_{q}\sqrt{p_q^\Dir}\,|\psi_q^\Dir\rangle\,,\qquad |\psi_q^\Dir\rangle\in\mathcal H_A^{(q+\delta),\Dir}\otimes\mathcal H_B^{(-q-\delta),\Dir}\,,
\end{equation}
with sector probabilities and conditional wavefunctions given by
\begin{equation}\label{eq:p_and_psi}
\begin{aligned}
p_q^\Dir&=\frac{1}{Z_\Dir}\exp\!\bigg[-\frac{\eta}{2\pi}\,\xi_E^{q}{\!}^\mathsf T(\mathsf K/\mathsf K_{II})\,\xi^{q}_E\bigg]\,,
    \\[.5em]
    \psi_q^\Dir[\phi]&=\mathcal N_\Dir\exp\!\bigg[-\frac{\eta}{4\pi}\,(\phi+ c^q)^\mathsf T\mathsf K_{II}(\phi+ c^q)\bigg]\,,
\end{aligned}
\end{equation}
where $Z_\Dir$ and $\mathcal N_\Dir$ are  normalization constants.

To trace out region $B$, we sum over its winding and integrate over its real fields. The same $B$ winding appears in bra and ket, so the two constraints $w_B=-q-\delta$ and $w_B=-q'-\delta$ force $q=q'$. Hence
\begin{equation}\label{eq:rhoA=oplus}
\begin{aligned}
\rho_{A}^\Dir
&\coloneqq\mathrm{Tr}_B\,|\hat\Psi_0^\Dir\rangle\langle\hat\Psi_0^\Dir|
=\bigoplus_q p_q^\Dir\rho_{A}^{(q),\Dir}\,,
\\[.5em]
 \rho_{A}^{(q),\Dir}&
 \coloneqq\mathrm{Tr}_B\,|\psi_q^{\Dir}\rangle\langle\psi_q^{\Dir}|
 =T(-c_A^q)\,\rho_0^\Dir\, T(-c_A^q)^\dagger\,.
\end{aligned}
\end{equation}
Here $T$ is the translation operator acting only on regional fields, $(T(c)\psi)[\phi_A]=\psi[\phi_A-c]$. The $B$ shift is removed by a change of integration variable, and only the $A$ shift remains as unitary conjugation. Integrating over $\phi_B$ gives the normalized Gaussian core
\begin{equation}\label{eq:rho0}
\begin{gathered}
\rho_0^\Dir[\phi_A;\phi'_A]=\mathcal N_0\exp\!\bigg[-\frac{\eta}{8\pi}(\phi_A-\phi_A')^\mathsf T\mathsf P\,(\phi_A-\phi_A')
-\frac{\eta}{8\pi}(\phi_A+\phi_A')^\mathsf T\mathsf Q\,(\phi_A+\phi_A')
\bigg]\, ,
\\[.5em]
\mathsf P=\mathsf K_{AA} \, ,\qquad \mathsf Q=\mathsf K_{II}/\mathsf K_{BB}=\mathsf K_{AA}-\mathsf K_{AB}(\mathsf K_{BB})^{-1}\mathsf K_{BA}\, .
\end{gathered}
\end{equation}
All sectors therefore have the same Gaussian entropy. The direct-sum entropy is the Shannon entropy of the charge distribution, $H(\mathsf q)\coloneqq -\sum_qp_q\log p_q$, plus this common Gaussian contribution:
\begin{align}
 S(\rho_{A}^\Dir)
&=H^\Dir(\mathsf q)+\sum_{q}\, p_q^\Dir S(\rho_{A}^{(q),\Dir})
= H^\Dir(\mathsf q)+ S(\rho_0^\Dir)\, .
\end{align}
The Gaussian core $\rho_0^\Dir$ is diagonalized using the generalized eigenvalue problem for $(\mathsf P, \mathsf Q)$, or equivalently, the eigenvalue problem for $\mathsf Q^{-1}\mathsf P$.
Since $\sfP>0$, $\sfQ>0$, and $\sfP-\sfQ\ge 0$, the eigenvalues are bounded below by one.
We parametrize them as $\coth^2(\pi\omega_r)\in\mathrm{Spec}(\mathsf Q^{-1}\mathsf P)$, with positive frequencies $\omega_r\in(0,\infty]$.
The Gaussian core decomposes into a tensor product of oscillator states:
\begin{equation}
\rho_0^\Dir=\bigotimes_r\bigg[
(1-e^{-2\pi\omega_r})\sum_{n=0}^\infty e^{-2\pi\omega_rn}|n\rangle_r\langle n|_r
\bigg]\,.
\end{equation}
By the additivity of entropy, we obtain
\begin{align}
 S(\rho_0^\Dir)=\sum_r s(\omega_r)\,, \qquad s(\omega)=-\log (1-e^{-2\pi \omega}) +\frac{2\pi \omega}{e^{2\pi \omega}-1}\,.
\end{align}
Appendix~\ref{app:A.1} takes the continuum limit, including the cancellation of the charge and oscillator $\log \log N$ terms:
\begin{align}
S(\rho_{A}^{\Dir})= \frac{1}{3}\log\left(\frac{4e^{\gamma_\mathrm{E}}N}{\pi}\sin\frac{\pi\ell}{N}\right)-\frac12\log(2\eta)+\varsigma_1+o(1)\, ,
\end{align}
where $\varsigma_1$ is a constant defined in \eqref{eq:varsigma}.
This agrees with \cite{Michel:2016fex}, with the regulator-dependent constant displayed. Their circumference parameter is $V=\sqrt{2\pi\eta}$ in our convention. 

The decomposition \eqref{eq:rhoA=oplus} also gives the $U(1)_W$ symmetry resolution for the Dirichlet cut \cite{Goldstein:2017bua}. The integer $q$ labels the regional winding charge, and $\rho_{A}^{(q),\Dir}$ is the normalized state in that sector. Since all sectors are related to the same Gaussian core by unitary translations, their R\'enyi entropies are identical, $S_n(\rho_{A}^{(q),\Dir})=S_n(\rho_0^\Dir)$, for every $q$, already at finite lattice spacing. Thus, the winding-charge resolution exhibits exact entanglement equipartition \cite{Xavier:2018kqb}. This is in contrast to the asymptotic equipartition found in free fermion chains, where charge-dependent corrections appear at order $(\log \ell)^{-2}$ \cite{Bonsignori:2019naz}. Even for the same bulk CFT, exact equipartition can depend on the  regularization.
In our construction,  the Dirichlet cut makes the winding charge a label of $\mathcal H_{A}^{\Dir}$, and changing this label only translates the Gaussian fields, leaving the sector spectra unchanged.
Our result thus provides a microscopic lattice realization of the exact equipartition found in the BCFT treatment of the compact boson with Dirichlet boundary conditions \cite{DiGiulio:2022jjd}.

\subsubsection{Neumann cut}
For $\bc=(\mathrm {Neu}^{\tilde\theta_1}_0,\mathrm {Neu}^{\tilde\theta_2}_\ell)$, $E$ now labels the two cut links $0$ and $\ell$. Region $A$ contains sites $1,\dots,\ell$ and internal links $1,\dots,\ell-1$; $B$ contains the remaining sites and internal links. The map is
\begin{equation}\label{iota_Neu}
\begin{gathered}
\iota_\Neu \colon\ |\Psi\rangle \mapsto \langle\tilde\phi_0=\tilde\theta_1,\tilde\phi_\ell=\tilde\theta_2|\Psi\rangle\, ,\\[.5em]
(\iota_\Neu\Psi)[\phi_A,n_A;\phi_B,n_B]
=\sum_{n_0,n_\ell}
e^{i(\tilde\theta_1n_0+\tilde\theta_2n_\ell)}\,
\Psi[(\phi_A,\phi_B),(n_0,n_A,n_\ell,n_B)]\, .
\end{gathered}
\end{equation}
Gauge fixing sets $n_A=n_B=0$, leaving a residual common $2\pi$ shift on each component. We use anchors $\alpha_A=\phi_1 \bmod 2\pi, \ \alpha_B=\phi_{\ell+1}\bmod 2\pi$ and internal differences $r_x=\phi_{x+1}-\phi_x$. When the two dual boundary values differ, $\tilde\theta_1\not\equiv\tilde\theta_2\pmod{2\pi}$, the factorized wavefunction is quasiperiodic in $\alpha_A$ and $\alpha_B$ rather than periodic:
\begin{align}
\begin{aligned}
(\iota_\Neu\Psi)[\alpha_A+2\pi,r_A;\alpha_B,r_B]&= e^{i(\tilde\theta_2-\tilde\theta_1)}(\iota_\Neu\Psi)[\alpha_A,r_A;\alpha_B,r_B]\,,
\\[.5em]
(\iota_\Neu\Psi)[\alpha_A,r_A;\alpha_B+2\pi,r_B]&= e^{-i(\tilde\theta_2-\tilde\theta_1)}(\iota_\Neu\Psi)[\alpha_A,r_A;\alpha_B,r_B]\, .
\end{aligned}
\end{align}
The Fourier basis must have these same phases. With $\langle \alpha|m\rangle=e^{im\alpha}$, the allowed momentum labels are
\begin{align}
m_A\in\mathbb Z+\tilde\delta\, ,\qquad m_B\in\mathbb Z-\tilde\delta \, ,\qquad \tilde\delta=\frac{\tilde\theta_2-\tilde\theta_1}{2\pi}\, .
\end{align}

The regional bases for $\mathcal H_{A}^{\Neu} $ and $\mathcal H_{B}^{\Neu}$ are consequently $|m_A,r_A\rangle$ and $ |m_B,r_B\rangle $, respectively, so that $\mathcal H_{A}^{\Neu}\simeq L^2((\mathbb Z+\tilde\delta)\times \R^{\ell-1})$ written in the momentum basis of the anchor. %
This retains the boundary values explicitly while separating the compact anchors from the real internal differences.
The regional Hilbert spaces thus admit the
charge-sector decomposition
\begin{equation}
    \mathcal H_A^\Neu
    =\bigoplus_{m_A\in\Z+\tilde\delta}
    \mathcal H_A^{(m_A),\Neu}\,,
    \qquad
    \mathcal H_A^{(m_A),\Neu}
    \simeq L^2(\R^{\ell-1})\,,
\end{equation}
and similarly for $B$.
The vacuum has zero total momentum, so $m_A-\tilde \delta=-m_B-\tilde \delta=q\in \Z$. Applying the cut map and normalizing gives 
\begin{align}
|\hat \Psi^\Neu_0\rangle=\sum_q\sqrt{p_q^\Neu}\,|\psi^\Neu_q\rangle\,,\qquad |\psi^\Neu_q\rangle\in\mathcal H_A^{(q+\tilde\delta),\Neu}\otimes \mathcal H_B^{(-q-\tilde\delta),\Neu}\,,
\end{align}
with
\begin{equation}
\begin{aligned}
p_q^\Neu&=
\frac{1}{Z_\mathrm{Neu}}\,\exp\!\bigg[-\frac{1}{2\pi\eta}\,(\tilde\xi_E^{q})^{\!\mathsf T}(\mathsf K/\mathsf K_{II})\,\tilde\xi^{q}_E\bigg]\,,
\\[.5em]
\psi^\Neu_q[r]&=\mathcal N_\Neu\exp\!\bigg[-\frac{\eta}{4\pi}\,r^\sfT(\sfK_{II})^{-1}r+\frac{i}{2\pi}\,(\tilde c^q)^{\!\sfT} r\bigg]\, ,
\end{aligned}
\end{equation}
where
$\tilde \xi_E^q$ and $\tilde c^q$ are the vectors in the  Dirichlet construction at the corresponding dual cuts and boundary values. The Dirichlet and Neumann cut prescriptions are related by T-duality:
\begin{equation}
p_q^\mathrm{Neu}= p_q^\mathrm{Dir}\Big|_{\eta\to\eta^{-1},\theta\to\tilde\theta}\, ,
\qquad
\psi^\mathrm{Neu}_q[r]=(\mathscr F\psi^\mathrm{Dir}_q)[r]\Big|_{\eta\to\eta^{-1},\theta\to\tilde\theta}\, ,
\end{equation}
where $\mathscr F$ is the unitary Fourier transform
\begin{equation}
(\mathscr F\psi)[r]
\coloneqq
\int \frac{d^d\phi}{(2\pi)^d}\ 
e^{-\frac{i}{2\pi}r^{\mathsf T}\phi}\,\psi[\phi]\, ,\qquad d=|I|=N-2\,.
\end{equation}
The first relation exchanges momentum and winding distributions. The second turns the translated Dirichlet Gaussian into a Gaussian with a linear phase. Since this Fourier transform is unitary and factors across $A,B$, the normalized cut states are related by
\begin{align}
\begin{aligned}
|\hat \Psi^\mathrm{Neu}_0\rangle&= (U_A\otimes U_B)|\hat \Psi^\mathrm{Dir}_0\rangle\Big|_{\eta\to\eta^{-1},\theta\to\tilde\theta}\,, \\
\rho_{A}^{\mathrm{Neu}}&=U_A\,\rho_{A}^{\mathrm{Dir}}\,U_A^\dagger \Big|_{\eta\to\eta^{-1},\theta\to\tilde\theta}\,,
\end{aligned}
\end{align}
where $U_A \colon\mathcal H_{A}^{\mathrm{Dir}}\to\mathcal H_{A}^{\mathrm{Neu}}$ and $U_B\colon\mathcal H_{B}^{\mathrm{Dir}}\to\mathcal H_{B}^{\mathrm{Neu}}$ are the unitary maps induced by the Fourier transform.  Taking the partial trace over region $B$ removes $U_B$, and unitary invariance of entropy gives
\begin{align} S(\rho_{A}^{\mathrm{Neu}};\eta,\tilde\theta)= S(\rho_{A}^{\mathrm{Dir}};\eta^{-1},\tilde\theta)\,.
\end{align}
By T-duality, the Neumann construction similarly resolves the momentum symmetry $U(1)_M$, with the same equipartition property as discussed in Section \ref{sec:2.2.1}.

\subsection{Entropy of $k$ disjoint intervals}\label{sec:2.3}
We now impose the same type of boundary condition at all $2k$ cuts. The one-interval Gaussian remains the building block, but relative component charges obstruct its direct diagonalization.
\subsubsection{The states}\label{sec:2.3.1}
For Dirichlet, take $\bc=(\mathrm{Dir}_{u_1}^{\theta_{1}},\mathrm{Dir}_{v_1}^{\theta_{2}},\dots,\mathrm{Dir}_{u_k}^{\theta_{2k-1}},\mathrm{Dir}_{v_k}^{\theta_{2k}})$, with $0<u_1<v_1<\cdots<u_k<v_k<N$. Define the interior sites of the individual components by $A_i=\{u_i+1,\dots,v_i-1\}$, $B_i=\{v_i+1,\dots,u_{i+1}-1\}$, for $i=1,\dots,k$ with $u_{k+1}=u_1+N$, sites understood $\bmod N$. We then set $A=\bigcup_{i=1}^kA_i$, $ B=\bigcup_{i=1}^kB_i$, $E=\{u_i, v_i\}_{i=1}^k$, $I=A\cup B$.

As in the single-interval case, the regional winding charges are
\begin{equation}
w_{A_i}=\sum_{x=u_i}^{v_i-1}n_x+\delta_{A_i}\in\mathbb Z+\delta_{A_i}\,,
\qquad
w_{B_i}=\!\sum_{x=v_i}^{u_{i+1}-1}\!n_x+\delta_{B_i}\in\mathbb Z+\delta_{B_i}\,,
\end{equation}
where
$\delta_{A_i}=(\theta_{2i}-\theta_{2i-1})/2\pi$, $
\delta_{B_i}=(\theta_{2i+1}-\theta_{2i})/2\pi$, with $\theta_{2k+1}=\theta_1$.
Interior gauge fixing collects the link integers into $n_{A_i}=(w_{A_i}-\delta_{A_i})\,e_{u_i}$ and $n_{B_i}=(w_{B_i}-\delta_{B_i})\,e_{v_i}$. 
The total winding constraint leaves $2k-1$ independent integer labels: $q=\sum_i (w_{A_i}-\delta_{A_i})$, $a=(w_{A_i}-\delta_{A_i})_{i=1}^{k-1}$, $b=(w_{B_i}-\delta_{B_i})_{i=1}^{k-1}$. The integer $q$ labels the total regional charge, while $a$ and $b$ label its distribution among the components of $A$ and $B$, respectively.
The fixed-charge Hilbert spaces are
\begin{equation}
    \mathcal H_A^{(q,a)}    =\bigotimes_{i=1}^{k}\mathcal H_{A_i}^{(w_{A_i})}\,,    \qquad
    \mathcal H_B^{(-q,b)}    =\bigotimes_{i=1}^{k}\mathcal H_{B_i}^{(w_{B_i})}\,,
\end{equation}
with the winding charges of the last components fixed by $w_{A_k}=q-\mathbf 1^\mathsf T a+\delta_{A_k}$, $w_{B_k}=-q-\mathbf 1^\mathsf T b+\delta_{B_k}$,
where $\mathbf 1$ denotes the all-ones vector $(1,\dots,1)^\sfT$. Thus, the factorized vacuum lies in the subspace
\begin{equation}
    \iota_\Dir|\Psi_0\rangle    \in\bigoplus_{q,a,b}\Big(    \mathcal H_A^{(q,a)}    \otimes\mathcal H_B^{(-q,b)}    \Big)\,,
\end{equation}
and the normalized state is
\begin{align}
|\hat\Psi_0\rangle&=\sum_{q,a,b}\sqrt{p_{q, a, b}}\,|\psi_{q, a, b}\rangle\,,\qquad |\psi_{q,a,b}\rangle\in\mathcal H_A^{(q,a)}\otimes \mathcal H_B^{(-q,b)}\,.
\end{align}
The expressions in \eqref{eq:p_and_psi} still apply to $p_{q,a,b}$ and $\psi_{q,a,b}$, now with $\xi^{q,a,b}$ and $c^{q,a,b}$ determined by $\nu^{q,a,b}$ satisfying $\sfD \nu^{q,a,b}=n$ and $\nu_{u_1}^{q,a,b}=0$.
Tracing out $B$ gives $\rho_A=\bigoplus _qp_q\rho_A^{(q)}$, where $p_q=\sum_{a,b}p_{q,a,b}$, and 
\begin{align}\label{rho_q}
\begin{aligned}
\big(\rho_A^{(q)}\big)_{\!a,a'}[\phi_A,\phi_A']
&=\sum_b\sqrt{p_{a,b|q}\,p_{a'\!,b|q}}\ \exp\!\left[-\frac{\eta}{8\pi}(a-a')^{\!\mathsf T}\mathsf F\,(a-a')\right]\\
&\qquad\times\rho_0\!\left[\phi_A+c_A^{q,a,b}+
\mathsf V(a-a')
;\phi'_A+c_A^{q,a'\!,b}-\mathsf V(a-a')\right]\, .
\end{aligned}
\end{align}
Here $p_{a,b|q}=p_{q,a,b}/p_q,$ and
\begin{equation}\label{eq:R_and_V}
    \mathsf F=\mathsf N^\mathsf T(\mathsf K_{II}/\mathsf K_{AA})\,\mathsf N \, ,\qquad 
\mathsf V =\frac12(\mathsf K_{AA})^{-1}\mathsf K_{AB}\,\mathsf N\, ,
\end{equation}
where $\sfN$ is defined by $\sfN(a-a')=c_B^{q,a,b}-c_B^{q,a'\!,b}$, which is linear in $a-a'$ since the center is affine in the charges. 
The core $\rho_0$ is still \eqref{eq:rho0}. Unlike the single-interval state, the kernel is not diagonal in $a$: the partial trace sums shifted Gaussians with nontrivial off-diagonal charge blocks.

For Neumann, impose $\Neu_{u_i}^{\tilde\theta_{2i-1}}$ and $\Neu_{v_i}^{\tilde\theta_{2i}}$ on the corresponding links. Interior gauge fixing leaves anchors $\alpha_{A_i}=\phi_{u_i+1}\bmod 2\pi,\ \alpha_{B_i}=\phi_{v_i+1}\bmod 2\pi$ and internal differences $r$. Replacing winding by the anchor momentum labels gives the same state, with the quasiperiodic shifts fixed by the dual boundary values. The regional Fourier transforms establish
\begin{align}\label{eq:PsiNeuKint}
\begin{aligned}
    |\hat\Psi_0^\Neu(\eta,\tilde\theta)\rangle&=(U_A\otimes U_B)|\hat\Psi_0^\Dir(\eta^{-1},\tilde\theta)\rangle\,,\\[.5em]
    \rho_A^\Neu(\eta,\tilde\theta)&=U_A\,\rho_A^\Dir (\eta^{-1},\tilde\theta)\,U_A^\dagger\,.
\end{aligned}
\end{align}
Thus,
\begin{equation}
    p_{q,a,b}^\Dir=\frac{e^{-\frac{\eta}{2\pi} \xi^\sfT_E(\mathsf K/\mathsf K_{II}) \xi_E}}{Z_\Dir}\,,\qquad p_{q,a,b}^\Neu=\frac{e^{-\frac{1}{2\pi\eta}\tilde\xi^{\,\sfT}_E(\mathsf K/\mathsf K_{II})\tilde\xi_E}}{Z_\Neu}\,,
\end{equation}
where $\tilde \xi_E$ is built from the dual boundary values and the momentum labels exactly as $\xi_E$ is built from $\theta$ and the windings. We use Dirichlet kernels below and obtain Neumann by this duality.

\subsubsection{R\'enyi-$n$ entropy}\label{sec:2.3.2}
For integer $n\ge 2$, cyclic sewing evaluates the moments and hence the R\'enyi entropies without diagonalizing \eqref{rho_q}.
Writing $\Psi_{q,a,b}=\sqrt{p_{q,a,b}}\,\psi_{q,a,b}$, we have
\begin{equation}\label{eq:TrRhoAn}
    \Tr \,\rho_A^n= \sum_{q,\{a_s,b_s\}}\int 
    \prod_{s=1}^n
    d\phi_{A,s}\,d\phi_{B,s}\,
    \Psi_{q,a_s,b_s}[\phi_{A,s},\phi_{B,s}]\,\Psi^*_{q,a_{s+1},b_s}[\phi_{A,s+1},\phi_{B,s}]\, ,
\end{equation}
where $ a_{n+1}= a_1$ and $\phi_{A,n+1}=\phi_{A,1}$. Each complementary configuration is shared by adjacent factors.

For homogeneous boundary values, collect the real fields and charges into
\begin{equation}
X=(\phi_{A,1},\phi_{B,1},\dots,\phi_{A,n},\phi_{B,n})\in\mathbb R^{n(N-2k)}\,,\quad t=(q,a_1,b_1,\dots,a_n,b_n)\in \Z^{1+2n(k-1)}\, .
\end{equation}The sewn quadratic form is $X^\sfT\sfH_{n,N}X+4\pi X^\sfT \mathsf B_{n,N}t+4\pi^2t^\sfT\mathsf C_{n,N}t$, with overall coefficient $\eta/4\pi$ and matrices defined in Appendix~\ref{app:A.3}. Gaussian integration upon completing the square gives $\mathsf S_{n,N}=\mathsf C_{n,N}-\mathsf B_{n,N}^\sfT\sfH_{n,N}^{-1}\mathsf B_{n,N}$ in $Z_{n,N} \propto \sum_{t\in \Z^{1+2n(k-1)}}e^{-\pi \eta\, t^\sfT \sfS_{n,N}t}$. Then
\begin{equation}\label{eq:TrRhoDirNeuANn1}
    \Tr \big(\rho_{A,N}^{\Dir/\Neu}\big)^n=\frac{Z_{n,N}}{(Z_{1,N})^n} =\frac{(\det \sfH_{1,N})^{n/2}}{(\det \sfH_{n,N})^{1/2}}\frac{\Theta(0|i\eta^{\pm 1} \mathsf S_{n,N})}{\Theta(0|i\eta^{\pm 1} \mathsf S_{1,N})^n}\, ,
\end{equation}
where upper signs denote Dirichlet. The determinant is the common Gaussian moment; the theta quotient retains compactness. Nonzero boundary values shift the charge sum but not the continuum terms below.

Take $N\to \infty$ with $k,n,\eta$ and the distinct endpoint fractions fixed. Writing $a_s=a_n+\ell_s^A,\ b_s=b_n+\ell_s^B$, with $\ell_n^A=\ell_n^B=0$, separates $2k-1$ broad common charges from $2g$ relative charges, $g=(n-1)(k-1)$. The common charges spread logarithmically with $N$, like the single-interval winding; the relative charges cost finite energy, since moving charge between replicas forces the Gaussian fields to respond across the cuts. Appendix \ref{app:A.3} derives their finite response matrix $\sfM_{k,n}$ \eqref{eq:Mk,n} and the period determinant $\mathcal J_\alpha$ \eqref{eq:Jalpha} by relaxing the Gaussian fields at fixed charges. In particular,
\begin{align} \label{eq:TrRhoDirNeuANn}
 \Tr \big(\rho_{A,N}^{\Dir/\Neu}\big)^n&=
 \big(\Tr\, \rho_{0,N}^n \big)\Bigg[\sum_{q,a,b}\big(p_{q,a,b}^{\Dir/\Neu}\big)^n\Bigg]\Theta(0|i\eta^{\pm1} \mathsf M_{k,n})\big[1+o(1)\big]\,.
\end{align}
The appendix specifies every matrix entry through one-dimensional endpoint integrals; the $2g$ integers are the cycle windings of the replica surface. After combining the common charges and Gaussian normalization, the universal factor is
\begin{equation}\label{eq:Fkn}
  \cF^{\Dir/\Neu}_{k,n}(\eta)=  \cF_{k,n}(\eta)=\frac{\eta^{g/2}\,\Theta(0|i\eta \mathsf M_{k,n})}{\Big[\prod_{j=1}^{n-1} \mathcal J_{j/n}\Big]^{1/2}}\, .
\end{equation}
Poisson resummation gives the equality of prescriptions and $\cF_{k,n}(\eta)=\cF_{k,n}(\eta^{-1})$. The continuum entropies are
\begin{equation}\label{eq:SnDirNeu(A)}
\begin{aligned}
    S_n^{\Dir/\Neu}(A)&=\sum_iS_n^{\Dir/\Neu}(A_i)+\frac{n+1}{6n}\sum_{i<j}\log(1-\X_{ij})-\frac{\log \cF_{k,n}(\eta)}{n-1}+o(1)\,,\\[.5em]
    S_n^{\Dir/\Neu}(A_i)&=\frac{n+1}{6n}\pi \Lambda_i-\frac{1}{2}\log 2 \mp \frac{1}{2}\log \eta +\varsigma_{n}+o(1)\,,
\end{aligned}
\end{equation}
where
\begin{equation}
\X_{ij}=\frac{\sin[\frac{\pi}{N}(v_i-u_i)]\sin[\frac{\pi}{N}(v_j-u_j)]}{\sin[\frac{\pi}{N}(u_j-u_i)]\sin[\frac{\pi}{N}(v_j-v_i)]}\, ,\quad
    \Lambda_i=\frac{1}{\pi} \log \bigg[\frac{4e^{\gamma_\mathrm E} N}{\pi}\sin \frac{\pi(v_i-u_i)}{N}\bigg]\,,
\end{equation} and $\varsigma_{n}$ is the common endpoint correction in Appendix \ref{app:A.3}. Thus $S_n^\Neu(A;\eta)-S_n^\Dir(A;\eta)=k\log \eta+o(1)$. This recovers \cite{Coser:2013qda}, retaining the boundary terms and requiring no continuation in $n$.

\subsubsection{von Neumann entropy}\label{sec:2.3.3}
The off-diagonal part in \eqref{rho_q} is suppressed at large $\eta$, but small matrix elements alone do not control entropy. Dephase the $a$ blocks:
\begin{align}
\mathcal D\rho_A^{(q)}=\bigoplus_a p_{a|q}\,\rho_A^{(q,a)}\,,
\end{align}
where
\begin{align}
\rho_A^{(q,a)}=\sum_b p_{b|q,a} \, \rho_A^{(q,a,b)}\,,\qquad
\rho_A^{(q,a,b)}=T(-c_A^{q,a,b})\,\rho_0\, T(-c^{q,a,b}_A)^\dagger\,.
\end{align}
Define the dephasing correction $\Delta_\mathrm{deph}^{(q)}\coloneqq
 S(\mathcal D\rho^{(q)}_A)-
 S(\rho^{(q)}_A)
\ge 0$. Since $\rho_A^{(q,a)}$ is a mixture of unitarily equivalent Gaussian states labeled by $b$, we introduce the corresponding Holevo quantity
\begin{equation}
\chi_A^{(q,a)}=S(\rho_A^{(q,a)})-\sum_b p_{b|q,a}\,S(\rho_A^{(q,a,b)})=S(\rho_A^{(q,a)})-S(\rho_0)\,.
\end{equation}
Since $0\le \chi_A^{(q,a)}\le H(\mathsf b|q,a)$, the mixture correction $\Delta_\mathrm{mix}^{(q,a)}\coloneqq H(\mathsf b|q,a)-\chi_A^{(q,a)}$ is also nonnegative. Averaging $\Delta_\mathrm{deph}=\sum_q p_q \,\Delta_\mathrm{deph}^{(q)}$ and $\Delta_\mathrm{mix}=\sum_{q,a} p_{q,a}\, \Delta_\mathrm{mix}^{(q,a)}$, respectively, gives the exact decomposition
\begin{align}\label{SrhoA}
 S(\rho_A)= H(\mathsf {q,a,b})+ S(\rho_0)-\Delta_\mathrm{deph}-\Delta_\mathrm{mix}\,.
\end{align}
The first two terms are the entropy the state would have if every label $(q,a,b)$ were a distinguishable classical alternative. The two corrections measure how far it is from that: $\Delta_\mathrm{deph}$ accounts for the coherence between $a$ sectors, and $\Delta_\mathrm{mix}$ for the overlap between the translated Gaussian states labeled by $b$.
The mixture correction can be interpreted as the dephasing correction of the Gram operator, defined as
\begin{align}
\tilde\rho_A^{(q,a)}\coloneqq\sum_{b,b'}\sqrt{p_{b|q,a}\,p_{b'|q,a}}\ |b\rangle\langle b'|\otimes \rho_0^{1/2}\,T(-c_A^{q,a,b})^\dagger\, T(-c_A^{q,a,b'})\,\rho_0^{1/2}\,.
\end{align}
It has the same nonzero spectrum as $\rho_A^{(q,a)}$, while its $b$-dephased form is $\mathcal D\tilde \rho_A^{(q,a)}=\bigoplus_b p_{b|q,a}\rho_0$.

There is also direct entropy control at large radius. Each fixed-$q$ sector of the cut state is pure, so the entropies of $\rho_A^{(q)}$ and $\rho_B^{(q)}$ agree, and likewise at fixed $(q,a)$; comparing the two sides identifies $\Delta_\mathrm{deph}=H(\mathsf a|\mathsf q,B)$, the conditional entropy of $a$ given $q$ and the quantum system $B$. At large $\eta$, the Gaussian fluctuations shrink while the charge-dependent centers remain separated, making different values of $a$ increasingly distinguishable through measurements on $B$.

By data processing, measuring $(b,\phi_B)$ gives
$0\le \Delta_\mathrm{deph}\le H(\mathsf a|\mathsf q,\mathsf b,\upphi_B)$. The monotonicity of R\'enyi entropies, $H=H_1\le H_{1/2}$, together with the concavity of log, gives
\begin{equation}
H(\mathsf a|\mathsf q,\mathsf b,\upphi_B)\le \log\,\sum_{q,b}\int d\phi_B\bigg(\sum_a\sqrt{p_{q,a,b}\,p(\phi_B|q,a,b)}\bigg)^{\!2}\,,
\end{equation}
where the Gaussian probability density is given by
\begin{equation}
\begin{aligned}
p(\phi_B|q,a,b)&=\int d\phi_A\,|\psi_{q,a,b}[\phi_A,\phi_B]|^2
\\
&=\mathcal N\exp\bigg[-\frac{\eta}{2\pi}(\phi_B+c_B^{q,a,b})^\mathsf T(\mathsf K_{II}/\mathsf K_{AA})(\phi_B+c_B^{q,a,b})\bigg]\,.
\end{aligned}
\end{equation}
Since the Gaussian centers are affine in $(q,a,b)$ and the covariance is charge-independent, setting $d=a-a'$ and applying the Cauchy--Schwarz inequality yields
\begin{equation}
H(\mathsf a|\mathsf q,\mathsf b,\upphi_B)\le\log\,\sum_{d}\int d\phi_B\sqrt{p(\phi_B|0,0,0)\,p(\phi_B|0,d,0)}\,.
\end{equation}
Evaluating the Gaussian overlap, we obtain
\begin{equation}
0\le \Delta_\mathrm{deph}\le \log\Theta\bigg(0\bigg|\frac{i\eta}{8\pi^2}\mathsf F\bigg)\,,
\end{equation}
with $\mathsf F$ defined in \eqref{eq:R_and_V}. The bound vanishes exponentially as $\eta\to\infty$.
Similarly, the mixture correction admits a conditional entropy interpretation, $\Delta_\mathrm{mix}=H(\mathsf b|\mathsf q,\mathsf a,A)$. Measuring $\phi_A$ at fixed $(q,a)$ yields an analogous exponential bound on $\Delta_\mathrm{mix}$.

Thus, both corrections are exponentially suppressed at large $\eta$. This suppression persists in the continuum limit, since the matrix $\mathsf F$ and its counterpart under $A\leftrightarrow B$ converge to positive matrices determined by the charge response in Appendix \ref{app:A.3}. The exponential suppression holds for fixed endpoint geometry and is not uniform as endpoints merge. For Neumann, the corresponding limit is $\eta\to0$.

\paragraph{Shannon entropy $ H(\mathsf {q,a,b})$:}
The Shannon entropy can be expressed in terms of the partition function as
\begin{equation}
 H(\mathsf {q,a,b})=(1-\eta\partial_\eta)\log Z\, ,\qquad Z=\sum_{q,a,b}\exp\!\left[-\frac{\eta}{2\pi}(\xi_E^{q,a,b})\!{}^\mathsf T\!(\mathsf K/\mathsf K_{II})\,\xi_E^{q,a,b}\right] \, .
\end{equation}
In the partition function, we change  variables from $(q,a,b)$ to $\nu_E\in\mathbb Z^{2k-1}$ such that
$\xi_E^{q,a,b}=\theta_1\mathbf 1+2\pi(0,\nu_E+\delta)$, where $\delta_i=(\theta_i-\theta_1)/2\pi$ for $i=2,\dots,2k$.
If $\mathsf G$ is $\mathsf K/\mathsf K_{II}$ with its first row and column removed, then
\begin{align}
Z&=\sum_{\nu_E}\exp\!\left[-2\pi\eta(\nu_E+\delta)^\mathsf T\mathsf G\,(\nu_E+\delta)\right]
=\frac{\sum_{m}\exp\!\left[-\frac{\pi}{2\eta}m^\mathsf T\mathsf G^{-1}m +2\pi i m^\mathsf T\delta\right]}{\sqrt{\det(2\eta\mathsf G)}}\, .
\end{align}
For fixed endpoint fractions,
\begin{align}
\mathsf G=\frac{k}{\Lambda_N}\left(\mathsf I-\frac{\mathbf 1\mathbf 1^\mathsf T}{2k}\right)+O(\Lambda_N^{-2})\, ,\qquad \det\mathsf G=\frac{1}{2k}\left(\frac{k}{\Lambda_{N}}\right)^{\!2k-1}\big[1+O(\Lambda_N^{-1})\big]\, ,
\end{align}
with $v=\sum_{i=1}^k\,(e_{u_i}-e_{v_i})$,
\begin{align}
\Lambda_N=\frac12\,v^\mathsf T\mathsf K^+v=\sum_{i=1}^k\Lambda_i+\frac{1}{\pi}\sum_{i<j}\log(1-\mathfrak X_{ij})+o(1) \eqqcolon\Lambda+o(1)\,.
\end{align}
The leading Poisson term is independent of $\delta$. Consequently,
\begin{align}
 H^{\Dir/\Neu}(\mathsf{q,a,b})&= 
\frac{2k-1}{2}
\log\frac{e \Lambda\eta^{\mp 1}}{2k}+\frac12\log(2k)+o(1) \, .
\end{align}

\paragraph{Gaussian core $S(\rho_0)$:}
The core has the same spectrum for both prescriptions. Appendix \ref{app:A.3} combines the single-cut reflection phase with propagation between cuts to give
\begin{align}
\begin{aligned}
 S(\rho_0)= \frac{\pi\Lambda}{3}-\frac{2k-1}{2}\log\frac{e\Lambda}{k}-\frac12\log2+k\varsigma_1-\frac{i}{2}\int_{-\infty}^{\infty}{d\omega}\, \frac{\pi\omega}{\sinh^2(\pi\omega)}\log \frac{\cJ_{i\omega}}{\cJ_0}+o(1)\, .
\end{aligned}
\end{align}
For $k=2$ intervals, $\mathcal J_\alpha=F_\alpha(\X)F_\alpha(1-\X)$, recovering the two complementary terms $-C(\X)-C(1-\X)$ calculated explicitly in Appendix \ref{app:A.2.}. The $\log\Lambda$ terms cancel those in the charge entropy.

\paragraph{Compactness correction $\Delta_\mathrm{cpt}$:}
The remaining quantity is
$
\Delta_\mathrm{cpt}=\Delta_\mathrm{deph}+\Delta_\mathrm{mix}$. Its finite-lattice sector corrections obey
\begin{equation}\label{eq:dnlogR}
\Delta_\mathrm{deph}^{(q)}=\partial_n\log R_{\mathrm{deph},n}^{(q)}\Big|_{n=1}\, ,\qquad
\Delta_\mathrm{mix}^{(q,a)}=\partial_n\log R_{\mathrm{mix},n}^{(q,a)}\Big|_{n=1}\, ,
\end{equation}
where
\begin{equation}\label{eq:RdephmixRatios}
R_{\mathrm{deph},n}^{(q)}=\frac{\mathrm{Tr}\,\big(\rho_A^{(q)}\big)^n}{\mathrm{Tr}\,\big(\mathcal D\rho_A^{(q)}\big)^n}\, ,
\qquad
R_{\mathrm{mix},n}^{(q,a)}=
\frac{\mathrm{Tr}\,\big(\rho_A^{(q,a)}\big)^n}{\big(\sum_{b}p_{b|q,a}^n\big)\big(\mathrm{Tr}\,\rho_0^n\big)}\, .
\end{equation}
In the replica sum, dephasing $a$ sets $\ell^A=0$, leaving the principal block $\sfM^{BB}_{k,n}$. Appendix \ref{app:A.3} shows that the conditional normalizations cancel, yielding, at each fixed integer $n\ge 2$,
\begin{equation} \label{eq:RtoTheta}
R_{\mathrm{deph},n}^{(q),\Dir/\Neu} \to \ \frac{\Theta(0|i\eta^{\pm1} \sfM_{k,n})}{\Theta(0|i\eta^{\pm1} \sfM^{BB}_{k,n})}\, , \qquad R_{\mathrm{mix},n}^{(q,a),\Dir/\Neu} \to\ \Theta(0|i\eta^{\pm1}\sfM^{BB}_{k,n})\, .
\end{equation}

These fixed-integer limits do not justify interchanging the continuum limit with $\partial_n|_{n=1}$; we retain \eqref{SrhoA} as the definition at $n=1$. Purity and the local Fourier transform independently imply $\Delta^A_\mathrm{cpt}=\Delta^B_\mathrm{cpt}$ and $\Delta^\Neu_\mathrm{cpt}(\eta)=\Delta^\Dir_\mathrm{cpt}(\eta^{-1})$. Section \ref{sec:largeEta} perturbatively evaluates the corrections through Gaussian overlaps at large radius.

\subsection{Entropy of two disjoint intervals}\label{sec:2.4}

For two intervals the general response can be evaluated in terms of hypergeometric functions. We take $A_1\cup A_2$, with all four cuts Dirichlet or Neumann, and keep their endpoint fractions fixed as $N\to \infty$. The geometry is described by a single cross ratio $\X=\X_{12}$ and $\Lambda=\Lambda_1+\Lambda_2+\pi^{-1}\log(1-\X)$. The three independent charges are now integers $q,a,b$: winding charges for Dirichlet and momentum labels for Neumann.

Mapping the four endpoints to $0,\X,1,\infty$ turns the period integrals of Appendix \ref{app:A.3} into Euler integrals; the periods are Möbius covariant, so one endpoint may be sent to infinity. Evaluating the transfer energy $\mathsf E_\alpha$ of Appendix \ref{app:A.3} \textbf{(ii)} and the period determinant gives
\begin{equation}
   \mathsf E_\alpha=\sin(\pi\alpha) \begin{pmatrix}
        F_\alpha(1-\X)/F_\alpha(\X)& 0\\ 
        0 & F_\alpha(\X)/F_\alpha(1-\X)
    \end{pmatrix}\,,\quad \mathcal J_\alpha=F_\alpha(\X)F_\alpha(1-\X)\,.
\end{equation}

Ordering the $A$ and $B$ relative charges separately, the relative transfers decouple: $i\mathsf M_{2,n}=\Gamma_n(\X)\oplus \Gamma_n(1-\X)$.  Thus the lattice calculation gives the familiar two-interval matrix directly; for more than two intervals, the $A,B$ transfers generally couple.
Substitution in \eqref{eq:Fkn}, followed by Poisson resummation of the complementary factor and $\Theta(0|\Gamma_n(\X))^2=\prod_{j=1}^{n-1}F_{j/n}(\X)\, ,$ reduces $\cF_n^{\Dir/\Neu} (\eta,\X)$ to \eqref{eq:Fn}.

The decoupling of the charge transfers
also simplifies the moment ratios in \eqref{eq:RtoTheta}:
\begin{equation}
    R_{\mathrm{deph},n}^{\Dir/\Neu}(\eta,\X)
    =\Theta(0|\eta^{\pm1}\Gamma_n(\X))\,,
    \qquad
    R_{\mathrm{mix},n}^{\Dir/\Neu}(\eta,\X)
    =\Theta(0|\eta^{\pm1}\Gamma_n(1-\X))\,.
\end{equation}
Thus, the two ratios are exchanged by 
$\X\leftrightarrow 1-\X$.
Assuming that this relation extends to the physical
continuation near $n=1$ and that the continuum limit
commutes with the derivative in \eqref{eq:dnlogR},
we obtain $\Delta_\mathrm{deph}(\eta,\X)=\Delta_\mathrm{mix}(\eta,1-\X)$.

For the von Neumann entropy, we instead use \eqref{SrhoA}. The joint charge entropies are
\begin{equation}
    H^{\Dir/\Neu}(\mathsf {q,a,b})=\frac{3}{2}\log (e\Lambda\eta^{\mp1})-2\log 2+o(1)\,.
\end{equation}
Appendix \ref{app:A.2.} finds that\footnote{We remark that the function $C(\X)$ is the same function $U(\X)$ found in (5.75) of \cite{Arias:2018tmw} for the free chiral current $j=\partial \phi$. For one chirality, the algebra generated by the current on the two intervals has mutual information $-\frac{1}{6}\log (1-\X)+U(\X)$. The correction $U(\X)$ to the universal logarithmic term is not symmetric under $\X\leftrightarrow 1-\X$, reflecting the failure of  Haag duality for that algebra. The Gaussian core of the compact boson instead contains both $C(\X)$ and $C(1-\X)$, as purity requires.}
\begin{align}\notag
S(\rho_0^{\Dir/\Neu})&=S(\rho_0)=  
\frac{\pi\Lambda}{3}-\frac32\log \Lambda +\log 2-\frac32+2\varsigma_1-C(\mathfrak X)-C(1-\mathfrak X)+o(1)\,,\\[.5em]
C(\X)&=\frac{i}{2}\int_{-\infty}^\infty d\omega\,
 \frac{\pi\omega}{\sinh^2(\pi\omega)}\log  F_{i\omega}(\X)\,.
 \end{align}
The logarithm is continued from $\omega=0$, and conjugate frequencies make $C$ real. The constant $2\varsigma_1$ comes from the local lattice endpoints and the two $C$ terms describe the propagation between the four cuts, as in the continuum calculations of \cite{Calabrese:2009ez,Arias:2018tmw}. Adding the charge entropy gives 
\begin{align}\label{eq:S(A1A2)}
\begin{aligned}
S^{\Dir/\Neu}(A_1\cup A_2)&=  
\frac{\pi\Lambda}{3}\mp \frac32\log \eta -\log 2+2\varsigma_1-C(\mathfrak X)-C(1-\mathfrak X)
\\[.25em]
&\qquad-\Delta_\mathrm{cpt}^{\Dir/\Neu} (\eta,\X)+o(1)\,.
\end{aligned}
\end{align}
Subtracting the two-interval entropy from the single-interval entropies yields the boundary-independent mutual information
\begin{align}
\begin{aligned}
    I^{\Dir/\Neu}(A_1:A_2)&=-\frac{1}{3}\log(1-\X)+f(\eta,\X)\,,\\
    f(\eta,\X)&=\pm\frac{1}{2}\log\eta+C(\X)+C(1-\X)+ \Delta_\mathrm{cpt}^{\Dir/\Neu}(\eta,\X)\,.
\end{aligned}
\end{align}
Equivalently, $\Delta_\mathrm{cpt}^\Neu-\Delta_\mathrm{cpt}^\Dir=\log \eta$, consistent with the absolute entropy difference $2\log \eta$. The relation $f=\partial_n\log \cF_n\big|_{n=1}$ refers to the physical continuation, not one justified by the integer moments alone. At $\eta=1$, $\cF_n=1$ and $f(1,\X)=0$. The following sections study $f$ at special radii and near decompactification.

\section{Entropy perturbatively}\label{sec:perturbative}
The decomposition of Section~\ref{sec:2.3.3} isolates all radius dependence beyond $\pm \frac{1}{2}\log \eta$ in $\Delta_\mathrm{cpt}$. We evaluate it perturbatively in two regimes: at large radius, as an expansion in Gaussian overlaps about the noncompact boson (Section~\ref{sec:largeEta}), and near the self-dual radius, as the curvature of $f$ in $\log \eta$ (Section~\ref{sec:susceptibility}).

\subsection{Large radius ($\eta\gg 1$)}\label{sec:largeEta}
The decomposition in  Section \ref{sec:2.3.3} separates the noncompact answer from two corrections: $\Delta_\mathrm{deph}$ for the coherence between the relative-charge sectors and $\Delta_\mathrm{mix}$ for the overlap between translated Gaussian states.  At large $\eta$, these effects are suppressed. We calculate $\Delta_\mathrm{mix}$ using the Gram operator $\tilde \rho_A^{(q,a)}$ and recover $\Delta_\mathrm{deph}$ by exchanging the two intervals with their complement. The calculation below uses Dirichlet cuts, and the resulting mutual information also applies to Neumann cuts, as established in Section \ref{sec:2.4}.

We consider a trace-preserving perturbation of a positive operator,
\begin{align}
M_\lambda=M_0+\lambda V\, ,\qquad
M_0>0\, ,\qquad 
\mathrm{Tr}\,V=0\, .
\end{align}
The von Neumann entropy has the perturbative expansion
\begin{equation}
S(M_\lambda)=S(M_0)+\sum_{r=1}^\infty\frac{\lambda^r}{r!}\,\mathrm \partial_\lambda ^r S(M_\lambda)\Big|_{\lambda=0}\,.
\end{equation}
Expanding the logarithm through its resolvent gives, for $r\ge 2$,
\begin{align}
\partial_\lambda^r S(M_\lambda)\Big|_{\lambda=0}=
(-1)^{r-1}(r-1)!\int_0^\infty dz\ \mathrm{Tr}\Big[\big(V(M_0+z)^{-1}\big)^r\Big]\,.
\end{align}
For the mixture correction, take
\begin{equation}
    M_0=\cD\tilde\rho_A =\bigoplus_bp_b\rho_0\, ,\qquad V=\tilde\rho_A-M_0 \, ,
\end{equation}
temporarily suppressing the fixed $q,a$ labels. The perturbation is off-diagonal in $b$, so $\partial_\lambda S(M_\lambda)\big|_{\lambda=0}=-\Tr (V\log M_0)=0$. Since $\Delta_\mathrm{mix}=S(M_0)-S(M_1)$, the coefficients of its expansion are
\begin{equation}\label{eq:Delta_mix[r]}
    \Delta_\mathrm{mix}^{[r]}=\frac{(-1)^r}{r}\int_0^\infty dz\ \Tr \big[\!\left(V(M_0+z)^{-1}\right)^r\big]\,,\qquad r\ge 2\,.
\end{equation}
These identities can first be used with finite oscillator and charge cutoffs. We organize the continuum calculation order by order in the overlaps; a finite truncation does not require convergence of the entire Taylor series at $\lambda=1$.

To evaluate the resolvent integral, we introduce the spectral decomposition
$
M_0=\sum_i \mu_i|i\rangle\langle i|$ with $ V_{ij}=\langle i|V|j\rangle$. Then
\begin{align}
\int_0^\infty dz\ \mathrm{Tr}\Big[\big(V(M_0+z)^{-1}\big)^r\Big]=
\sum_{i_1,\dots,i_r}V_{i_1i_2}\cdots V_{i_ri_1}
\int_0^\infty\frac{dz}{(\mu_{i_1}\!+z)\cdots(\mu_{i_r}\!+z)}\, .
\end{align}
The Mellin transform of $(1+x)^{-1}$ converts this integral into products of fractional powers. In the normalization convenient below,
\begin{align}\label{eq:intdzaaa}
\int_0^\infty dz
\frac{a_1\cdots a_r}{(a_1+z)\cdots(a_r+z)}
=\frac{1}{2(2\pi)^{r-2}}\int_{\mathbb R^r}
\frac{dt_1\cdots dt_r\ \delta(\sum_jt_j)}{\prod_{j=1}^r\sin(\pi/r+it_j)} \prod_{j=1}^r a_j^{\frac{1}{r}+\frac{it_j}{\pi}}\,,
\end{align}
with $a_j>0$. Indeed, invert $\int_0^\infty dx\, \frac{x^{s-1}}{1+x}=\frac{\pi}{\sin \pi s}$ on $\Re s=1/r$; the remaining $z$ integral is $2\pi^2\delta (\sum_j t_j)$. This fixes the prefactor without evaluating the spectrum explicitly. At second order, \eqref{eq:Delta_mix[r]} and \eqref{eq:intdzaaa} give
\begin{equation}
    \Delta_{\mathrm{mix},N}^{[2]}=\frac{1}{4}\int_{-\infty}^\infty \frac{dt}{\cosh^2 t} \sum_{m\neq 0} \left(\sum_b p_{b+m}^{\frac{1}{2}+\frac{it}{\pi}}p_b^{\frac{1}{2}-\frac{it}{\pi}}\right) \Tr\left( \rho_0^{\frac{1}{2}+\frac{it}{\pi}}T_b^m \rho_0^{\frac{1}{2}-\frac{it}{\pi}}T^{-m}_b\right)\,,
\end{equation}
where $T_b=T(c_A^{q,a,b+1}-c_A^{q,a,b})$.
The integer $m$ is the change in the compact label between the two factors. At fixed $m,t$, the sum in parentheses tends to one as the charge distribution becomes broad. The Gaussian trace has a finite continuum limit
\begin{equation}
\begin{aligned}
    &\Tr\left( \rho_0^{\frac{1}{2}+\frac{it}{\pi}}T_b^m \rho_0^{\frac{1}{2}-\frac{it}{\pi}}T_b^{-m}\right)
    \ \to\ e^{-2\eta m^2 \cW_{1-\X}(t)}\,,
\end{aligned}
\end{equation}
where the displacement kernel is given by
\begin{equation}\label{eq:W1-X(t)}
\begin{aligned}
    \cW_{1-\X}(t)
    &=\lim_{N\to\infty}\frac{1}{4\pi}\sum_r \frac{d_r^2\coth(\pi\omega_r)}{\coth[\pi\omega_r(\frac12+\frac{it}{\pi})]+\coth[\pi\omega_r(\frac12-\frac{it}{\pi})]}\\[.5em]
    &=\cosh t\int_0^\infty \frac{du}{\cosh^2 u}\cos\bigg(\frac{2tu}{\pi}\bigg) \frac{F_{\frac{1}{2}+\frac{iu}{\pi}}(\X)}{F_{\frac{1}{2}+\frac{iu}{\pi}}(1-\X)}\,.
\end{aligned}
\end{equation}
Here the spectral sum follows from evaluating the trace in the core-mode basis.
Appendix \ref{app:A.4} defines $d_r$ and  obtains the integral representation from the same charge response used for the Rényi moments, continued to $\alpha =\frac{1}{2}+\frac{iu}{\pi}$.

The second-order contribution is therefore
\begin{equation}\label{eq:Delta_mix[2]}
    \Delta_{\mathrm{mix}}^{[2]}(\eta,\X)=\int_0^\infty \frac{dt}{\cosh^2 t}\sum_{m=1}^\infty e^{-2\eta m^2\cW_{1-\X}(t)}\,.
\end{equation}
It is positive, as expected for the entropy increase produced by replacing overlapping states with distinguishable sectors. The unit changes $m=\pm 1$ give its leading large-radius term; larger changes have an additional quadratic cost in the exponent. The complementary construction gives $\Delta_\mathrm{deph}(\eta,\X)=\Delta_\mathrm{mix}(\eta,1-\X)$, with the equality explained in Section~\ref{sec:2.4}. Thus the leading overlap approximation to $f$ is
\begin{equation}\label{eq:fwithCorrection}
    f(\eta,\X)\simeq \frac{1}{2}\log \eta + C(\X)+C(1-\X)+\int_0^\infty \frac{dt}{\cosh ^2 t} \left[e^{-2\eta \cW_{\X}(t)}+e^{-2\eta \cW_{1-\X}(t)}\right]\,.
\end{equation}
The first three terms are the decompactified answer, with divergent radius dependence retained. The fourth gives the leading-order compactness correction.

Higher orders have a direct interpretation as closed sequences of compact shifts. Put $s_j=\frac1r+\frac{it_j}{\pi}$ and $\sigma_{j\ell}=s_{j+1}+\cdots +s_\ell$ for $j<\ell$. Gaussian integration, or equivalently Wick contraction of oscillator translations, gives
\begin{equation}\label{eq:Tr(prodRho0Tm)}
    \Tr \left(\prod_{j=1}^r \rho_0^{s_j} T^{m_j}_b\right)\ \rightarrow\ \exp \!\left[ 2\eta \sum_{j<\ell} m_jm_\ell\, \cW_{1-\X}\bigg(i\pi \bigg(\frac{1}{2}-\sigma_{j\ell}\bigg)\!\bigg)\right]\, .
\end{equation}
Here $\sum_js_j=1$ and $\sum_jm_j=0$. The zero sum of the $m_j$ closes the trace; $m_j\neq 0$ selects an off-diagonal block at every insertion. The common $b$ sum again tends to one. Substituting into  \eqref{eq:Delta_mix[r]} yields 
\begin{equation} \label{eq:Delta_mix[r]2}
\begin{aligned}
    \Delta_\mathrm{mix}^{[r]}&=\frac{(-1)^r}{2r(2\pi)^{r-2}}\int_{\R^r}
\frac{dt_1\cdots dt_r\, \delta(\sum_jt_j)}{\prod_{j}\sin(it_j+\pi/r)} 
\\[.25em]
&\qquad\times\sum_{\substack{
m_1,\dots,m_r\in\mathbb Z\setminus\{0\}\\
m_1+\dots+m_r=0
}} \exp \!\left[2\eta \sum_{j<\ell} m_jm_\ell\, \cW_{1-\X}\bigg(i\pi \bigg(\frac{1}{2}-\sigma_{j\ell}\bigg)\!\bigg)\right]\, .
\end{aligned}
\end{equation}
The fractional-power traces fix  the analytic continuation of $\cW$ in this expression. Complex conjugation is equivalent to reversing the integration variables and the sequence of insertions, so every coefficient is real. Equation \eqref{eq:Delta_mix[r]2} specifies the higher-order corrections without a replica continuation. For instance, three nonzero shifts summing to zero require at least one $|m_j|\ge 2$. The first correction beyond second order constructed entirely from unit shifts occurs at fourth order, with two $+1$ and two $-1$ insertions; it is obtained by restricting the sum in \eqref{eq:Delta_mix[r]2} accordingly. The order in the overlap expansion and the ordering of exponential scales should be kept distinct.

At $\X=1/2$, the hypergeometric ratio in \eqref{eq:W1-X(t)} is one and $\cW_{1/2}(t)=t\coth t$. The unit-shift term in \eqref{eq:Delta_mix[2]} then has the simple large-$\eta$ limit 
\begin{equation}
    \Delta_\mathrm{mix}^{[2],|m_i|=1}(\eta,1/2)=\sqrt{\frac{3\pi}{8\eta}}\,e^{-2\eta}\big[1+O(\eta^{-1})\big]\, .
\end{equation}
This follows from $t\coth t=1+t^2/3+O(t^4)$: the contributing translations are concentrated near $t=0$. It exhibits both exponentially small compact overlap and its Gaussian prefactor. The two complementary contributions are equal in this geometry. %

\begin{figure}[h!]
    \centering
    \includegraphics[width=\textwidth]{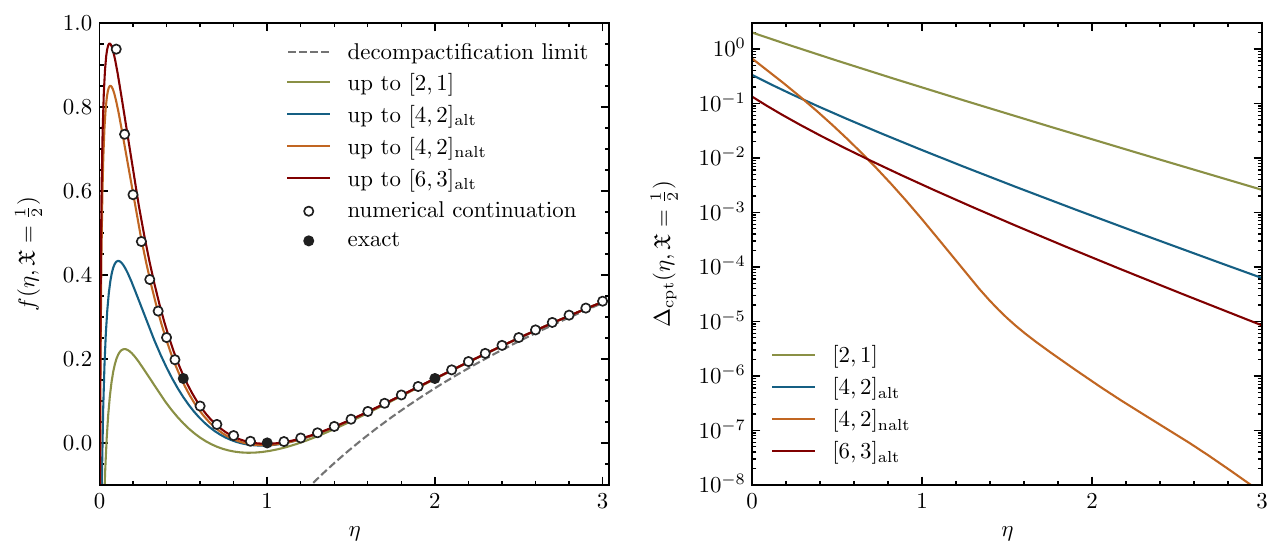}
    \caption{Left: $f(\eta,\X)$ at $\X=\tfrac12$, comparing the decompactification limit and the corrections through $[2,1]$, $[4,2]_\mathrm{alt}$, $[4,2]_\mathrm{nalt}$,  $[6,3]_\mathrm{alt}$ classes with the numerical result obtained through the method of Appendix \ref{app:B} and the exact values at $\eta=\frac{1}{2},1,2$. Right: Compactness corrections $\Delta_\mathrm{cpt}(\eta,\mathfrak X)$ at $\mathfrak X=\tfrac12$ from the same classes. }
    \label{fig:fNLO}
\end{figure}

The full series contains infinitely many contributions from different $m$-shift configurations. We group configurations that yield identical contributions into the same class. We first organize them by the length $r$ of $m$ and further classify them by $M=\frac12\sum_i m_i^2\in\mathbb Z^+$. Although $r$ and $M$ do not completely specify a class, they provide a useful starting point for the classification. Here, we restrict our attention to the first few classes, labeled by $[r,M]$, with the subscripts ``alt'' and ``nalt'' distinguishing alternating and non-alternating configurations, respectively:
\begin{align}
\begin{aligned}
[2,1]\colon\ m&=\pm(+1,-1)\, ,
\\[.25em]
[4,2]_\mathrm{alt} \colon\ m&=\pm(+1,-1,+1,-1)\, ,
\\[.25em]
[4,2]_\mathrm{nalt}\colon \ m&=\pm(+1,+1,-1,-1) \,,\, \pm(+1,-1,-1,+1)\, ,
\\[.25em]
[6,3]_\mathrm{alt} \colon\ m&=\pm(+1,-1,+1,-1,+1,-1)\, .
\end{aligned}
\end{align}
Figure \ref{fig:fNLO} shows the contributions of these four classes of corrections to the mutual information. Which class dominates is not fixed by $r$ or $M$ alone and depends on both $\eta$ and $\X$. At $\X=\frac{1}{2}$, for instance, $[4,2]_\mathrm{nalt}$ exceeds $[6,3]_\mathrm{alt}$ only for $\eta \leq 0.7$, while alternating classes dominate at larger $\eta$.

\subsection{Near the self-dual radius ($\eta\sim1$)}\label{sec:susceptibility}

At the self-dual radius, $f(1,\X)=0$. We now ask how the mutual information changes when the radius is varied slightly. The natural parameter is $s=\log \eta$. T-duality sends $s\mapsto -s$, so the leading response is quadratic
\begin{equation}\label{eq:f(es,X)}
    f(e^s,\X)=c_2(\X)s^2+O(s^4)\,,\qquad 
    c_2(\X)=  \frac12\,  \partial_s^2 I_{A_1:A_2}(e^s,\X)\big|_{s=0}\,.
\end{equation}
Thus, $c_2$ measures the sensitivity of the correlations between the two intervals to a change of the compactification radius. In the continuum, this deformation is generated by the exactly marginal operator $\partial \phi\, \bar \partial \phi$; on the lattice, it moves the XXZ chain away from its isotropic point. The result is \eqref{eq:c2(X)}. As we show, $c_2(\X)$ is  positive for $0<\X<1$ and largest at 
$\mathfrak X=1/2$, so the mutual information grows on both sides of the self-dual radius. %

We obtain $c_2$ in three steps. Expanding in $s$ first reduces the problem to the mean and variance of a quadratic charge energy. At $\eta=1$, these become correlators of a free chiral fermion on the replica surface. The resulting sums over replica modes then continue explicitly to $n\to1$. The order is what makes the calculation possible: expanding in the radius before taking the entropy limit means that only two charge cumulants are needed, and no theta function of changing dimension has to be continued.

The lattice construction makes the starting point transparent. The entanglement spectrum of the Gaussian core is independent of $\eta$, while the weights of the compact configurations change. In the moments of Section \ref{sec:2.4}, this means that $\eta$ enters only through theta functions. Define
\begin{equation}
    E_n(m)=\pi m^\sfT \mathrm{Im}(\Gamma_n)\, m\,,\qquad L_n(s)=\log \sum_{m\in \Z^{n-1}}e^{-e^s E_n(m)}\,,
\end{equation}
so that \eqref{eq:Fn} reads $\log \cF_n(e^s,\X)=L_n(s)+L_n(-s)-2L_n(0)$.
The cyclic symmetry of the replicas is made explicit by appending $m_0=0$ and writing
\begin{equation}
    \hat m_p=\frac{1}{\sqrt{n}}\sum_{I=1}^{n-1}e^{-2\pi ipI/n}m_I\,,\quad E_n=\sum_{p=1}^{n-1}\lambda_{p}|\hat m_p|^2\,,\quad \lambda_{p}=2\pi \sin\!\bigg(\frac{\pi p}{n}\bigg)\frac{F_{p/n}(1-\X)}{F_{p/n}(\X)}\,.
\end{equation}
The eigenvalues $\lambda_p$ are determined by the same periods that enter the charge response in Section \ref{sec:2.4}. The Fourier modes diagonalize the quadratic energy, but they do not turn the integer sum into independent continuous Gaussian integrals. 

In the following, expectation values are taken with respect to  the normalized discrete Gaussian measure $e^{-E_n(m)}/\Theta(0|\Gamma_n)$, and $\kappa_1=\langle E_n\rangle$ and $\kappa_2=\operatorname{Var}(E_n)$ denote the first two cumulants of the charge energy.
Differentiating $L_n(s)$ twice gives
\begin{equation}\label{eq:L''n(0)}
    L_n''(0)= \kappa_2-\kappa_1\,,\qquad c_2(\X)=\partial _n(\kappa_2-\kappa_1)\big|_{n=1}\,.
\end{equation}
The subtraction carries the physics. If the integer sum were replaced by a continuous Gaussian integral, $L_n$ would be linear in $s$ and the variance would equal the mean. The susceptibility therefore measures how the discreteness of the compact charges deforms their Gaussian statistics. Our task is to compute the second and fourth moments of the charges at $\eta=1$, and then to continue the resulting sums to $n=1$.

At the self-dual radius, these moments are correlators of a free chiral fermion. After mapping the four interval endpoints to $0,\X,1,\infty$ by a M\"obius transformation, the  replica surface $\Sigma_g$ of genus $g=n-1$ is an $n$-sheeted branched cover of the Riemann sphere,  described by the algebraic curve $
\zeta^n=\frac{z(z-1)}{z-\mathfrak X}$, with branch cuts along $A_1=(0,\X)$ and $A_2=(1,\infty)$.
Let $\cA'_I$ denote the clockwise contour encircling the cut $A_1$ on sheet $I$, and define the cumulative cycle $\cA_I=\sum_{J=1}^I\cA'_{J}$. We take $\cB_I$ to be the contour that passes from sheet $I$ to $I+1$ through the cut $A_2$ and returns to sheet $I$ through the cut $A_1$. With this choice, $\{\cA_I,\cB_I\}_{I=1}^g$ forms a canonical homology basis with intersection numbers
\begin{equation}
\cA_I\cdot\cA_{J}=\cB_I\cdot\cB_{J}=0\,,\qquad \cA_I\cdot \cB_{J}=\delta_{IJ}\,.
\end{equation}
In this basis, the period matrix is $\Gamma_n$ of \eqref{eq:Gamma_n}.

Consider a chiral fermion on $\Sigma_g$, antiperiodic on all canonical cycles, with sources on the $\cA$-cycles
\begin{align}
Z_\psi(u)=\int\mathcal D\psi^\dag\mathcal D\psi \, \exp\!\bigg[-\frac{i}{2\pi}\int_{\Sigma_g}  \psi^\dag \bar\partial\psi+\sum_{I=1}^{g}\,u_I\oint_{\mathcal A_I}\psi^\dag\psi\bigg]\, ,
\end{align}
where $\psi$ and $\psi^\dag$ are sections of the spin bundle $K^{1/2}$, locally expressed as half-forms.
Each source term implements a $U(1)$ symmetry line
along $\cA_I$ that twists the fermionic boundary condition
along the dual cycle $\cB_I$ by a phase $e^{-2\pi i u_I}$. The dependence of the chiral fermion partition function
on these twists is encoded in the Riemann theta function
with characteristics \cite{Alvarez-Gaume:1986rcs},
with the lower characteristic shifted from $0$ to $u$.\footnote{The Riemann theta function with characteristics is defined as $$
\Theta  \bigg[{\varepsilon\atop \delta}\bigg](z|\Omega)=\sum_{m\in\mathbb Z^g}\exp\!\bigg[i\pi(m+\varepsilon)^\sfT\Omega(m+\varepsilon)+2\pi i(m+\varepsilon)^\sfT (z+\delta)\bigg]\,.
$$
}
The normalized partition function is thus
\begin{align}
\frac{Z_\psi(u)}{Z_\psi(0)}=\frac{\Theta\Big[{0\atop u}\Big](0|\Gamma_n)}{\Theta(0|\Gamma_n)}=\langle e^{2\pi im^\mathsf T u}\rangle\, .
\end{align}

In this representation, the integer $m_I$ is the period $\frac{1}{2\pi i} \oint_{\mathcal A_I} \mathcal J$ of the current $\mathcal J=\psi^\dagger\psi$. It is the fermion number flowing around $\cA_I$. Derivatives with respect to the sources bring down current insertions. The charge moments therefore become integrated current correlators, while the integer sum is retained exactly. Wick's theorem builds the connected correlators from the fermion propagator on $\Sigma_g$ %
\cite{Enolski:2006}
\begin{equation}
\begin{gathered}
    \sS (P_1,P_2)\coloneqq\langle \psi(P_1)\psi^\dag(P_2)\rangle=\frac{\sqrt{dz_1dz_2}}{n(z_1-z_2)}\,
    \sum_{j=-(n-1)/2}^{(n-1)/2} \left(\frac{\zeta_1}{\zeta_2}\right)^j\,, 
    \\ \langle \mathcal J(P_1)\cdots \mathcal J(P_r)\rangle_\mathrm c =-\sum_{\sigma:r\text{-cycle}}\,\prod_{i=1}^r\mathscr S(P_i,P_{\sigma(i)})\, ,
    \end{gathered}
\end{equation}
where $P=(z,\zeta)$ denotes a point of $\Sigma_g$. The sum over $j$ implements the sheet phases, and the coincident limit is the usual $\sqrt{dz_1dz_2}/(z_1-z_2)$. The Fourier modes $\hat m_p$ are periods of $\cJ$ over the combinations $\hat \cA_p=\frac{1}{\sqrt n}\sum_{I=1}^{n-1}e^{-2\pi ipI/n}\cA_I$.
Since $\Theta(-u|\Omega)=\Theta(u|\Omega)$, all odd-point correlators vanish and only two correlators enter $c_2$. The two- and the four-point functions are
\begin{align}\label{eq:<mmmm>}
\begin{aligned}
\langle \hat m_{p}\hat m_{p'}\rangle&=\delta_{p+p',n}\,\frac{\mathfrak X(1-\mathfrak X)}{4\sin^2(\pi p/n)}F_{p/n}(\mathfrak X)
F'_{p/n}(\mathfrak X)\,,\\
\langle \hat m_{p_1}\hat m_{p_2}\hat m_{p_3}\hat m_{p_4}\rangle_c&=\delta_{p_1+p_2+p_3+p_4,2n} \min_i\{p_i,n-p_i\}\, 
\frac{\mathfrak X(1-\mathfrak X)}{8n^2}\prod_{i=1}^4 \frac{F_{p_i/n}(\X)}{\sin (\pi p_i/n)}\,,
\end{aligned}
\end{align}
where $F_\alpha'=\partial_\X F_\alpha$. The connected four-point function must be kept even though the fermion is free: the current is bilinear in the fermion, so its connected four-point functions need not vanish.

Both lines follow from the propagator, in two different ways. Connected correlators of three or more currents have no coincident singularities, so they are holomorphic at every insertion and expand in the holomorphic differentials $\omega_a=\frac{\zeta^adz}{nz(z-1)}$ with $a=1,\dots,n-1$. Dividing the current correlator by $\prod_i\omega_1(P_i)$ 
leaves
\begin{align}
\frac{\langle \mathcal J(P_1)\cdots \mathcal J(P_r)\rangle_\mathrm c}{\prod_{i=1}^r\omega_1(P_i)}=-\sum_{\sigma:r\text{-cycle}}\,\prod_{i=1}^r\frac{z_i-\mathfrak X}{z_i-z_{\sigma(i)}}\frac{\zeta_i^n-\zeta_{\sigma(i)}^n}{\zeta_i-\zeta_{\sigma(i)}}\, ,
\end{align}
which is a polynomial in $(\zeta_1,\dots,\zeta_r)$ once each $z_i$ is expressed through $\zeta_i$ on the curve. The coefficient of $\zeta_1^{a_1-1}\cdots\zeta_r^{a_r-1}$ in the polynomial is the coefficient of $\omega_{a_1}\cdots\omega_{a_r}$ in the current correlator. The differentials have diagonal periods, 
\begin{equation}\label{eq:period}
\frac{1}{2\pi i}\oint _{\hat \cA_b}\omega_a=\frac{i}{2\sqrt{n}}\,\delta_{ab}\,\frac{F_{a/n}(\X)}{\sin(\pi a/n)}
\, ,
\end{equation}
so the cycle integrals simply attach one such factor to each insertion. For $r=4$, collecting the six 4-cycles gives the second line of \eqref{eq:<mmmm>}. The two-point function instead has a double pole at coincident points, but its residue vanishes:
\begin{equation}
\la\mathcal J(P_1)\mathcal J(P_2)\rangle_\mathrm c
 \overset{P_1\to P_2}{\sim}\frac{dz_1dz_2}{(z_1-z_2)^2}+\mathrm{regular}\, .
\end{equation}
Consequently, integrating over one cycle yields a holomorphic differential in the remaining variable:
\begin{equation}
\oint_{P_1\in\hat{\mathcal A}_p}
\langle\mathcal J(P_1)\mathcal J(P_2)\rangle_{\rm c}
=\frac{\pi\sqrt n\,\mathfrak X(1-\mathfrak X)}
{\sin(\pi p/n)}
F'_{p/n}(\mathfrak X)\,\omega_{n-p}(P_2)\, .
\end{equation}
The remaining cycle integral, evaluated using \eqref{eq:period}, gives the first line of \eqref{eq:<mmmm>}.

Inserting \eqref{eq:<mmmm>} into $\kappa_1=\sum_p\lambda_p\langle |\hat m_p|^2\rangle$ and into the variance gives finite sums over the replica frequencies $\alpha=p/n$, the labels of the Fourier modes $\hat m_p$ over the replica index.
With
\begin{equation}
    \varrho_\X(\alpha)=\frac{\pi \X(1-\X)}{\sin (\pi\alpha)}F'_\alpha(\X)F_\alpha(1-\X)\, ,\qquad  \Phi_\X(\alpha)=\frac{\pi}{\sin(\pi\alpha)}F_{\alpha}(\mathfrak X)F_{\alpha}(1-\mathfrak X)\, ,
\end{equation}
we find
\begin{align}\label{eq:kappa12}
\kappa_1&=\frac{1}{2}\sum_{p=1}^{n-1} \varrho_\X\Big(\frac{p}{n}\Big)\, ,\\
\kappa_2&=\frac12\sum_{p=1}^{n-1} \varrho_\X\Big(\frac{p}{n}\Big)^2+\frac{\mathfrak X(1-\mathfrak X)}{4n}\Bigg(\sum_{p=1}^{n-1}\Phi_\X\Big(\frac{p}{n}\Big)\Bigg)^{\!2}
  -\frac{\mathfrak X(1-\mathfrak X)}{n^2}\!\sum_{\substack{a,b,c\ge 1\\a+b+c=n}}a\,\Phi_\X\Big(\frac{b}{n}\Big)\,\Phi_\X\Big(\frac{c}{n}\Big)\, .
\notag
\end{align}
The first sum in $\kappa_2$ comes from the two pair contractions, and the last two from the connected four-point function. As a check, \eqref{eq:kappa12} agrees with direct evaluation of the theta-function sums for $n=2,3,4$.

The sums continue to $n=1$ through an elementary device. We expand each function in exponentials, $g(\alpha)=\int d\beta\, \hat g(\beta)\,e^{\beta(\alpha-1/2)}$, so that a single sum becomes a finite geometric series, 
$
\sum_{p=1}^{n-1}e^{\beta(p/n-1/2)}={\sinh(\frac{n-1}{2n}\beta)}/{\sinh (\frac{\beta}{2n})}\,,
$ which continues in $n$ directly. Differentiating at $n=1$, using $\frac{\beta/2}{\sinh(\beta/2)}=\frac{1}{2}\int \frac{du}{\cosh ^2 u}\,e^{i\beta u/\pi}$, gives
\begin{equation}
    \partial_n \sum_{p=1}^{n-1} g \left(\frac{p}{n}\right)\Bigg|_{n=1}=\frac{1}{2}\int_{-\infty}^\infty \frac{du}{\cosh ^2 u}g \left(\frac{1}{2}+\frac{iu}{\pi}\right)\,.
\end{equation}
This takes care of $\kappa_1$ and of the first term
in $\kappa_2$. The squared sum vanishes to second order at $n=1$ and drops out. Only the constrained double sum requires a new step. Expanding both factors of $\Phi$ in exponentials makes it a double geometric series, whose derivatives are again elementary,
\begin{equation}
    \partial_n \Bigg[\sum_{\substack{
a,b,c\ge1 \\ a+b+c=n
}}a\,e^{\beta (b/n-1/2)+\gamma(c/n-1/2)}\Bigg]\Bigg|_{n=1}=-\frac{h'(\beta)-h'(\gamma)}{2\sinh[(\beta-\gamma)/2]}\, ,\quad h(\beta)=\frac{\beta/2}{\tanh (\beta/2)}\, .
\end{equation}
Transforming back to recover $\Phi$ turns this into a double integral
\begin{equation}\label{eq:T'1}
    \frac{\X(1-\X)}{4\pi^2}\int_{-\infty}^\infty du\int_{-\infty}^\infty dv\,  \frac{\Phi_\X\big(\tfrac12+\tfrac{iu}{\pi}\big)}{\cosh u}\frac{\Phi_\X\big(\tfrac12+\tfrac{iv}{\pi}\big)}{\cosh v} \frac{u+v}{\sinh(u+v)}\, .
\end{equation}
Two facts collapse it. The kernel factorizes $\frac{u+v}{\sinh (u+v)}=\frac{1}{2}\!\int\! \frac{dt}{\cosh^2 t}\, e^{2i(u+v)t/\pi}$, and the Euler representation of the hypergeometric functions turns each factor into a complete elliptic integral
\begin{equation}\label{eq:HX(u)FT}
    \int_{-\infty}^\infty du \ e^{2iut/\pi}\,\frac{\Phi_\X \big(\tfrac12+\tfrac{iu}{\pi}\big)}{\cosh u}=\frac{2\pi}{\cosh t}\, K\! \left(\sqrt{1-\frac{4\X(1-\X)}{\cosh^2 t}}\right)\,, \quad K(k)=\int_0^{\frac{\pi}{2}}\!\frac{d\theta}{\sqrt{1-k^2\sin^2\theta}}\, .
\end{equation}
Altogether, we arrive at\footnote{On the line $\Re \alpha=\frac{1}{2}$, the two hypergeometric parameters are complex conjugates, so every term in the integrand is real.}
\begin{align}\label{eq:c2(X)}
\begin{aligned}
 c_2(\X)=\int_0^\infty &\frac{dt}{\cosh ^2 t} 
 \left[
\frac{\mathfrak X(1-\mathfrak X)}{\cosh^2 t} K\!\left(\sqrt{1-\frac{4\mathfrak X(1-\mathfrak X)}{\cosh^2 t}}\right)^{\!2}
 \!-\frac12 \varrho_\X\bigg(\frac12+\frac{it}{\pi}\bigg)\varrho_{1-\X}\bigg(\frac12+\frac{it}{\pi}\bigg)\right]\, ,
\end{aligned}
\end{align}
where we used $1-\varrho_\X(\alpha)=\varrho_{1-\X}(\alpha)$, which follows from the hypergeometric Wronskian 
\begin{equation}
F'_\alpha(\mathfrak X)F_\alpha(1-\mathfrak X)+
F_\alpha(\mathfrak X)F'_\alpha(1-\mathfrak X)=\frac{\sin(\pi\alpha)}{\pi\mathfrak X(1-\mathfrak X)}\, .
\end{equation}
The resulting expression makes the symmetry $ c_2(1-\X)=c_2(\X)$ manifest, so that $c_2$
depends on $\X$ only through the combination $\X(1-\X)$. The derivative of $c_2$ 
can be bounded from below as\footnote{We bound the derivatives of the two terms in \eqref{eq:c2(X)} separately.
For the first contribution, we use the inequality
$
\frac{d}{du}\!
\left[uK(\sqrt{1-4u})^2\right]
\geq
\frac12 K(\sqrt{1-4u})^2$, which gives the lower bound $\frac13 K(1-2\X)^2$. For the second, the hypergeometric differential equation and the Wronskian imply $
\frac{d[\varrho_\X(\alpha)\varrho_{1-\X}(\alpha)]}{d[\X(1-\X)]}\le \alpha(1-\alpha)\Phi_\X(\alpha)\le\frac{\sin(\pi\alpha)}{4}\Phi_\X(\alpha)$, for $\Re\alpha=\frac12$. Integrating this inequality using \eqref{eq:HX(u)FT} at $t=0$
gives the upper bound $\frac{\pi}{8}K(1-2\X)$.
}
\begin{equation}
\frac{dc_2}{d[\X(1-\X)]}
\ge \frac13 K(1-2\X)^2-\frac{\pi}{8}K(1-2\X)>0\,.
\end{equation}
Together with $c_2(0)=0$, this establishes that
$c_2(\X)>0$ for $0<\X<1$ and that $c_2$ attains its maximum at $\X=1/2$.

Equation \eqref{eq:c2(X)} determines the leading change of the mutual information on either side of $\eta=1$. Higher even powers of $\log \eta$ involve higher connected cumulants of the charge energy, built from the same current correlators. One can in principle compute them, but we limit ourselves to presenting the $c_2(\X)$ computation. Figure \ref{fig:f1} shows \eqref{eq:f(es,X)} truncated at leading order with the numerical continuation of Appendix \ref{app:B} at different cross ratios.

\begin{figure}[ht!]
    \centering
    \includegraphics[width=0.55\linewidth]{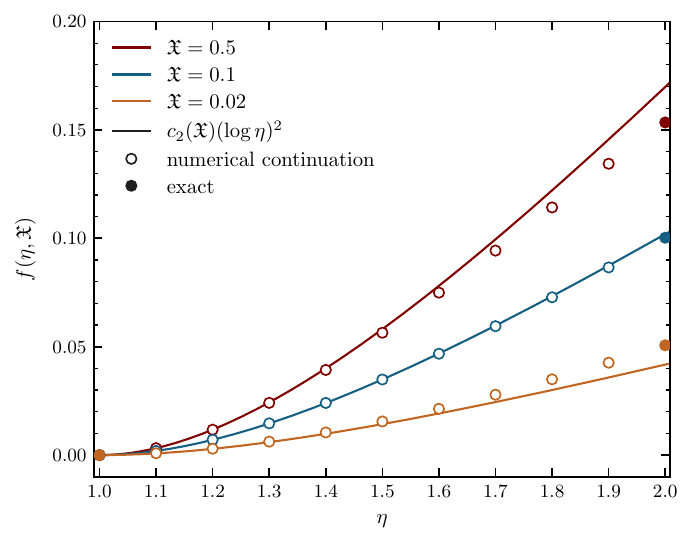}
    \caption{
    The leading-order $f(\eta,\X)\simeq c_2(\X)(\log\eta)^2$, near $\eta=1$, at $\X=0.5,0.1,0.02$, compared to the numerical result obtained through the method of Appendix \ref{app:B} and the exact values at $\eta = 1, 2$.}
    \label{fig:f1}
\end{figure}

\section{The $\Z_2^F$-gauged Dirac fermion ($\eta=2$)} \label{sec:GaugedFermion}
At $\eta=2$, the compact boson is dual to the Dirac theory with gauged fermion parity \cite{Headrick:2012fk}. We denote this theory by $\fB$. Its lattice realization is the critical XX chain. As at every radius, the integer Rényi entropies for the $\Z_2^F$-gauged fermion have long been known in closed form \cite{Furukawa:2008uk,Calabrese:2009ez}, but their continuation to the von Neumann entropy has remained a challenge \cite{DHoker:2020bcv,Shachar:2026mjv,Fagotti:2011ij}. In this section, we find the two-interval mutual information exactly in two ways: directly at $n=1$, and from the integer moments. 
The main ingredients are two topological lines, each wrapped around one interval: the fermion-parity line, whose entropic weight, defined below, measures the correlations between the intervals that gauging removes, and its dual in the gauged theory, whose weight measures those it adds.\footnote{In \cite{CKL2}, we use a similar recipe to find the two-interval logarithmic negativity in the Dirac CFT.}

The lattice already identifies the charges involved in this problem. Inserting the zero modes into \eqref{eq:HamiltonianMV}, a sector with shift charge $m=\sum_x\pi_x$ and winding $w=\sum_x n_x$ has $E_{m,w}-E_{0,0}=\frac{2\pi}{Na}(h+\bar h)$ and $P_{m,w}=\frac{2\pi }{Na}(h-\bar h)$, with $h,\bar h =(m\pm\eta w)^2/4\eta$. At $\eta=2$, these take the fermionic form $h=k_L^2/2, \ \bar h =k_R^2/2$, with
\begin{equation}\label{eq:kLkR}
    k_L=\frac{m}{2}+w\,,\quad k_R=\frac{m}{2}-w\,,\quad (k_L,k_R)\in \Z^2\cup \bigg(\Z+\frac{1}{2}\bigg)^{\!2}\,,\quad k_L-k_R \in 2\Z\,.
\end{equation}
This is the charge lattice of $\fB$ \cite{Headrick:2012fk}: the constraint $k_L-k_R \in 2\Z$ is the parity projection, and the half-integer charges are the twisted sectors. To separate these two effects, let $\fF$ denote the ordinary Dirac fermion with a fixed spin structure, whose charge lattice is $\Z^2$, and $\fO$ the common even subtheory, with charge lattice $D_2=\{(k_L,k_R)\in \Z^2:k_L-k_R\in 2\Z\}$. Thus $\fF\supset \fO\subset \fB $.\footnote{$\fF$ and $\fB$ extend $\fO$ by different cosets of $D_2$: $\fF$ by the integer charges with $k_L-k_R$ odd, and $\fB$ by $(\frac{1}{2},\frac{1}{2})+D_2$, the half-integer charges obeying the same even-difference constraint.}

On $A=A_1\cup A_2$, the algebra $\fO(A)$ is generated by operators with charges in $D_2$ on each interval separately. 
$\fF(A)$ adds operators that are odd on each interval but even overall, such as a fermion bilinear $\psi^\dagger(x_1)\psi(x_2)$, with $x_i\in A_i$: each factor carries a charge of the odd coset, and the pair is neutral.
$\fB(A)$ adds intertwiners \cite{Casini:2019kex}: neutral pairs such as $e^{i\phi(x_1)}e^{-i\phi(x_2)}$, which move a half-integer charge of \eqref{eq:kLkR} from one interval to the other. The lightest such charges, $e^{\pm i\phi}$ with $(k_L,k_R)=\pm (\frac{1}{2},\frac{1}{2})$, have dimension $\frac{1}{4}$. In $\fB$ the intertwiner is a product of local operators; in $\fF$ its two halves are joined by a parity string. On the XX chain, the pair is $\sigma^+$ in one block and $\sigma^-$ in the other, whose Jordan--Wigner string crosses the gap.

Each extension is undone by a $\Z_2$ line wrapped around one interval, a twist acting as the symmetry on that interval alone. In $\fF$ it is the \textit{fermion-parity line}, and in $\fB$ its \textit{dual line}, the half-period shift $\phi\mapsto \phi+\pi$. 
We denote the two lines 
wrapped around $A_1$ by $\Pi_{A_1}=(-1)^{N_{A_1}}$ and $U_{A_1}\, ,$ respectively. They flip the sign of exactly the new operators: the odd bilinears and the intertwiners. Averaging over either twist removes them and returns $\fO(A)$. The two lines are related by gauging: gauging $\Z_2^F$ trades the fermion-parity line for the dual line.\footnote{Gauging $\Z_2^F$ projects onto the parity-even operators, as the parity average does, and adds the twisted sectors; the dual line acts as $e^{i\pi(k_L+k_R)}$, which is $-1$ exactly on these sectors.} The entropy each average adds is the entropic order parameter of its line \cite{Casini:2019kex}, which we also call its weight,
\begin{equation}
    \DIF=I_\fF-I_\fO\,,\qquad \DIB=I_\fB-I_\fO\,.
\end{equation}
Both are nonnegative since the mutual information can only grow when the algebras of the two regions grow. The free fermion has $I_\fF=-\frac{1}{3}\log(1-\X)$ \cite{Casini:2005rm}, while $I_\fB=-\frac{1}{3}\log(1-\X)+f(2,\X)$ by the definition of $f$, so the radius-dependent part of the mutual information is 
\begin{equation}\label{eq:f(2,X)=Gamma-Delta}
    f(2,\X)=\DIB (\X)- \DIF (\X)\,.
\end{equation}
Since $f(1,\X)=0$, the fixed-spin fermion has the two-interval entropies of the self-dual boson \cite{Headrick:2012fk}. Hence $f(2,\X)$ measures exactly what gauging the fermion parity does to the correlations between the intervals: the weight of the boson's line minus the weight of the fermion's.

We first evaluate $\DIF$: folding the two intervals onto one arc and applying triality reduce the parity average to half-filling a single fermion mode (Section \ref{sec:Folding}). An entropic certainty relation then fixes the complementary sum of $\DIB$. Together with purity, this determines $f$ without computing the intertwiner entropy directly (Section \ref{sec:Bextension}). Section \ref{sec:Replica} rederives the answer from integer moments, without the certainty relation. Section \ref{sec:XXchain} checks the limits and the XX chain, where intertwiners are carried by the Jordan--Wigner string through the gap.

\subsection{Directly at $n=1$} \label{sec:n=1}

\subsubsection{Folding and parity projection}\label{sec:Folding}

At finite regulator,  $\Pi_{A_1}$ is the fermion parity of $A_1$. The path integral for $\rho_\fF$ is a single plane cut open along $A$. A parity line, a loop around $A_1$, can be shrunk onto the two lips of that cut, where it acts on both indices of the density matrix. Averaging over its presence therefore gives
\begin{align}\label{eq:parityop}
\begin{aligned}
\rho_{\fO}&=\frac{1}{2}(\rho_{\mathscr F}+\Pi_{A_1}\rho_{\mathscr F}\Pi_{A_1})\,,\\ \DIF = I_{\mathscr F}-I_{\mathscr O}&=S(\rho_{\fO})-S(\rho_{\mathscr F})=D(\rho_{\mathscr F}\| \rho_{\fO})\,.
\end{aligned}
\end{align}
Here $D(\rho\|\sigma)=\Tr[ \rho(\log \rho-\log \sigma)]$ is the relative entropy. The single-interval states are already parity invariant, so their entropies cancel in $I_\fF-I_\fO$; global parity makes a second average on $A_2$ redundant. The last equality follows because $\log \rho_\fO$ is invariant under $\Pi_{A_1}$, so its expectation is unchanged by the average \cite{Casini:2019kex}. No replica surface is needed. The difficulty is that an average of Gaussian states is generally not Gaussian. We will first simplify the geometry by folding, then simplify the parity operation by triality.

\begin{figure}[ht!]
    \centering
    \resizebox{1\linewidth}{!}{
\definecolor{maroon}{HTML}{800000}\definecolor{ink}{HTML}{3C3C3C}\definecolor{lake}{HTML}{155F83}
\begin{tikzpicture}[line width=0.55pt,font=\small,
  circ/.style={gray!45,line width=0.4pt},
  intA1/.style={maroon,line width=2.2pt},
  intA2/.style={ink,line width=2.2pt},
  Lline/.style={lake,line width=0.85pt,dash pattern=on 3.2pt off 2pt},
  tick/.style={black,line width=0.5pt}]
\def\R{1.15}\def\d{26}
\begin{scope}
 \draw[circ] (0,0) circle (\R);
 \draw[intA1] (-\d:\R) arc (-\d:\d:\R);
 \draw[intA2] (180-\d:\R) arc (180-\d:180+\d:\R);
 \foreach \a in {\d,-\d,180-\d,180+\d} \draw[tick] (\a:\R-0.09)--(\a:\R+0.09);
 \node[maroon] at (0:\R+0.66) {$A_1$}; \node[ink] at (180:\R+0.34) {$A_2$};
 \draw[Lline] (0:\R+0.02) ellipse (0.34 and 0.8);
 \node[lake] at (52:\R+0.42) {$L$};

 \node at (0,0) {$z$};
 \node at (0,-\R-1.0) {(a)};
\end{scope}
\node at (2.45,0) {$=$};
\begin{scope}[xshift=4.75cm]
 \draw[circ] (0,0) circle (\R);
 \draw[intA1] (-\d:\R) arc (-\d:\d:\R);
 \draw[intA2] (180-\d:\R) arc (180-\d:180+\d:\R);
 \foreach \a in {\d,-\d,180-\d,180+\d} \draw[tick] (\a:\R-0.09)--(\a:\R+0.09);
 \node[maroon] at (0:\R+0.32) {$A_1$}; \node[ink] at (180:\R+0.34) {$A_2$};
 \draw[Lline] (0,-\R-0.35)--(0,\R+0.35);
 \node[lake,above] at (0,\R+0.32) {\scriptsize $\infty$}; \node[lake,below] at (0,-\R-0.32) {\scriptsize $\infty$};
 \fill[lake] (0,0) circle (1.4pt); \node[lake,below right=-1.5pt] at (0,0) {\scriptsize $0$};
 \node[lake] at (0.28,0.62) {$L$};
 \node at (\d+8:\R+0.3) {\scriptsize $\frac{\pi\mu}{2}$}; \node at (-\d-8:\R+0.34) {\scriptsize $-\frac{\pi\mu}{2}$};
 \node at (180-\d-8:\R+0.38) {\scriptsize $\pi-\frac{\pi\mu}{2}$}; \node at (180+\d+8:\R+0.38) {\scriptsize $\pi+\frac{\pi\mu}{2}$};
 \node at (-0.55,0.45) {$z$};
 \node at (0,-\R-1.0) {(b)};
\end{scope}
\draw[-{Stealth[length=5pt]},line width=0.6pt] (6.55,0)--(7.7,0) node[midway,above] {\small $\zeta=z^2$};
\begin{scope}[xshift=10.0cm]
 \def\m{52}
 \draw[circ] (0,0) circle (\R);
 \draw[ink,line width=1.6pt] (-\m:\R+0.0282) arc (-\m:\m:\R+0.0282);
 \draw[maroon,line width=1.6pt] (-\m:\R-0.0282) arc (-\m:\m:\R-0.0282);
 \draw[circ] (-\m-2:\R) arc (-\m-2:\m+2:\R);
 \foreach \a in {\m,-\m} \draw[tick] (\a:\R-0.14)--(\a:\R+0.14);
 \node at (\m:\R+0.32) {\scriptsize $\pi\mu$}; \node at (-\m:\R+0.34) {\scriptsize $-\pi\mu$};
 \draw[Lline] (0,0)--(180:\R+0.38);
 \fill[lake] (0,0) circle (1.8pt);
 \node[lake,above] at (0.02,0.05) {\scriptsize $V_{\mathbf s}(0)$};
 \node[lake,below] at (180:\R+0.2) {\scriptsize $V_{-\mathbf s}(\infty)$};
 \node at (-0.5,0.5) {$\zeta$};
 \node at (0,-\R-1.0) {(c)};
\end{scope}
\draw[-{Stealth[length=5pt]},line width=0.6pt] (11.75,0)--(12.85,0) node[midway,above] {\small triality};
\begin{scope}[xshift=13.55cm,yshift=-0.75cm]
 \foreach \r in {0,1,2,3} \draw[gray!70] (0,0.5*\r)--(0.85,0.5*\r);
 \foreach \r in {1,2,3} \fill[ink] (0.425,0.5*\r) circle (2.1pt);
 \fill[lake!30] (0.425,0) circle (2.1pt); \draw[lake,line width=0.7pt] (0.425,0) circle (2.1pt);
 \node[left] at (0,0) {\scriptsize $e_0$}; \node[left] at (0,0.5) {\scriptsize $e_1$}; \node[left] at (0,1.0) {\scriptsize $e_2$};
 \node at (0.425,1.78) {\scriptsize $\vdots$};
 \node at (0.425,0.75-\R-1.0) {(d)};
\end{scope}
\end{tikzpicture}}
    \caption{Folding with the parity line, on a single copy of the plane. (a) The line $L$ wraps around the cut $A_1$. (b) It is deformed into the line through 0 and $\infty$ that separates the two intervals. (c) Under $\zeta=z^2$, the four real chiral fields on $A_1\cup A_2$ become four complex chiral fields on the arc $|\theta|<\pi\mu$. The line lies on the ray $\theta=\pi$, outside the arc. In the folded theory its endpoints at $0,\infty$ carry the Ramond operators $V_{\pm \textbf{s}}$ as determined by the transformation below. (d) Triality turns their charge into that of one fermion; averaging over $L$ half-fills one level.}
    \label{fig:fold}
\end{figure}
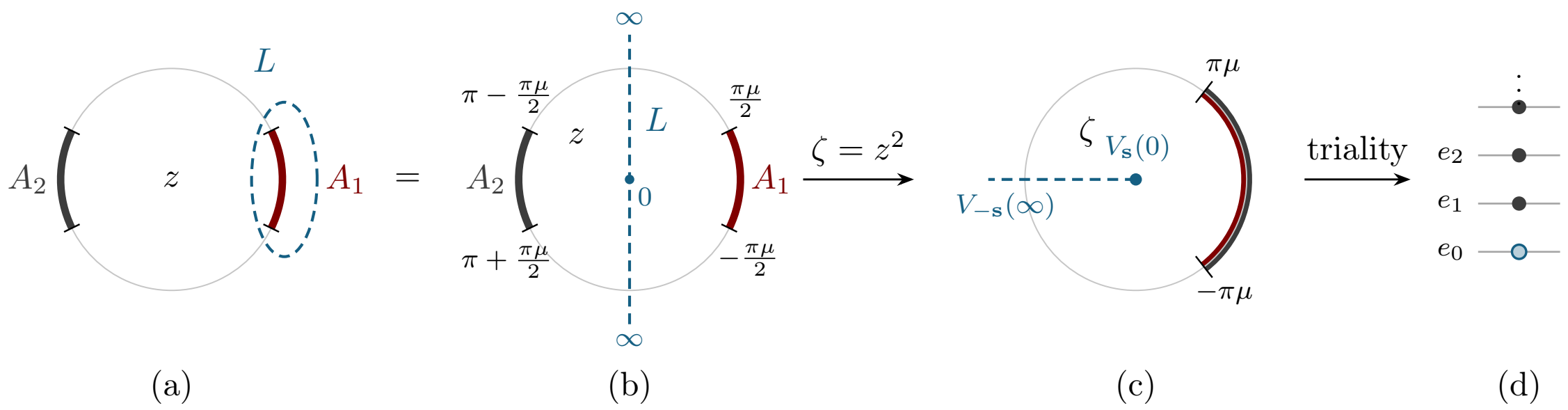

The first change of variables simplifies the geometry without discarding either interval. Conformal invariance lets us place the intervals symmetrically on the unit circle $z=e^{i\varphi}$, with angular endpoints $(-\frac{\pi\mu}{2},\frac{\pi\mu}{2})$ and $(\pi-\frac{\pi\mu}{2},\pi+\frac{\pi\mu}{2})$, 
where
$\mu=\frac{2}{\pi}\arcsin\sqrt{\X}\in(0,1)$, so the cross ratio is $\X=\sin^2(\pi\mu/2)$. This placement is also invariant under the reflection $\varphi\mapsto -\varphi$, which maps $A_1$ and $A_2$ each to itself. We use this twice below.
The map $\zeta=z^2$ sends two points $z,-z$ to the same point, hence the two intervals onto the same arc $|\theta|<\pi \mu$ of the circle $\zeta=e^{i\theta}$ (Figure~\ref{fig:fold}).
Folding does not identify the fields at the two preimages, and it does not trace out an interval; it merely packages them into the real and imaginary parts, up to a phase, of one complex field on the arc. It is an isomorphism of fermion algebras.

To see the field counting explicitly, reflect the right mover so that all fields have the same chirality. Since the reflection maps each interval to itself, the region is unchanged. The original Dirac field then supplies four Majoranas $\psi_a,\ a=1,2,3,4$: two from each chirality. Write them in the angular NS convention $\psi_a(\varphi+2\pi )=-\psi_a(\varphi)$. For each $a$, the two preimages combine into one complex field
\begin{equation}\label{eq:chia}
    \chi_a(\theta)=\frac{e^{i\theta/4}}{2}\left[\psi_a(\theta/2)-i\psi_a(\theta/2 +\pi)\right]\,,
\end{equation}
with explicit inverse:
\begin{align}
    \begin{aligned}
        \psi_a(\theta/2)&=e^{-i\theta/4}\chi_a(\theta)+e^{i\theta/4}\chi_a^\dagger(\theta)\, , \\
        \psi_a(\theta/2+ \pi )&=i[e^{-i\theta/4}\chi_a(\theta)-e^{i\theta/4}\chi_a^\dagger(\theta)]\, . 
    \end{aligned}
\end{align}
The factor $\frac{1}{2}$ includes the Jacobian from doubling the angular coordinate, and the phase $e^{i\theta/4}$ gives $\chi_a$ the NS boundary condition on the folded circle. This is the angular form of the vacuum-preserving map of \cite{Rehren:2012wa}.
It preserves anticommutators and maps the Dirac vacuum on $A_1\cup A_2$ to the vacuum of the four $\chi_a$: in Fourier modes it splits the Majorana modes into two sequences without mixing creation and annihilation operators. Vacuum preservation is essential, since an arbitrary identification of the two intervals with one would not preserve the state whose entropy we want.

Now apply $\Pi_{A_1}$. For $|\theta|<\pi \mu$, it flips the sign of $\psi_a(\theta/2)$, the preimage on $A_1$, and leaves $\psi_a(\theta/2+\pi)$ unchanged. Substituting in \eqref{eq:chia} gives
\begin{equation}\label{eq:Pi1onChia}
    \Pi_{A_1} \colon\  \chi_a(\theta)\mapsto -e^{i\theta/2}\chi_a^\dagger (\theta)\,,\qquad a=1,2,3,4\,.
\end{equation}
Before folding, the line acts on one interval and not on the other. After folding, it acts in the same way at every point on the arc. The geometry is now a single arc, and the operation we are averaging is charge conjugation together with a half-unit Fourier shift in each of four channels.

Figure \ref{fig:fold} gives a geometric interpretation of this transformation. The separating line in (b) maps to the ray $\theta=\pi$, outside the arc, and $0,\infty$ become the branch points of the fold. This ray is the cut of $e^{i\theta/2}$ in \eqref{eq:Pi1onChia}. In the folded theory we can represent the transformed state by operators at its endpoints. Their charges follow from \eqref{eq:Pi1onChia}, rather than from deforming the topological line alone.

The second change of variables collects those four shifts into one channel. Bosonize $\chi_a=e^{iH_a}$, with the standard cocycles understood. Writing $-1=e^{i\pi}$, equation \eqref{eq:Pi1onChia} becomes
\begin{equation} \label{eq:Hato-Ha+theta/2+pi}
 \Pi_{A_1}\colon\ H_a \mapsto -H_a+\frac{\theta}{2}+\pi\,,
\end{equation}
a charge conjugation followed by a spectral flow by $\textbf{s}=(\frac{1}{2},\frac{1}{2},\frac{1}{2},\frac{1}{2})$. Multiplication by $e^{i\sigma\theta}$ shifts every Fourier label by $\sigma$ and takes the vacuum to the lowest state of charge $\sigma$, of weight $\sigma^2/2$. Each channel therefore flows by half a unit to a Ramond ground state. The endpoint operators are $V_{\pm \textbf{s}}=e^{\pm i\mathbf s\cdot \mathbf H}$ with total weight $|\textbf{s}|^2/2=\frac{1}{2}$: four half-unit shifts have the weight of a single fermion.\footnote{Each complex channel contributes $\frac{1}{8}=2\times \frac{1}{16}$, one Majorana Ramond ground-state weight from each preimage. The four Majoranas at either preimage thus contribute $\frac{1}{4}$, the Dirac Ramond dimension used again in Section \ref{sec:Replica}.}

The relevant change of variables is triality of $\mathfrak{so}(8)_1$, the current algebra of the four folded fermions. It exchanges the spinor weight $\textbf{s}$ with the vector weight $(1,0,0,0)$ of a single fermion \cite{Tong:2019bbk}. Unlike an arbitrary orthogonal rotation, it also preserves the even charge lattice, as we check below. Explicitly,
\begin{equation}
    \tilde{\textbf{H}}= T \textbf{H}\,,\qquad T=\frac{1}{2} \begin{pmatrix}
        1&1&1&1\\
        1&1&-1&-1\\
        1&-1&1&-1\\
        1&-1&-1&1\\
    \end{pmatrix}\,,\qquad T\textbf{s}=\begin{pmatrix}
        1\\0\\0\\0
    \end{pmatrix}\,.
\end{equation}
The first new boson is the normalized sum $\tilde{H}_1=\frac{1}{2}\sum_a H_a$. The other three are differences $\tilde H_{a>1}=H_1+H_{a>1}-\tilde H_1$, from which the common shift cancels.

The allowed charges need care. Both states in \eqref{eq:parityop} are invariant under total fermion parity, so their relative entropy may be evaluated on the total-even algebra: restriction to it, and extension back by the parity average, are state-preserving maps, and data processing gives equality in both directions. The total-even algebra should not be confused with $\fO(A)$, which imposes evenness on each original interval separately. For four complex folded fermions its charges form
\begin{equation}
    D_4=\{\textbf{q}\in \Z^4: q_1+q_2+q_3+q_4\in 2\Z\}\,,\qquad T^\sfT T=1\,,\qquad TD_4=D_4\,,
\end{equation}
the root lattice of $\mathfrak{so}(8)$. The rotation preserves this lattice and the oscillator contractions, so it is a vacuum-preserving automorphism of the total-even algebra.\footnote{If $\textbf{q}\in D_4$, every component of $T\textbf{q}$ is an integer because its numerator differs from $\sum_aq_a$ by an even integer. Also $\sum_a(T\textbf{q})_a=2q_1$ is even. Since $T^2=1$, this proves $TD_4=D_4$.}
It exchanges the vector and spinor cosets $(1,0,0,0)+D_4$ and $\textbf{s}+D_4$. It is not an automorphism of the full fermion charge lattice $\Z^4$ since $T(1,0,0,0)^\sfT=\textbf{s}\notin \Z^4$. Passing to the total-even algebra is what makes the rotation legitimate.
Applying $T$ to \eqref{eq:Hato-Ha+theta/2+pi}, in which $\textbf{H}$ is shifted by $(\theta+2\pi)\textbf{s}$, we obtain the induced action of $\Pi_{A_1}$ on the rotated bosons, with $\tilde \chi_a=e^{i\tilde H_a}$ and $1=e^{2\pi i}$:
\begin{equation}
    \begin{aligned} \Pi_{A_1}\colon\ \begin{cases}
        \tilde H_1 \mapsto -\tilde H_1+\theta+2\pi\,,\qquad \tilde \chi_1 \mapsto e^{i\theta}\tilde \chi_1^\dagger\,,
        \\
        \tilde H_{a>1} \mapsto -\tilde H_{a>1}\,,\qquad \qquad \, \tilde \chi_{a>1} \mapsto \tilde \chi_{a>1}^\dagger\,.
        \end{cases}
    \end{aligned}
\end{equation}
Charge conjugation preserves the NS vacuum. Hence, it does not change the state in the last three channels. In the first, the remaining factor $e^{i\theta}$ shifts the Fourier labels by one: a unit spectral flow, which moves exactly one level. We may evaluate the transformed relative entropy in the algebra of the four new fermions $\tilde \chi_a$, whose total-even part is the same $D_4$ algebra; the states remain parity invariant, so this extension adds no relative entropy. The result is a comparison of two states differing in just one Fourier occupation with three identical spectator channels (Figure~\ref{fig:fold}(d)).

It is useful to make the last statement explicit before restricting to the arc. In the first channel, the NS vacuum is Gaussian and fixed by the two-point function $C^\NS=\langle \tilde \chi_1^\dagger \tilde \chi_1\rangle$. Multiplying all mode functions by $e^{-i\theta/2}$, which turns the half-integer NS labels into integers, is a unitary change of one-particle basis that commutes with restriction to the arc, so it changes no spectrum. After it, the NS modes carry integer labels, and $C^\NS$ is the projector onto the filled modes
\begin{equation}
    C^\NS=P_+=\sum_{r\ge 0}|e_r\rangle\langle e_r|,\qquad e_r(\theta)=e^{ir\theta}.
\end{equation}
The image of the vacuum under $\Pi_{A_1}$, its partner in \eqref{eq:parityop}, has the correlator below, with $W$ the multiplication by $e^{i\theta}$, which raises every label by one:
\begin{equation}
    WC^\NS W^\dagger=\sum_{r\ge1} |e_r\rangle\langle e_r|=C^\NS-|e_0\rangle\langle e_0|\,.
\end{equation}
The two states therefore agree on every level except the constant one, $e_0=1$, which is filled in the vacuum and empty in its partner. Their equal mixture again is Gaussian, with this single level half-filled and every other level unchanged; its two-point function is $C^\RR=C^\NS-\frac{1}{2}|e_0\rangle\langle e_0|$.\footnote{This is special to two Gaussian states that differ in one level; a general mixture of Gaussian states is not Gaussian.} In the integer moding, $e_0$ is the zero mode of the Ramond sector, and $C^\RR$ is the Ramond ground state with that zero mode half-filled \cite{Klich:2015ina}, hence the label.

The entropies we need are those of the restriction to the arc. Let $R_\mu$ restrict to $|\theta|<\pi \mu$, with inner product
 $\int d\theta/2\pi$, and set $|1_\mu\rangle=R_\mu|e_0\rangle$, so that $ \langle 1_\mu|1_\mu\rangle=\mu$. Then 
\begin{equation}\label{eq:rank1}
   C_\mu^\NS=R_\mu C^\NS R_\mu^\dagger\,,\qquad  C_\mu^\RR=R_\mu C^\RR R_\mu ^\dagger=C_\mu^{\NS}-\frac{1}{2}|1_\mu\rangle\langle 1_\mu|\,.
\end{equation}
Here $C_\mu^\NS$ is the single-interval correlator of a chiral fermion, and $C_\mu^\RR$ differs from it by a rank-one term. The three spectator channels cancel from the entropy difference, so
\begin{equation}
\DIF (\X)=S(C_\mu^\RR)-S(C_\mu^\NS)\,,\qquad S(C)=-\tr [C\log C+(1-C)\log (1-C)]\,.
\end{equation}
The changed level lives on the whole folded circle. On the arc it overlaps the other restricted modes, so its contribution is not simply the naive $\mu \log 2$. The remaining task is therefore a rank-one perturbation of a known one-interval correlator, not a diagonalization of the original parity-averaged state.

This zero-mode entropy difference was evaluated in \cite{Klich:2015ina}. Their scalar Riemann--Hilbert solution supplies the two matrix elements needed, for $a>0$,
\begin{align}
\begin{aligned}
g(a)&\coloneqq\langle 1_\mu|(C_\mu^\NS +a)^{-1}|1_\mu\rangle=1-\left(\frac{a}{1+a}\right)^\mu\,,\\[.5em]
\bar g(a) &\coloneqq\langle 1_\mu|(1-C_\mu^\NS +a)^{-1}|1_\mu\rangle=\left(\frac{1+a}{a}\right)^\mu-1\,.
\end{aligned}
\end{align}
The rank-one determinant lemma applied to \eqref{eq:rank1} gives
\begin{equation}
    \frac{\det (C_\mu^\RR+a)}{\det (C_\mu^\NS+a)}=1-\frac{g(a)}{2}\,,\qquad \frac{\det (1-C_\mu^\RR+a)}{\det (1-C_\mu^\NS+a)}=1+\frac{\bar g(a)}{2}\,.
\end{equation}
These are relative determinants, or ordinary determinant ratios with a common regulator. To connect them to the entropy, we use $\log t=\int_0^\infty da\,[(1+a)^{-1}-(t+a)^{-1}]$. In the entropy difference, the terms linear in $C$ cancel between $C\log C$ and $(1-C)\log (1-C)$, leaving
\begin{align}
\begin{aligned}
    \DIF(\X)=-\int_0^\infty da \ a \ &\Tr \bigg[(C_\mu^\RR +a)^{-1}- (C_\mu^\NS +a)^{-1}
     \\&\qquad+ (1-C_\mu^\RR +a)^{-1}- (1-C_\mu^\NS +a)^{-1}\bigg]\,.
\end{aligned}
\end{align}
By the rank-one identity, the first trace is $\partial_a\log [1-g(a)/2]$ and the second $\partial_a \log [1+\bar g(a)/2]$. Using the matrix elements above and then $s=\log \frac{1+a}{a}$, we get
\begin{equation}\label{eq:Delta(mu)}
    \DIF(\X)=\int_0^\infty \frac{ds}{e^s-1}\  \mu\tanh \frac{\mu s}{2}\,.
\end{equation}
UV divergences cancel. $\DIF(0)=0,\ \DIF(1)=\log 2$, as expected when the arc contains none, or all, of a half-filled level. At the symmetric point, the integral is elementary: with $u=e^{s/2}$ it becomes  $\DIF(\frac{1}{2})=\int_1^\infty \!\frac{du}{u(u+1)^2}=\log 2-\frac{1}{2}$.

\subsubsection{Intertwiner extension}\label{sec:Bextension}

We now turn to $\DIB(\X)=I_\fB-I_\fO$,
the weight of the dual line, which removes the intertwiners just as the parity line removed the bilinears. As there, it helps to rotate to variables in which the extra charge sits in a single channel, but no fold is needed. We write $\fB$ in terms of the two chiral bosons $H_{L,R}$ of the Dirac fermion, whose charges are the $(k_L,k_R)$ of \eqref{eq:kLkR}, and reflect the right mover so that both live on one circle. With the symmetric placement of Section \ref{sec:Folding}, the reflection maps each interval to itself, so $H_L$ and the reflected $H_R$ are chiral fields of the same chirality, both supported on the same intervals. The combinations $\Phi_\pm$ below are therefore again chiral fields. The charges of $\fO$ form $D_2$, and the intertwiner adds $(\frac{1}{2},\frac{1}{2})$, shared equally between the two bosons. The rotation
\begin{equation}\label{eq:Phi+-}
    \Phi_{\pm}=\frac{H_L\pm H_R}{\sqrt{2}}\,
\end{equation}
maps $D_2$ to $\sqrt{2}\Z \oplus \sqrt{2}\Z$ and $\big(\frac{1}{2},\frac{1}{2}\big)$ to $\big(\frac{1}{\sqrt{2}},0\big)$:
the extra charge lies entirely in $\Phi_+$, and $\Phi_-$ is untouched. This rotation plays the role that triality played for the parity line.

As in Section~\ref{sec:Folding}, both states defining $\DIB$ are invariant under the global momentum and winding symmetries, so their relative entropy may be computed on the neutral algebra, the operators of zero total charge, where the rotation acts as a change of variables. It maps the neutral intertwiner
$ \exp \{\frac{i}{2}[H_L(h)+H_R(h)]\}$, with $h=h_1-h_2$ and $h_i$ of unit integral supported in $A_i$, to  $\exp [\frac{i}{\sqrt 2}\Phi_+ (h)]$; other profiles differ only by local current factors \cite{Adamo_2023}. Since an orthogonal rotation of free chiral bosons preserves their vacuum, the rotation identifies the states and the intertwiners, not just the charges.

Each $\sqrt{2}\Z$ is the root lattice of a chiral $SU(2)_1$ theory, denoted by $\mathscr I$, in which the charge $1/\sqrt{2}$ is the spin-$\frac{1}{2}$ sector. In the $\Phi_+$ factor, compare the algebra generated on the two intervals separately with the algebra of all operators commuting with the complement,
\begin{equation}\label{eq:N,M,comm}
    \mathfrak{N}_A= \mathscr I(A_1)\vee \mathscr I(A_2)\,,\qquad \mathfrak M_A=\mathscr I(A^c)'\,,\qquad [\mathfrak M_A:\mathfrak N_A]=2\,,
\end{equation}
where the prime denotes the commutant. The intertwiner $\exp [\frac{i}{\sqrt{2}}\Phi_+(h)]$ lies in $\mathfrak M_A$, since its charge pairs with every root charge to an integer, but not in $\mathfrak N_A$, since neither of its halves is an operator of $SU(2)_1$. Its square has root charge, so $\mathfrak M_A$ adds exactly one sector to $\mathfrak N_A$, and the Jones index is $\sum_id_i^2=2$ because $SU(2)_1$ has two sectors, each of statistical dimension one \cite{Kawahigashi:1999jz}. 

The conditional expectation $E_A: \mathfrak M_A\to \mathfrak N_A$ keeps the operators in $\mathfrak N_A$ and averages away the added sector. On the states, it implements the dual-line average $\frac{1}{2}(\rho_\fB +U_{A_1}\rho_\fB U_{A_1}^\dagger)$, the analog of \eqref{eq:parityop}. The $\Phi_-$ factor is unchanged and cancels from the relative entropy, so for the chiral vacuum $\omega$
\begin{equation}\label{eq:Gamma}
\DIB(\X)=D_{\mathfrak M_A}(\omega\|\omega\circ E_A)\,,
\end{equation}
the relative entropy on $\mathfrak M_A$, the continuum counterpart of \eqref{eq:parityop}.

We do not evaluate \eqref{eq:Gamma} directly. The complement $A^c=B_1\cup B_2$ is again two intervals, with cross ratio $1-\X$. By Möbius covariance of $\mathscr I$, the relative entropy of its inclusion is therefore $\DIB(1-\X)$, the same function at the complementary cross ratio. Its inclusion is the commutant of ours:
\begin{equation}
\mathfrak M_{A^c}=\mathfrak N_A'\,,\qquad\mathfrak N_{A^c}=\mathfrak M_A'\,.
\end{equation}
For a pure state, the relative entropies of an inclusion and of its commutant inclusion add to the logarithm of the index \cite{Hollands:2020owv,Magan:2020ake}.

This entropic certainty relation expresses the complementarity of the intertwiners in $A$ and $A^c$: their spin-$\frac{1}{2}$ charges braid with $e^{2\pi i(1/\sqrt{2})^2}=-1$, so the intertwiners anticommute. For our pair
\begin{equation}\label{eq:GammaX1X}
    \DIB(\X)+\DIB(1-\X)=\log 2\,.
\end{equation}
The extension therefore supplies a fixed total contribution when the two complementary geometries are considered together. This is exactly the information needed to eliminate $\DIB$ from the answer.
Indeed, purity implies $f(2,\X)=f(2,1-\X)$ after the single-interval terms have been separated.
Adding \eqref{eq:f(2,X)=Gamma-Delta} for the two complementary geometries and using \eqref{eq:GammaX1X} therefore gives
\begin{equation}
    2f(2,\X)=\log 2-\DIF (\X)-\DIF(1-\X)\,.
\end{equation}
Substituting \eqref{eq:Delta(mu)}, we obtain
\begin{equation}\label{eq:f(2,X)}
    f(2,\X)=\frac{\log 2}{2}-\frac{1}{2}\int_0^\infty
\frac{ds}{e^s-1} \bigg[\mu\tanh\frac{\mu s}{2}+(1-\mu)\tanh \frac{(1-\mu)s}{2}\bigg]\,.
\end{equation} 
It is finite for $0<\X<1$ and has the required $\X\leftrightarrow 1-\X$ symmetry.\footnote{Toward the final stages of the preparation of this paper, \cite{Shachar:2026mjv} appeared studying the same quantities as entropic order parameters. There, $\DIF$ is the order parameter of fermion parity, and $f(2,\X)=\DIB-\DIF$ is the Holevo information about complementary-charge measurements that is lost when the intertwiners are removed, consistent with $f(2,\X)>0$ in \eqref{eq:f(2,X)}. Both quantities are obtained at integer Rényi index, as averages of twisted partition functions over the two families of cycles of the replica surface, which are the theta-function expressions of Section \ref{sec:Replica}, together with the limits $f\simeq \frac{\pi}{8}\sqrt{\X}$ and $\frac{\pi}{8}\sqrt{1-\X}$; the continuation to $n=1$ at general $\X$ is left open there. Equation \eqref{eq:f(2,X)} supplies it and reproduces both limits.} 
Finally, \eqref{eq:f(2,X)=Gamma-Delta} gives the dual-line weight itself,
\begin{equation}\label{eq:Gamma(X)}
    \DIB(\X)=\frac{\log 2}{2}+\frac{1}{2}\left[\DIF(\X)-\DIF(1-\X)\right]\,.
\end{equation}
This is an exact relative entropy for an index-two inclusion at every cross ratio, the weight of the dual line.

\subsection{Integer moments and the replica limit} \label{sec:Replica}
The same reduction also determines the integer moments $\cF_n(2,\X)$, which give an independent derivation of $f(2,\X)$ and the Rényi version of each weight. We first write the compact-boson moments as two parity averages, one for each family of cycles of the replica surface, and then compute one of them by folding and triality.

\begin{figure}[ht!]
    \centering
    \resizebox{0.8\linewidth}{!}{\input{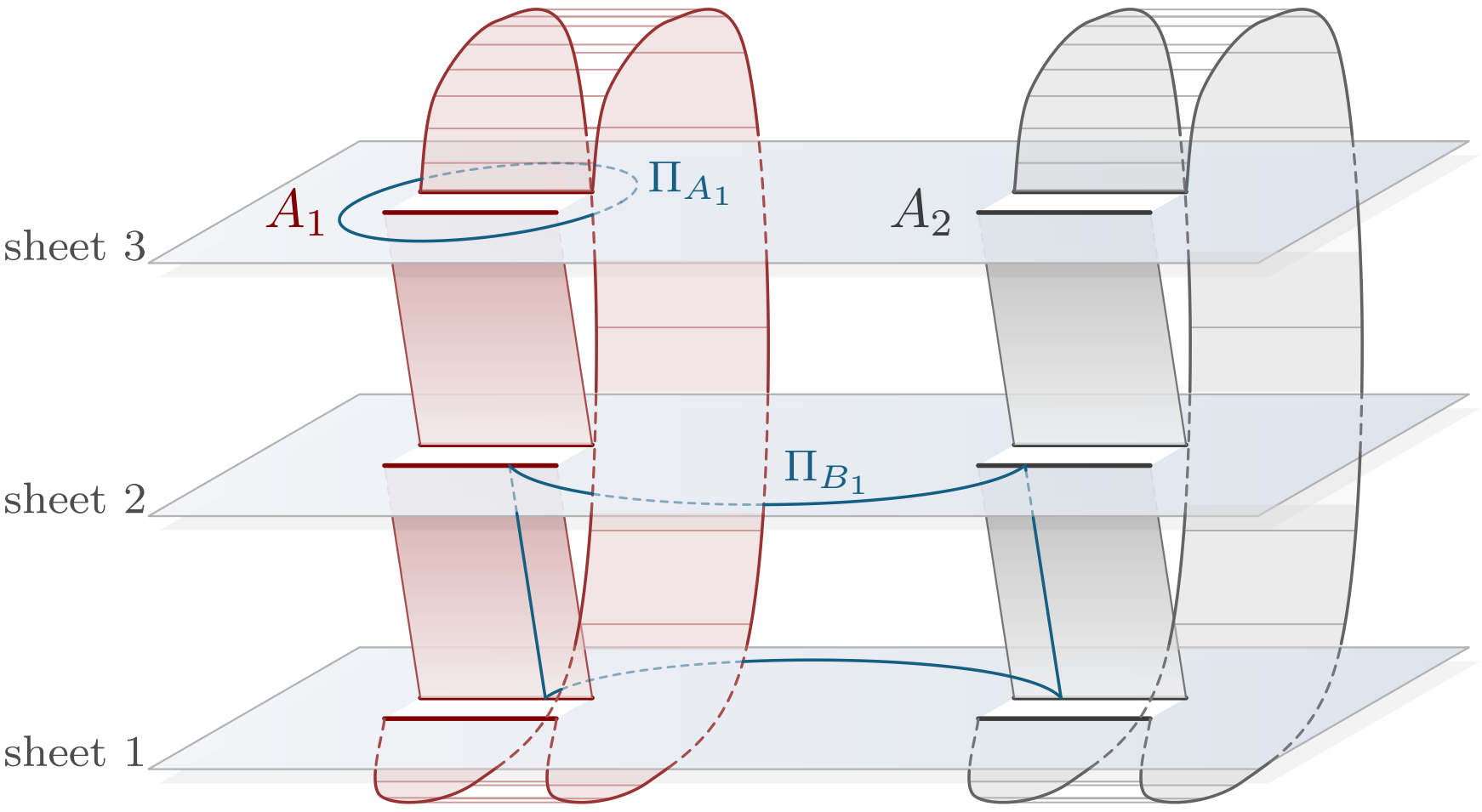}}
    \caption{Parity lines on the 3-sheeted replica surface. The line $\Pi_{A_1}$ wraps around $A_1$ of sheet 3 (an $\mathcal A'$-cycle). The line $\Pi_{B_1}$ wraps around the complementary interval $B_1$: it crosses both cuts and closes between sheets 1 and 2 (a $\mathcal B$-cycle). One representative from each family is shown. The averages over the two families give $\mathcal Q_n(\X)$ and $\mathcal Q_n(1-\X)$ respectively.}
    \label{fig:replica}
\end{figure}

As traces of density matrices, the parity-averaged moments, relative to those of the fermion, are a sum over the ways of inserting the parity line on each replica,
\begin{equation}
    \mathcal Q_n(\X)=\frac{\Tr\, \rho_{\fO}^n}{\Tr\, \rho^n_\fF}=\frac{1}{2^n}\sum_{t\in\{0,1\}^n}\frac{\Tr\big[ \prod _{j=1}^n(\Pi_{A_1}^{t_j}\rho_\fF \Pi_{A_1}^{t_j})\big]}{\Tr\, \rho_\fF^n}\,,\qquad n\ge 2\,,
\end{equation}
where the order of the non-commuting factors is kept.  A parity line wrapped around $A_1$ on sheet $j$ runs along the $\mathcal A'_j$-cycle, the contour encircling the cut $A_1$ on sheet  $j$ in the conventions of Section~\ref{sec:susceptibility} (Figure~\ref{fig:replica}). Brought to the two sides of the cut $A_1$, it acts on the two indices of the $j$th density matrix by $\Pi_{A_1}$.\footnote{\cite{Umasankar:2026xow}, which appeared toward the final stages of this project, studied topological lines wrapped around one interval on the replica torus $n=2$.} The sum is therefore an average of twisted partition functions over the $\mathcal A'$-cycles. Shifting all $t_j$ simultaneously by 1 conjugates the whole product by $\Pi_{A_1}$ and leaves the trace unchanged. Thus the parity configurations are characterized by $g=n-1$ independent relative parities $b_I=(t_I-t_{I+1})\bmod 2$, which are precisely the coefficients in the canonical cumulative $\mathcal A$-cycle basis $\cA_I=\sum_{J\le I}\cA'_J$, using $\sum_{j=1}^n\cA_j'=0$:
\begin{equation}
\sum_{j=1}^n t_j\cA'_j=\sum_{I=1}^gb_I\cA_I
\quad\text{in}\quad H_1(\Sigma_g,\mathbb Z_2)\,.
\end{equation}
Each $b\in \{0,1\}^g$ arises from two parity configurations $t\in\{0,1\}^n$, related by the common shift.

A parity line along an $\mathcal A$-cycle flips the fermion spin structure along its dual $\mathcal B$-cycle, as encoded by the lower half-characteristic $\delta=b/2$ of the theta function \cite{Coser:2015dvp}.
In the squared theta function of the fermion, $b$ weights the two chiral sums $m,m'\in \Z^g$ by $(-1)^{(m+m')^\sfT b}$, so the average over $b$ forces $m\equiv m'\pmod 2$. Writing $m=u+v$ and $m'=u-v$ with independent  $u,v\in\mathbb Z^g$ separates the quadratic form, $m^\sfT \Gamma_n m+m'^\sfT \Gamma_n m'=2u^\sfT\Gamma_n u+2v^\sfT \Gamma_n v$:
\begin{equation}\label{eq:An(X)Theta}
    \mathcal Q_n(\X)=\frac{1}{2^g}\sum_{b\in\{0,1\}^g} \frac{\Theta \bigg[\begin{matrix}
        0 \\ b/2
    \end{matrix}\bigg](0|\Gamma_n(\X))^2}{\Theta(0|\Gamma_n(\X))^2}=\frac{\Theta(0|2\Gamma_n(\X))^2}{\Theta(0|\Gamma_n(\X))^2}\,.
\end{equation}
For lattice chains, the integer moments of two blocks were organized term by term as such sums over spin structures in \cite{Coser:2015dvp,Maric:2020ulk}; here the sum is evaluated in closed form, and, below, continued to $n=1$. 

The compact boson at $\eta=2$ contains both $\Theta(0|2\Gamma_n)$ and $\Theta(0|\Gamma_n/2)$. The first is the parity average on the $\mathcal A'$-cycles, \eqref{eq:An(X)Theta}. The second is the same average on the complement $B_1\cup B_2$, whose cross ratio is $1-\X$: 
a parity line $\Pi_{B_1}$, the fermion parity of $B_1$, runs along a $\cB$-cycle of the original geometry, crossing $A_2$ to the neighboring sheet and returning through $A_1$ (Figure~\ref{fig:replica}). 
Exchanging the intervals with their complement exchanges the two families of cycles, up to a change of basis. This is implemented in the theta functions by Poisson resummation, which inverts the quadratic form\footnote{In the standard basis, $\Gamma_n(1-\X)= -L\,\Gamma_n(\X)^{-1}L^\sfT$, where $L_{r,s}=\delta_{r,s}-\delta_{r,s+1}$ for $ r,s=1,\dots,g$. The matrix $L$ is integer with determinant one, so $m\mapsto L^\sfT m$ preserves the theta sum. The identity follows from the Fourier representation of $\Gamma_n$: the complementary Fourier eigenvalues multiply to $4\sin^2(\pi j/n)$, the squared magnitudes of the periodic-difference eigenvalues.}:
\begin{equation}
    \frac{\Theta(0|\Gamma_n(\X)/2)}{\Theta(0|\Gamma_n(\X))}=2^{g/2}\frac{\Theta(0|\!-\!2\Gamma_n^{-1}(\X))}{\Theta(0|\!-\!\Gamma_n^{-1}(\X))}= 2^{g/2}\frac{\Theta(0|2\Gamma_n(1-\X))}{\Theta(0|\Gamma_n(1-\X))}\, .
\end{equation}
Combining the two factors of the compact-boson moment,
\begin{equation}\label{eq:Fn2=2AnAn}
    \cF_n(2,\X)^2=2^{n-1} \mathcal Q_n(\X) \mathcal Q_n(1-\X)\,.
\end{equation}
This is the replica form of combining the complementary geometries at $n=1$, and it restores the bosonic answer without identifying $\rho_\fO$ with the compact-boson state. In terms of lines, gauging sums the fermion-parity line over both families of cycles, one factor each. It remains to evaluate the single average $\mathcal Q_n(\X)$.

To evaluate $\cQ_n$, we return to folding and triality. Section \ref{sec:Folding} reduced the relative entropy to the comparison of $C_\mu^\RR$ and $C_\mu^\NS$. For the moments, we must also track the endpoint regulator: the fold maps four endpoints to two, so equality of the individual moments cannot simply be assumed. We instead compare each term with the vacuum moment. The cutoff factors then cancel before we apply triality.

After folding, $\rho_\fF$ is the arc vacuum. Its parity-conjugated partner is the restriction of the state created by $V_\textbf{s}(0)$ and $V_{-\textbf{s}}(\infty)$. The charge conjugation in \eqref{eq:Pi1onChia} leaves the vacuum unchanged. Choosing the partner on some sheets inserts this pair on those sheets of the cover branched at the arc endpoints. Relative to the vacuum moment, the term is the normalized vertex correlator on that cover \cite{Alcaraz:2011tn}. The endpoint cutoff factors are common to numerator and denominator and cancel; the inserted states are normalized separately.

The cover has genus zero. The map $\xi=\left[({\zeta-e^{i\pi \mu}})/(\zeta -e^{-i\pi \mu})\right]^{1/n}$ sends the insertions on sheet $j$ to $\xi_j=e^{2\pi i(j+\mu)/n}$ and $\xi'_j=e^{2\pi ij/n}$. The plane correlator is $\prod_{i<k}(\xi_i-\xi_k)^{\textbf{q}_i\cdot \textbf{q}_k}$, with a Jacobian of weight $|\textbf{q}_i|^2/2$ at each insertion. Thus all charge dependence is through inner products of $\textbf{q}_i=\pm\textbf{s}$.\footnote{For a line on one sheet, the normalized term is $[\sin \pi \mu/(n \sin \frac{\pi \mu}{n})]^{|\textbf{s}|^2}$. At $n=2$, it is $\cos \frac{\pi \mu}{2}=\sqrt{1-\X}$, the overlap in \eqref{eq:overlapn2}.}
Triality preserves every inner product and sends $\textbf{s}$ to $(1,0,0,0)$, so it leaves every normalized term unchanged.

In these variables, three channels have no insertions and cancel against the vacuum denominator. The remaining channel is the one-level problem of Section \ref{sec:Folding}. Summing over which sheets carry the partner state is precisely the expansion of the moment of their equal mixture. For a Gaussian state, each eigenvalue $c$ of the correlator contributes $c^n+(1-c)^n$, so the desired ratio is $\det [p_n(C_\mu^\RR)]/\det[ p_n(C_\mu^\NS)]$, where $p_n(z)=z^n+(1-z)^n$.

We can evaluate this ratio without diagonalizing either correlator. The rank-one determinant lemma and the same scalar resolvent used above give
\begin{equation}
    \frac{\det (C_\mu^\RR-z)}{\det (C_\mu^\NS-z)}=1-\frac{1}{2}\langle 1_\mu|(C_\mu^\NS-z)^{-1}|1_\mu\rangle =\frac{1+[z/(z-1)]^\mu}{2}.
\end{equation}
Here, $z\notin [0,1]$, and the logarithm in the power tends to zero at infinity. Factoring $p_n$ reduces the calculation to this expression at its roots, for which $z/(z-1)=e^{2\pi i (r_k-1/2)}$ and $r_k=(k+\frac{1}{2})/n$. Each factor is $e^{i\pi \mu (r_k-1/2)}\cos [\pi \mu (r_k-1/2)]$. The phases cancel between $r_k$ and $1-r_k$, leaving
\begin{equation}\label{eq:An}
    \mathcal Q_n(\X)=\frac{\det [p_n(C_\mu^\RR)]}{\det [p_n (C_\mu^\NS)]}=\prod_{k=0}^{n-1} \cos \!\left[\pi \mu \bigg(r_k-\frac{1}{2}\bigg)\right]\,.
\end{equation}
The factors are labeled by the antiperiodic replica modes $e^{2\pi ir_k}$. For odd $n$, $p_n$ has degree $n-1$: the midpoint $r_k=\frac{1}{2}$ is not a finite root and contributes the harmless factor one. For $n=2,\dots, 6$, \eqref{eq:An} agrees to machine precision with the theta expression \eqref{eq:An(X)Theta}, checking the reduction independently of the $n=1$ entropy calculation.

Substituting \eqref{eq:An} into \eqref{eq:Fn2=2AnAn} gives the moments as a finite product
\begin{equation}\label{eq:F2_finite}
\mathcal{F}_n(2,\X)= 
\prod_{k=0}^{n-1}\bigg[\frac{\cos[\pi\mu(r_k-\frac12)]\cos[\pi(1-\mu)(r_k-\frac12)]}{\sin(\pi r_k)}\bigg]^{1/2}\,,
\end{equation}
where $\prod_k\sin(\pi r_k)=2^{1-n}$ has absorbed the prefactor. The changing-genus theta functions have become a finite product of elementary factors at equally spaced midpoints.

The factorization \eqref{eq:Fn2=2AnAn} is the Rényi version of the whole $n=1$ story. Define the Rényi weights by replacing entropies with Rényi entropies, $\DIFn=S_{n,\fO}(A)-S_{n,\fF}(A)$, $\DIBn=S_{n,\fO}(A)-S_{n,\fB}(A)$, and $f_n=S_{n,\fF}(A)-S_{n,\fB}(A)=\frac{1}{n-1}\log \cF_n(2,\X)$. Then \eqref{eq:An} and \eqref{eq:Fn2=2AnAn} read
\begin{equation}\label{eq:Deltanfn}
\begin{gathered}
    \DIFn(\X)=-\frac{1}{n-1}\sum_{k=0}^{n-1} \log \cos \left[\pi\mu \bigg(r_k -\frac{1}{2}\bigg)\right]\,,\\[.5em]
    f_n(\X) =\frac{\log2}{2}-\frac{\DIFn(\X)+\DIFn(1-\X)}{2}\,,
\end{gathered}
\end{equation}
which is \eqref{eq:f(2,X)} with $\DIF$ replaced by $\DIFn$; Figure \ref{fig:fn(2,X)} shows $f_n$ for several $n$. Two consequences hold at every $n$: the certainty relation survives 
\begin{equation}
\DIBn(\X)+\DIBn(1-\X)=\log 2\,,
\end{equation}
and both weights still saturate at $\log 2$, since $\prod_k\sin (\pi r_k)=2^{1-n}$ gives $\DIFn(1)=\log 2$. 

Two values of $n$ can be read off directly. At $n=2$, \eqref{eq:An} gives $\mathcal Q_2=\cos^2\frac{\pi\mu}{4}=\frac{1}{2}\big(1+\sqrt{1-\X}\big)$, so that 
\begin{equation}
\Delta I_{2,\fF}=-2\log\cos\frac{\pi\mu}{4}\,,\qquad f_2=\frac{\log 2}{2}+\log\bigg[\cos\frac{\pi\mu}{4}\cos\frac{\pi(1-\mu)}{4}\bigg]\,.
\end{equation}
In the four-term parity average for $\mathcal Q_2$, putting the line on both sheets or on neither gives one. Each of the other terms is the overlap of $\rho_\fF$ with its parity-conjugated partner. Hence
\begin{equation}\label{eq:overlapn2}
\frac{\Tr\left(\rho_\fF\,\Pi_{A_1}\rho_\fF\Pi_{A_1}\right)}{\Tr\,\rho_\fF^2}=\sqrt{1-\X}\,.    
\end{equation}
As the intervals touch, it vanishes as $(1-\X)^{2\Delta}$, with $\Delta=\frac{1}{4}$, the dimension of the Ramond ground state of the Dirac fermion on which the line ends, as it must for a line wrapped around one interval on the replica torus \cite{Umasankar:2026xow}. In the folded description of Figure~\ref{fig:fold}(c) this state is $V_{\textbf{s}}$, whose weight $\frac{1}{2}=2\times \frac{1}4$ counts the Ramond fields at both preimages, as anticipated in Section \ref{sec:Folding}.
In the opposite limit $n\to\infty$, the midpoint sum becomes an integral
\begin{equation}
    f_\infty=\frac{\log 2}{2}+\frac{1}{2}\int_{-1/2}^{1/2}ds\,\log[\cos(\pi\mu s)\cos(\pi(1-\mu)s)]\,.
\end{equation}

Only the replica limit remains, and it is now a single sum. The midpoint Abel--Plana formula continues $\DIFn$ to $n=1$, where it becomes \eqref{eq:Delta(mu)}: the derivative of $\log \mathcal Q_n$ at $n=1$ is $S(\rho_\fF)-S(\rho_\fO)=-\DIF(\X)$. 
Its agreement with Section \ref{sec:n=1} confirms that it is the physical one. Then \eqref{eq:Deltanfn} gives
\begin{equation}
\partial_n\log \cF_n(2,\X)\Big|_{n=1}=\frac{1}{2}\left[\log 2-\DIF(\X)-\DIF(1-\X)\right]=f(2,\X)\,,
\end{equation}
in agreement with \eqref{eq:f(2,X)}. This derivation uses the same scalar resolvent but neither the certainty relation nor the entropy integral over the resolvent parameter $a$. It provides a separate route to \eqref{eq:f(2,X)}, which also calibrates the Newton-series numerics of Appendix \ref{app:B}.
\begin{figure}[h!]
    \centering
    \includegraphics[width=0.6\linewidth]{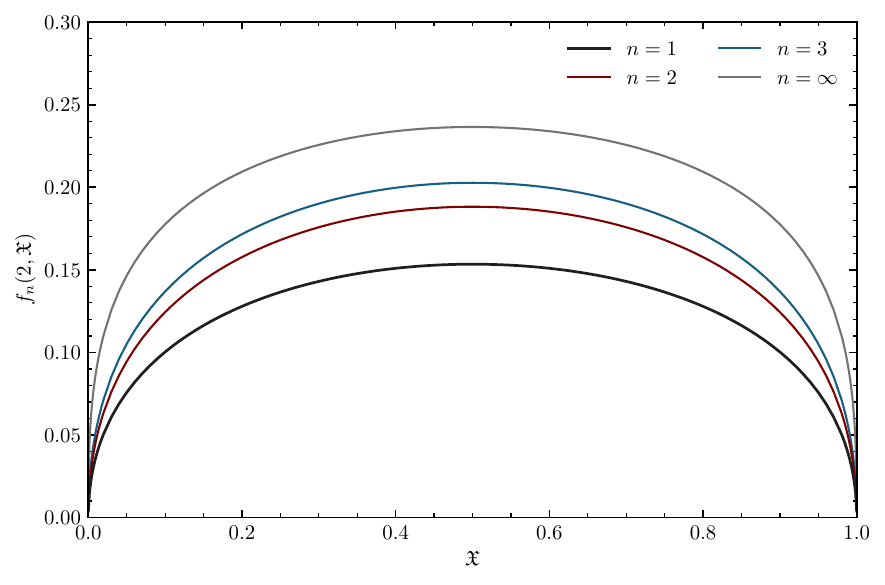}
    \caption{Radius-dependent part of the Rényi mutual information at $\eta=2$, $f_n(2,\X)=\frac{1}{n-1}\log \cF_n(2,\X)$, from \eqref{eq:Deltanfn}; the curve $n=1$ is \eqref{eq:f(2,X)}.}
    \label{fig:fn(2,X)}
\end{figure}

\subsection{Properties and the XX chain}\label{sec:XXchain}

\begin{figure}[h!]
    \centering
    \includegraphics[width=\textwidth]{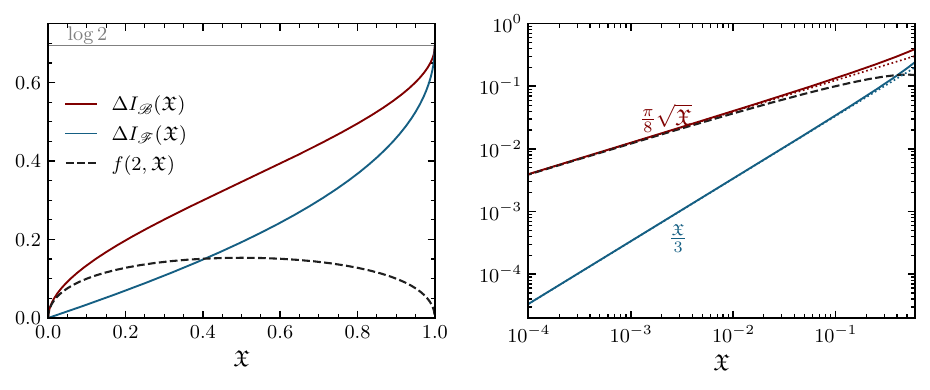}
    \caption{Left: The entropic weights of the two lines, $\DIF(\X)$ and $\DIB(\X)$, and their difference $f(2,\X)$. Both weights reach $\log 2$ as the intervals touch. Right: The same functions at large separation, on logarithmic axes, with the asymptotic forms \eqref{eq:eta2longdistance} (dotted). At large separation $f$ is carried entirely, at leading order, by the intertwiners, $f\simeq\DIB\simeq\frac{\pi}{8}\sqrt{\X}$, while $\DIF\simeq\X/3$.}
    \label{fig:eta2anatomy}
\end{figure}

Figure \ref{fig:eta2anatomy} shows the two weights and their difference. Each rises from zero at large separation to $\log 2$ when the intervals touch: there the arc covers the whole folded circle and the half-filled level contributes its full $\log 2$, and the intertwiners supply one full bit, the logarithm of the index in \eqref{eq:N,M,comm}. Saturation at $\log |\Z_2|$ is what one expects for a finite symmetry when the regions become complementary \cite{Casini:2019kex}; here we have the whole interpolation. Their difference $f$ vanishes at both ends and is largest at the symmetric point, where everything is elementary: $\DIF(\frac{1}{2})=\log 2-\frac{1}{2},\ \DIB(\frac{1}{2})=\frac{1}{2}\log 2,$ and $f(2,\frac{1}{2})=\frac{1}{2}(1-\log 2)$.

The two ends are where the formulas meet the operator content. At large separation, 
$\DIF(\X)\simeq \frac{\pi^2\mu^2}{12}$ and $\DIF(1-\X)\simeq \log 2-\frac{\pi}{4}\sqrt{\X}$ 
give
\begin{equation}\label{eq:eta2longdistance}
    \DIF (\X)=\frac{\X}{3}+O(\X^2)\,,\qquad \DIB(\X)=\frac{\pi}{8}\sqrt{\X}+O(\X)\,.
\end{equation}
The first is the leading term of $I_\fF=-\frac{1}{3}\log (1-\X)$. Almost all of the fermion's long-range correlation is carried by odd bilinears, which the projection removes; the lightest operators of $\fO$ that connect the two intervals have dimension one and only enter at $O(\X^2)$. 
The second is a sharper test of our calculation. We never directly computed $\DIB$. It was inferred from $\DIF$ through the certainty relation. Yet its coefficient is exactly that of the lightest intertwiners, the two operators $\pm (\frac{1}{2},\frac{1}{2})$ of \eqref{eq:kLkR} with dimension $\frac{1}{4}$. For $N$ scalar primaries of dimension $d$, the leading mutual information between distant intervals is $\frac{N}{4}\mathrm B(2d+1,\frac{1}{2})(\frac{\X}{4})^{2d}$ \cite{Calabrese:2010he,Cardy:2013nua}, which for $N=2$ and $d=\frac{1}{4}$ is $\frac{\pi}{8}\sqrt{\X}$. This checks the Riemann--Hilbert input and the certainty relation together, and it is physical: distant blocks of the XX chain are correlated much more strongly than distant blocks of free fermions, $\sqrt{\X}$ against $\X$, because the spin chain contains the dimension-$\frac{1}{4}$ transverse spin. The touching limit is the mirror image, by \eqref{eq:GammaX1X} and the symmetry of $f$: $\DIB \simeq \log 2-\frac{\pi}{8}\sqrt{1-\X}$, $\DIF \simeq \log 2-\frac{\pi}{4}\sqrt{1-\X}$, and $f\simeq \frac{\pi}{8}\sqrt{1-\X}$.

On the lattice the decomposition appears literally. The XX chain is the half-filled tight-binding chain written in spin variables. For one block the XX and tight-binding reduced density matrices coincide; for two blocks separated by a gap $B$ they differ by a Jordan--Wigner string through the gap. In the occupation basis of $A_1$ followed by $A_2$ \cite{Fagotti:2010yr,Coser:2015dvp}, 
\begin{equation}\label{eq:rhoXX}
\rho_{\mathrm{XX}}=\rho_\fO+\big[\Tr_B\left((-1)^{N_B}\rho\right)\!\big]_{\text{odd on }A_2}\, ,
\end{equation}
where $\rho$ is the tight-binding state on $A\cup B$, $\rho_\fO$ is the parity average restricted to $A$, and the bracket keeps the matrix elements that change the occupation of $A_2$ by an odd number. The first term is the parity-projected fermion state; the second is the intertwiner sector, carried by the string. The string is itself a line: $(-1)^{N_B}$ is the fermion-parity line wrapped around the gap, the same line that runs along a $\cB$-cycle in Figure~\ref{fig:replica}, and the term it produces is exactly the twisted sector that the dual line detects.

\begin{figure}[h!]
    \centering
    \includegraphics[width=0.7\linewidth]{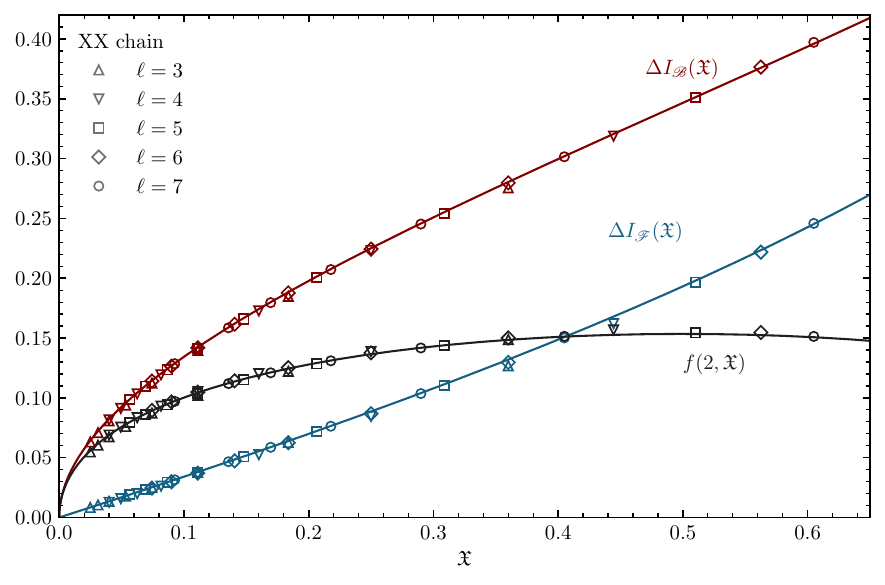}
    \caption{The decomposition $f=\DIB-\DIF$ on the lattice. Symbols: two blocks of $\ell=3$ to $\ell=7$ sites of the XX and half-filled tight-binding chains, separated by even gaps, evaluated through entropy differences \eqref{eq:differences}. Lines: \eqref{eq:Delta(mu)}, \eqref{eq:Gamma(X)}, \eqref{eq:f(2,X)}. No parameters are fitted.}
    \label{fig:XXchain}
\end{figure}

Since the single-interval entropies are the same in all three theories, the two weights and $f$ are differences of the entropies of the same two-interval region:
\begin{equation}\label{eq:differences}
    \DIF(\X)=S_\fO(A)-S_\fF(A)\,,\quad \DIB(\X)=S_\fO(A)-S_\fB(A)\,,\quad 
    f(2,\X)=S_\fF(A)-S_\fB(A)\,.
\end{equation}
All three states are built from Gaussian operators, so these differences can be computed exactly in the Fock space of $A$, in sectors of fixed total occupation. Single-block entropies and their cutoff dependence cancel, and no parameters are fitted. We use even gaps, for which $\langle (-1)^{N_B}\rangle\neq 0$ at half filling and the second term of \eqref{eq:rhoXX} is a regular Gaussian operator. Figure \ref{fig:XXchain} shows that each piece converges separately.

\section{Discussion}

Starting from the modified Villain lattice, we constructed the reduced density matrices for disjoint intervals in  which the compact sectors are kept explicitly. For two intervals, this organizes the von Neumann entropy into a charge entropy, a Gaussian core common to all sectors, and a compactness correction $\Delta_\mathrm{cpt}=\Delta_\mathrm{deph}+\Delta_\mathrm{mix}$. Beyond an explicit $\pm \frac{1}{2}\log \eta$ term, all of the radius dependence of the mutual information sits in $\Delta_\mathrm{cpt}$.
The rest of the paper approached $\Delta_\mathrm{cpt}$ mainly from three directions: as an expansion in Gaussian overlaps at large radius, through its curvature $c_2(\X)$ at the self-dual point, and exactly at $\eta=2$.
All of them bypass the dimension-changing theta functions that obstruct the replica limit.

The case $\eta=2$ teaches us the kind of structure that makes a special radius solvable. There the compact boson and the fixed-spin fermion are both finite extensions of a common even theory. Each extension is undone by a $\Z_2$ line wrapped around one interval. Folding turns the fermion's line into a change in a single mode, and the entropic certainty relation fixes the boson's line without computing it. Placed on cycles of the replica surface, the same lines make the moments factorize mode by mode. The answers also have a physical reading. Distant blocks of the XX chain are correlated as $\sqrt{\X}$ rather than $\X$, because the spin chain contains the dimension-$\frac{1}{4}$ transverse spin, carried across the gap by the Jordan--Wigner string.

Several interesting questions remain open for future investigation. The most immediate is whether the reduced density matrix can be diagonalized, or the overlap expansion resummed, to give $f(\eta,\X)$ at arbitrary radius. At $\eta=p\in \Z$, the bosonic half of our argument survives, since $\DIB(\X)+\DIB(1-\X)=\log p$. It would be very interesting if one could find a counterpart to the fold and triality that reduces the other half to a rank-one problem. Section \ref{sec:GaugedFermion} with complex weights on the parity line gives the negativity of the Dirac fermion \cite{CKL2}. Negativity obeys no certainty relation, so that of the gauged fermion at $\eta=2$ remains open. The compact boson also provides a natural setting for symmetry-resolved refinements of our results, including the enhanced $SO(4)$ symmetry at $\eta=1$ and Tambara--Yamagami fusion category symmetry $\text{TY}(\Z_p)$ at $\eta=p\in \Z$. For the latter, the simple boundaries treated in Section \ref{sec:2} are not invariant under the duality defect, so one must first take into consideration how the non-invertible lines interact with the entangling cut. Finally, the microscopic methods developed here could be extended to other theories admitting modified Villain descriptions, including abelian gauge theories and Chern--Simons, to investigate how their gauge constraints and dualities organize bipartite entanglement.

\section*{Acknowledgements} 
We thank Luca Delacrétaz, Jonah Kudler-Flam, Ramanjit Sohal, and Marvin Qi for useful conversations. LLM tools (ChatGPT and Claude) were used to check calculations and numerics, make figures, and literature review. CC and TK are supported by the Simons Collaboration on Global Categorical Symmetries and the US Department of Energy Grant 5-29073. BL acknowledges support from the University of Chicago's Quad grants.

\appendix
\section{Continuum limits}\label{app:A}
We collect the continuum calculations used in Sections \ref{sec:2} and \ref{sec:largeEta}. Throughout, the radius, number of intervals, and distinct endpoint fractions are fixed as $N\to\infty$. The single-cut calculation fixes the lattice reflection phases; the multi-interval problem adds propagation between cuts and the response to compact charge transfers. Appendix \ref{app:A.1} treats one interval and fixes the endpoint reflection. Appendix \ref{app:A.2.} works out the Gaussian core of two intervals, where the bulk scattering between cuts reduces to a Riemann--Hilbert problem with hypergeometric periods. Appendix \ref{app:A.3} poses the same Riemann--Hilbert problem for $k$ intervals: at real replica frequency it gives the response to compact charge transfers, and at imaginary frequency the Gaussian core. Appendix \ref{app:A.4} evaluates the same response at complex frequency for the displacement kernel of Section~\ref{sec:largeEta}.

\subsection{Single interval}\label{app:A.1}

The Dirichlet and Neumann cores have the same finite-$N$ spectrum: their matrix pairs are $(\sfP,\sfQ)$ and $(\sfQ^{-1},\sfP^{-1})$. We therefore calculate the oscillator contribution once and obtain the charge distributions by T-duality.

For a single interval, the Schur complement reduces to
\begin{equation}
    \sfK/\sfK_{II}
    =\frac{1}{2\Lambda_N}
    \begin{pmatrix}
        1 & -1\\
        -1 & 1
    \end{pmatrix}\,,
\end{equation}
where $\Lambda_N=\sfKK_{00}-\sfKK_{0\ell}$.
Taking a finite difference of the Fourier sum for $\sfKK$ gives
\begin{align}
\begin{aligned}
\Lambda_N&=  \frac{1}{N}\sum_{j=1}^\ell \cot \frac{\pi(j-\frac{1}{2})}{N}=\Lambda +o(1)\,,\qquad
\label{eq:Lambda}
     \Lambda\coloneqq\frac{1}{\pi}\log\!\left(\frac{4e^{\gamma_\mathrm{E}}N}{\pi}\sin\frac{\pi\ell}{N}\right)\,.
\end{aligned}
\end{align}
To fix the $O(1)$ term, we separate the singular part $[\pi(j-\frac{1}{2})]^{-1}$ from each summand. The singular contribution is $\frac{1}{\pi}[\psi(\ell+\frac{1}{2})-\psi(\frac{1}{2})]=\frac{1}{\pi}\log(4e^{\gamma_\mathrm E}\ell)+o(1)$, where $\psi=\Gamma'/\Gamma$ is the digamma function, and $\gamma_\mathrm E$ is the Euler--Mascheroni constant. 
The regular remainder approaches the integral
$\frac{1}{\pi}\int_0^{\pi\ell/N} dx\,(\cot x-x^{-1})
=\frac{1}{\pi}\log\left[
\frac{N}{\pi\ell}\sin\frac{\pi\ell}{N}\right]$.

At fixed radius, the winding distribution for the Dirichlet cut broadens as $\Lambda_N\to\infty$.
Poisson resummation gives its normalization as
\begin{equation}\label{eq:normalizationpoisson}
    Z_\mathrm{Dir}=\sum_{q\in \Z}e^{-\frac{\pi \eta}{\Lambda_N}(q+\delta)^2}=\sqrt{\frac{\Lambda_N}{\eta}}\sum_{r\in \Z}e^{-\frac{\pi \Lambda_N}{\eta}r^2+2\pi ir\delta}\, ,
\end{equation}
where $\delta=(\theta_2-\theta_1)/2\pi$.
The $r=0$ term dominates, independently of the boundary shift.
Applying $1-\eta\partial_\eta$ to $\log Z_\mathrm{Dir}$ and using T-duality, we obtain 
\begin{equation}\label{eq:H(p)DirNeu}
    H^\Dir(\mathsf q)=\frac{1}{2}\log \frac{e\Lambda}{\eta}+o(1)\,,\qquad H^\Neu(\mathsf q)=\frac{1}{2}\log (e\eta\Lambda)+o(1)\,.
\end{equation}
The boundary shifts affect only vanishing corrections. The oscillator calculation must retain the subleading term that cancels $\frac{1}{2}\log \Lambda$. 

The common Gaussian entropy is determined by the positive frequencies of $\sfP f=\coth^2(\pi \omega)\sfQ f$ as explained in Section \ref{sec:2.2}. The strategy is to solve this eigenproblem separately in the bulk of the interval, where it becomes a convolution, and near each cut, where the lattice matters; matching the two fixes the quantization of the frequencies. Away from the cuts, the lattice operator $(\sfP+\sfQ)^{-1}(\sfP-\sfQ)$, whose eigenvalues are $\operatorname{sech}(2\pi\omega)$,  becomes a convolution in the continuum limit, with kernel $(4\pi )^{-1}\mathrm{sech}[(\chi-\chi')/4]$ in the coordinate
\begin{equation}\label{eq:convol}
    \chi(x)=\log\frac{\sin(\pi x/N)}{\sin(\pi(\ell-x)/N)}\,.
\end{equation}
The corresponding bulk eigenfunctions are 
\begin{equation}
f_\omega(x)=C_+e^{i\omega\chi(x)}+C_-e^{-i\omega \chi(x)}\,.   
\end{equation}

Since $\chi$ sends the cuts to $\pm \infty$, the lattice endpoint problem is needed to fix the frequency spacing.
Keeping $x,y$ fixed near the left cut gives the half-line kernels
\begin{equation}
\begin{aligned}
    (\sfP_\mathrm{e})_{xy}&=\frac{1}{\pi [\frac{1}{4}-(x-y)^2]}\,,\\[1em]
(\sfQ_{\mathrm{e}}^{-1})_{xy}&=\frac{1}{\pi}\bigg[\psi\bigg(x+\frac{1}{2}\bigg)+\psi\bigg(y+\frac{1}{2}\bigg)-\psi\bigg(|x-y|+\frac{1}{2}\bigg)-\psi\bigg(\frac12\bigg)\bigg]\,.
\end{aligned}
\end{equation}
Their product $\sfQ_{\mathrm e}^{-1}\sfP_\mathrm{e}$ commutes with the difference operator
\begin{equation}
    (\mathcal L f)_x=2x^2f_{x}-x\bigg(x+\frac{1}{2}\bigg)f_{x+1}-x\bigg(x-\frac{1}{2}\bigg)f_{x-1}\,, \qquad f_0=0\,.
\end{equation}
For large $x$, $\mathcal L$ approaches $-(x\partial _x)^2$, so its eigenvalue on the bulk waves is $\omega^2$. We can therefore solve the endpoint problem using the recurrence $\mathcal L f=\omega^2 f$. The generating function regular at $t=0$ and its coefficient asymptotics at $t=1$ give
\begin{equation} \label{eq:fxzx}
\begin{gathered}
    \sum_{x\ge 1} f_xt^{x-1}=f_1\frac{\sin (2\omega\,  \mathrm{artanh}\sqrt{t})}{2\omega \sqrt{t}(1-t)}\,,\\[.5em]
    f_x\sim \frac{f_1}{4i\omega} \bigg[\frac{(4x)^{i\omega}}{\Gamma(1+i\omega)}- \frac{(4x)^{-i\omega}}{\Gamma(1-i\omega)}\bigg]\,,\qquad 1\ll x\ll \ell\,.
\end{gathered}
\end{equation}
The right endpoint follows by $x\mapsto \ell-x$. Using $\log (4x)= \chi+\pi \Lambda -\gamma_\mathrm E+o(1)$ and $\log [4(\ell-x)]=-\chi +\pi \Lambda-\gamma_\mathrm E+o(1)$ in the respective overlap regions fixes the standing wave condition
\begin{equation} \label{eq:phase}
    2 \pi\Lambda \omega_r-2\varphi(\omega_r)= \pi r\,,\qquad r=1,2,\dots\,,
\end{equation}
where the endpoint phase 
\begin{equation}
\varphi(\omega)=\gamma_\mathrm E\omega+\Im \log \Gamma(1+i\omega)
\end{equation}
is chosen continuously from $\varphi(0)=0$. The oscillator levels start at $r=1$, since the original lattice eigenvalue problem admits only positive frequencies.

Differentiating the quantization condition \eqref{eq:phase}  gives the smooth mode density
\begin{equation}
    \frac{dr}{d\omega}=2\Lambda-\frac{2}{\pi}\varphi'(\omega)=2\Lambda -\frac{2}{\pi}[\gamma_\mathrm E+\Re\psi(1+i\omega)]\,.
\end{equation}
Replacing the entire discrete entropy sum by an integral with this density would miss a logarithmic correction, since $s(\omega)=1-\log(2\pi\omega)+O(\omega^2)$ is singular at zero. Instead, we keep the discrete sum over the reference levels $r/2\Lambda$ and expand $s(\omega)$ in the phase-induced shift $\varphi/\pi\Lambda$:
\begin{equation}
\sum_{r=1}^\infty\bigg[s(\omega_r)-s\bigg(\frac{r}{2\Lambda}\bigg)\bigg]\approx\frac{1}{\pi\Lambda}\sum_{r=1}^\infty s'\bigg(\frac{r}{2\Lambda}\bigg)\varphi\bigg(\frac{r}{2\Lambda}\bigg)\,.
\end{equation}
Since $\varphi(\omega)=O(\omega^3)$, the product $s'(\omega)\varphi(\omega)$ is regular at zero and decays exponentially at infinity. The resulting correction can therefore be evaluated as an integral, giving
\begin{equation}\label{eq:S(rho0)}
    S(\rho_0)=\sum_{r=1}^\infty s\bigg(\frac{r}{2\Lambda}\bigg)+\varsigma_1+o(1)\,,
\end{equation}
where the endpoint correction is
\begin{equation}\label{eq:varsigma}
\varsigma_1=\frac{2}{\pi}\int_0^\infty d\omega\ s'(\omega)\varphi(\omega)
=-\,0.0209756425...\,. 
\end{equation}
The modular transformation of the Dedekind eta function   gives the large-$\Lambda$ asymptotics \cite{Michel:2016fex}:
\begin{align}
    \sum_{r=1}^\infty s\bigg(\frac{r}{2\Lambda}\bigg)&= -(1+\Lambda \partial_\Lambda) \log 
    \eta_\mathrm D\bigg(\frac{i}{2\Lambda}\bigg)
    =\frac{1}{3}\pi \Lambda-\frac{1}{2}\log (2e\Lambda)+o(1)\,.
\end{align}
Then,
\begin{align}
S(\rho_{0}^{\mathrm{Dir}})=S(\rho_{0}^{\mathrm{Neu}})= \frac{1}{3}\pi\Lambda-\frac12\log\Lambda-\frac12\log2-\frac12+\varsigma_1 +o(1)\,.
\end{align}
Adding \eqref{eq:H(p)DirNeu} cancels the $\log \Lambda$ terms and the accompanying constants $\pm 1/2$. The total entropy is therefore
\begin{align}
S(\rho_{A}^{\mathrm{Dir/Neu}})&= \frac{1}{3}\pi\Lambda\mp \frac{1}{2}\log \eta-\frac{1}{2}\log 2+\varsigma_1+o(1)\,.
\end{align}
The compact contribution thus removes the Gaussian core's $\log\log N$ term. The remaining radius-dependent boundary constants are exchanged by T-duality, while the fixed endpoint values affect only vanishing corrections. The factors $4e^{\gamma_\mathrm E}$ and $\varsigma_1$ retain the lattice normalization.

\subsection{Two-interval Gaussian core}\label{app:A.2.}
For two intervals, the endpoint solution is unchanged, but the bulk equation is no longer of convolution type and  couples all four cuts. 
Define
\begin{equation}\label{eq:XnLambda}
    \X =\frac{\sin[\pi(v_1-u_1)/N]\sin[\pi(v_2-u_2)/N]}{\sin[\pi (u_2-u_1)/N]\sin[\pi(v_2-v_1)/N]}\,,\qquad \Lambda=\Lambda_1+\Lambda_2+\frac{1}{\pi}\log (1-\X)\,.
\end{equation}
The calculation has three steps: rewrite the lattice eigenproblem as a Riemann--Hilbert problem for two Cauchy transforms, solve it with hypergeometric periods, and combine the resulting bulk scattering with the single-cut reflection of Appendix \ref{app:A.1}.

To expose the period constraints, let $\sfD_A$ and $\sfD_B$ be the lattice derivative restricted to the interior fields.
For the eigenproblem $\sfP f=\coth^2(\pi\omega)\sfQ f$, introduce
\begin{equation}
    \sigma =\sfD_A f\, ,\qquad \tau =-\cosh(\pi \omega)\sfD_B(\sfD_B^\sfT\sfKK\sfD_B)^{-1}\sfD_B^\sfT\sfKK\sigma\, .
\end{equation} 
The eigenproblem then becomes
\begin{equation}\label{eq:eigenvaleq2}
\sfD_A^\sfT\sfKK(\sigma+\cosh(\pi\omega)\tau)=0\, ,\qquad \sfD_B^\sfT\sfKK(\cosh(\pi \omega)\sigma+\tau)=0\, .
\end{equation}
The normalization of $\tau$ is chosen so that \eqref{eq:eigenvaleq2} is the stationarity condition of Appendix~\ref{app:A.3} \textbf{(ii)} at imaginary replica frequency, $\cos(\pi \alpha)\to \cosh(\pi \omega)$ at $\alpha=i\omega$. The densities are neutral on each connected component, since $\mathbf 1_{A_i}^\sfT\sfD_A=0$ and $\mathbf 1_{B_i}^\sfT\sfD_B=0$.

Rescaling the gradients by $N$ gives continuum densities $\sigma(\hat x),\tau(\hat x)$ in the circle coordinate  $\hat x=x/N\in\mathbb R/\mathbb Z$. 
The continuum densities are supported on $A$ and $B$ and obey $\int_{A_i}\sigma=\int_{B_i}\tau =0$.
We map the circle to the real line by $s(\hat x)=-\cot(\pi\hat x)$, with the lattice origin chosen inside $B_2$, as in Section~\ref{sec:2.3.1}. The endpoints are mapped to
$\mathsf u_i=-\cot(\pi u_i/N)$ and $\mathsf v_i=-\cot(\pi v_i/N)$, with $\mathsf u_1<\mathsf v_1<\mathsf u_2<\mathsf v_2$.
The densities transform as
$\sigma(s)\,ds=\sigma(\hat x)\,d\hat x$ and
$\tau(s)\,ds=\tau(\hat x)\,d\hat x$,
preserving the neutrality constraints.

 Away from coincidence, the lattice kernel $\sfKK$ approaches the logarithmic kernel on the circle. Under the coordinate transformation, the kernel becomes $ G(s,s')=-\frac{1}{\pi}\log |s-s'|$, up to additive terms that drop out of the bulk equations by neutrality. The lattice derivatives in \eqref{eq:eigenvaleq2} give the principal-value kernel $1/(s-s')$. Introduce the Cauchy transforms
\begin{equation}
    \mathfrak G(z)=\int_{A}ds\ \frac{\sigma(s)}{s-z}\,,\qquad \mathfrak T(z)=\int_{B}ds\ \frac{\tau(s)}{s-z}\,,\qquad \boldsymbol{\Phi}=(\mathfrak G,\mathfrak T)^\sfT\,,
\end{equation}
for $z\in\mathbb C\setminus\mathbb R$.
Here $A,B$ are understood as the intervals in the line coordinates. The jump of $\bm\Phi$ across the real line determines the density, while the average of its two boundary values gives the principal-value integrals. Equation~\eqref{eq:eigenvaleq2} consequently takes the form
\begin{equation}
\begin{aligned}
\bm\Phi(s+i0)&=\mathsf J_A\,\bm\Phi(s-i0)\, ,\qquad 
\mathsf J_A=\bigg(\,\begin{matrix}
-1&-2\cosh(\pi\omega)\\
0&1
\end{matrix}\bigg)\, ,\quad
&s&\in A\, , \\
\bm\Phi(s+i0)&=\mathsf J_B\,\bm\Phi(s-i0)\, ,\qquad
\mathsf J_B=\bigg(\,\begin{matrix}
1&0\\
-2\cosh (\pi \omega)&-1
\end{matrix}\bigg)
\, ,\quad &s&\in B\, .
\end{aligned}
\end{equation}
Neutrality and regularity at infinity, which corresponds to an interior point of $B_2$, imply $\boldsymbol{\Phi}(z)=O(z^{-2})$ as $z\to\infty$.
This is the Riemann--Hilbert formulation of the continuum limit of the lattice spectral problem.

Multiplying  $\bm\Phi$ by $\mathsf J_B$ in the upper half-plane removes the jump across $B$:
\begin{equation}
    \tilde{\bm\Phi}(z)=
    \begin{cases}
        \mathsf J_B\bm\Phi(z)\,,\quad & \Im z>0\,,\\
        \bm\Phi(z)\,,\quad & \Im z<0\,.
    \end{cases}
\end{equation}
The remaining jump matrix $\mathsf J_B\mathsf J_A$ across $A$ has eigenvalues $e^{\pm 2\pi \omega}$,  so the scalar jump conditions are solved by $\mathcal R(z)^{\pm i\omega}$ times functions analytic away from the endpoints, where
\begin{equation}
    \mathcal R(z)=\frac{\mathcal U(z)}{\mathcal V(z)}\,,
    \qquad
    \mathcal U(z)=(z-\mathsf u_1)(z-\mathsf u_2)\,,
    \qquad
    \mathcal V(z)=(z-\mathsf v_1)(z-\mathsf v_2)\,.
\end{equation}
The branch of $\log \mathcal R(z)$ is chosen with cuts along $A$,
such that
\begin{equation}
    \log \mathcal R(s\pm i0)=\log|\mathcal R(s)|\mp i\pi\,,
    \qquad s\in A\,,
\end{equation}
and $\log \mathcal R(z)\to 0$ as $z\to\infty$.
The general solution takes the form
\begin{equation}
    \tilde{\bm\Phi}(z)=\kappa_+ \mathcal R(z)^{i\omega}r_+(z)
    +\kappa_-\mathcal R (z)^{-i\omega}r_-(z)\,,
\end{equation}
where the eigenvectors $\kappa_\pm=(1,-e^{\pm \pi\omega})^\sfT$ correspond to the eigenvalues $e^{\pm 2\pi\omega}$ of $\mathsf J_B\mathsf J_A$.
The same jumps at real replica frequency, $\cosh(\pi \omega)\to \cos(\pi \alpha)$, govern the charged problem of Appendix~\ref{app:A.3}.

The endpoint asymptotics of Appendix \ref{app:A.1} give singularities of the form $(z-\mathsf e)^{-1\pm i\omega}$ near each endpoint, with the exponent shifted by $-1$ due to differentiation.
Thus $r_\pm(z)$ can have at most simple endpoint poles.
Since $\mathcal R(z)\to 1$ as $z\to\infty$, the decay condition requires $r_\pm(z)=O(z^{-2})$. The rational functions can therefore be parametrized as
\begin{equation}
\begin{aligned}
    r_+(z)=\frac{c_+}{\mathcal U(z)}+\frac{d_+}{\mathcal V(z)}
    +\ell_+\frac{\mathcal R'(z)}{\mathcal R(z)}\,,
    \,\qquad
    r_-(z)=\frac{c_-}{\mathcal V(z)}
    +\frac{d_-}{\mathcal U(z)}
    +\ell_-\frac{\mathcal R'(z)}{\mathcal R(z)}\,,
\end{aligned}
\end{equation}
where $c_\pm,d_\pm,\ell_\pm$ are constants.

With this ansatz, the densities are recovered as
\begin{equation}
    \frac{i\sinh(\pi\omega)}{\pi}
    \left(
    -|\mathcal R(s)|^{i\omega}\, r_+(s)
    +|\mathcal R(s)|^{-i\omega}\,r_-(s)
    \right)=\begin{cases}
    \sigma(s)\,,& s\in A\,,
    \\
    \tau(s)\,,& s\in B\,.
    \end{cases}
\end{equation}
The two independent neutrality constraints are
$\int_{\mathsf u_1}^{\mathsf v_1}ds\ \sigma(s)=0$, $\int_{\mathsf v_1}^{\mathsf u_2}ds\ \tau(s)=0$,
where the integrals are understood in the finite-part sense. Introduce the periods
\begin{equation}
   \mathfrak  A_\alpha=\int_{\mathsf u_1}^{\mathsf v_1}
    ds\ \frac{|\mathcal R(s)|^\alpha}{\mathcal U(s)}\,,
    \qquad
   \mathfrak B_\alpha=\int_{\mathsf v_1}^{\mathsf u_2}
    ds\ \frac{|\mathcal R(s)|^\alpha}{\mathcal U(s)}\,,
\end{equation}
defined initially for $0<\Re\alpha<1$ and analytically continued outside this strip. Setting $\alpha=i\omega$, the neutrality constraints become\footnote{
The $\ell_\pm$ terms are total derivatives and have vanishing finite-part periods.}
\begin{equation}\label{eq:period_constraint}
    \Pi_\alpha\bigg({c_+\atop c_-}\bigg)
    =
    \Pi_{-\alpha}\bigg({d_-\atop d_+}\bigg)\,,\qquad    \Pi_\alpha=
    \begin{pmatrix}
     \mathfrak    A_\alpha&\mathfrak A_{1-\alpha}\\
       \mathfrak  B_\alpha&-\mathfrak B_{1-\alpha}
    \end{pmatrix}\,.
\end{equation}

A M\"obius transformation taking the endpoints to
$0,\X,1,\infty$ turns the periods into Euler integrals, and gives $F_\alpha(\X)$ and $F_\alpha(1-\X)$. This is the origin of the hypergeometric functions familiar from continuum two-interval calculations \cite{Calabrese:2009ez,Arias:2018tmw}. Specifically, we find
\begin{equation}
    \det\Pi_\alpha
    =-\frac{2}{(\mathsf u_2-\mathsf u_1)
    (\mathsf v_2-\mathsf v_1)}
    \bigg(\frac{\pi}{\sin(\pi\alpha)}\bigg)^{\!2}
    F_\alpha(\X)F_\alpha(1-\X)\,.
\end{equation}

Near each endpoint, we write the field $f$ as
\begin{equation}
\begin{aligned}
    f(s)\,&\sim\, 
    \begin{cases}
    \ \beta_{\mathsf e}^{\rm in}\,|\mathcal R(s)|^{i\omega}
    +\beta_{\mathsf e}^{\rm out}\,|\mathcal R(s)|^{-i\omega}\,,\quad&\mathsf e=\mathsf u_i\,,
    \\[.25em]
    \ \beta_{\mathsf e}^{\rm in}\,|\mathcal R(s)|^{-i\omega}
    +\beta_{\mathsf e}^{\rm out}\,|\mathcal R(s)|^{i\omega}\,,\quad &\mathsf e=\mathsf v_i\,,
    \end{cases}
\end{aligned}
\end{equation}
where incoming and outgoing are defined with respect
to the bulk.
The six coefficients $c_\pm,d_\pm,\ell_\pm$ are subject to two independent period constraints \eqref{eq:period_constraint}, leaving four degrees of freedom that can be used to specify the four incoming amplitudes at the endpoints.
The local coordinate rescaling is $|s-\mathsf e|\simeq \pi(1+\mathsf e^2)(x/N)$, where $x$ is the lattice distance from the endpoint.
Define the endpoint factors $g_{\mathsf u_i}=|\mathcal R'(\mathsf u_i)|$ and $g_{\mathsf v_i}=|(\mathcal R^{-1})'(\mathsf v_i)|$,
so that the incoming and outgoing waves behave as $\beta_\mathsf e^\mathrm{in/out}(g_\mathsf e|s-\mathsf e|)^{\pm i\omega}$ near each endpoint.
The endpoint solution \eqref{eq:fxzx} then gives
$\bm\beta^\mathrm{in} =\mathsf R_\mathrm{edge}\,\bm\beta^\mathrm{out}$, with the diagonal reflection matrix
\begin{equation}
    (\mathsf R_\mathrm{edge})_{\mathsf e\mathsf e}  =-\left(\frac{4N}{\pi(1+\mathsf e^2)g_{\mathsf e}}\right)^{\!2i\omega}  \frac{\Gamma(1-i\omega)}{\Gamma(1+i\omega)}\,.
\end{equation}

The bulk solution determines the scattering matrix through
$\bm\beta^\mathrm{out}
=\mathsf S_\mathrm{bulk}\,\bm\beta^\mathrm{in}$.
Integrating the density near each endpoint gives
\begin{equation}
\begin{aligned}
    \begin{pmatrix}
        \beta_{\mathsf u_i}^\mathrm{in}\\
        \beta_{\mathsf v_i}^\mathrm{in}
    \end{pmatrix}
    =\frac{\sinh(\pi\omega)}{\pi\omega}
    \begin{pmatrix}
        -c_+/\,\mathcal U'(\mathsf u_i)-\ell_+\\
        c_-/\,\mathcal V'(\mathsf v_i)-\ell_-
    \end{pmatrix}\,,\quad
    \begin{pmatrix}
        \beta_{\mathsf u_i}^\mathrm{out}\\
        \beta_{\mathsf v_i}^\mathrm{out}
    \end{pmatrix}
    =\frac{\sinh(\pi\omega)}{\pi\omega}
    \begin{pmatrix}
        -d_-/\,\mathcal U'(\mathsf u_i)-\ell_-\\
        d_+/\,\mathcal V'(\mathsf v_i)-\ell_+
    \end{pmatrix}\,.
\end{aligned}
\end{equation}
Thus the incoming and outgoing amplitude vectors are
obtained by the same invertible linear map from
$(c_+,c_-,\ell_+,\ell_-)^\sfT$ and
$(d_-,d_+,\ell_-,\ell_+)^\sfT$, respectively.
Together with the period constraints
\eqref{eq:period_constraint}, this implies that
$\mathsf S_\mathrm{bulk}$ is similar to the block-diagonal matrix
$\mathrm{diag}\big[
       \Pi_{-i\omega}^{-1}\Pi_{i\omega}
        ,\big(\begin{smallmatrix}0&1\\1&0\end{smallmatrix}\big)\big]$.
Consequently,
\begin{equation}\label{eq:detSbulk}
    \det\mathsf S_\mathrm{bulk}(\omega)
    =-\frac{\det\Pi_{i\omega}}{\det\Pi_{-i\omega}}
    =-\frac{F_{i\omega}(\X)F_{i\omega}(1-\X)}
    {F_{-i\omega}(\X)F_{-i\omega}(1-\X)}\,.
\end{equation}

Standing waves satisfy
$\det(\mathsf R_{\text{edge}}\mathsf S_\mathrm{bulk}-\mathsf I_4)=0$. 
For the entropy, only the total scattering phase and the zero-frequency offsets are needed.
Since both $\mathsf R_\mathrm{edge}$ and $\mathsf S_\mathrm{bulk}$ are unitary for real $\omega$, the eigenvalues of their product can be written as $\{e^{i\theta_j(\omega)}\}_{j=1}^4$. We decompose the phase as
$\theta_j(\omega)=\theta_j(0)+\pi\Lambda\omega+\delta\theta_j(\omega)$, with $\delta\theta_j(0)=0$.
The quantization condition in each channel is $\theta_j(\omega)\in 2\pi\mathbb Z$.
Using 
$\pi\Lambda=2\log(4e^{\gamma_\mathrm E} N)
-\frac12\sum_{\mathsf e}
\log[\pi(1+\mathsf e^2)g_{\mathsf e}]$,
and combining the determinants of $\mathsf R_\mathrm{edge}$ and $\mathsf S_\mathrm{bulk}$, we obtain the total scattering phase
\begin{equation}\label{eq:SumTheta}
    \sum_{j=1}^4 \theta_j(\omega)=\pi+4\pi\Lambda\omega-8\varphi(\omega)+2\Im \log[F_{i\omega}(\X)F_{i\omega}(1-\X)]\,.
\end{equation}
The endpoint singularities of the period integrals imply that $\alpha\Pi_\alpha$ has  a finite and invertible limit as $\alpha\to0$. Hence $\Pi_{-i\omega}^{-1}\Pi_{i\omega}\to-\mathsf I_{2}$ as $\omega\to 0$. The eigenvalues of $\mathsf R_\mathrm{edge}\mathsf S_\mathrm{bulk}$ at zero frequency are $\{-1,1,1,1\}$, corresponding to the phase offsets $\{\pi,0,0,0\}$. Neglecting $\delta\theta_j$ defines the reference frequencies $(2r-1)/\Lambda$ in one channel and $2r/\Lambda$ in the other three, with $r\ge 1$.

As in Appendix \ref{app:A.1}, these lower levels must remain discrete. The modular transformation of the Dedekind eta function  gives
\begin{equation}
    \sum_{r\ge 1} \bigg[s\bigg(\frac{2r-1}{\Lambda}\bigg)+3s\bigg(\frac{2r}{\Lambda}\bigg)\bigg]=\frac{\pi\Lambda}{3}-\frac{3}{2}\log \Lambda +\log 2 -\frac{3}{2}+o(1)\,.
\end{equation}
Expanding the entropy about these reference levels, as in Appendix~\ref{app:A.1}, gives the finite correction 
\begin{equation}\label{eq:deltarho}
    \int_0^\infty d\omega\ s'(\omega)\bigg(\frac{4}{\pi}\varphi(\omega)-\frac{1}{\pi}\Im\log [F_{i\omega}(\X)F_{i\omega} (1-\X)]\bigg)\,.
\end{equation}
The phase correction is \(O(\omega)\) at zero, ensuring regularity of the integrand, while large frequencies are exponentially suppressed.
The first term of \eqref{eq:deltarho} gives $2\varsigma_1$, while the second gives $-C(\X)-C(1-\X)$, where
\begin{align}
C(\mathfrak X)=\frac{1}{\pi}\int_0^\infty d\omega\ s'(\omega) \Im \log F_{i\omega}(\X)=\frac{i}{2}\int_{-\infty}^\infty d \omega\,\frac{\pi\omega }{\sinh^2(\pi \omega)} \log F_{i\omega}(\X)\,.
\end{align}
This yields the core entropy in Section \ref{sec:2.4}. The logarithm is continued from zero, and conjugation makes the result real. The estimate is at fixed separated geometry, not in an endpoint-merging limit. The remainder vanishes only as $O(1/\Lambda)=O(1/\log N)$.

\subsection{Rényi moments of $k$ intervals}\label{app:A.3}

We derive the response and normalization entering \eqref{eq:TrRhoDirNeuANn}: the response matrix $\sfM_{k,n}$, the period determinant $\cJ_\alpha$, and the conditional moments behind \eqref{eq:RtoTheta}. Neumann follows throughout by the finite-lattice duality. The moments have a charged and a neutral part. The charged part is electrostatics: at each replica frequency, transferring compact charge between the intervals costs a minimal field energy, which a Riemann--Hilbert problem determines. Summed over replica frequencies, these energies give $\sfM_{k,n}$, which we then identify with the period matrix of the replica surface. The neutral part is the Gaussian core, whose spectrum follows from the same Riemann--Hilbert problem at imaginary frequency, as in Appendix~\ref{app:A.2.}.

\subsubsection*{(i) Replicated fields} For homogeneous Dirichlet values, set $\mathsf W_A=(e_{u_i}-e_{u_k})_{i<k}, \ \mathsf W_B=(e_{v_i}-e_{v_k})_{i<k},\ \mathsf w=e_{u_k}-e_{v_k}$, which place the relative charges $a_i,b_i$, between component $i$ and the last one, and the common charge $q$ on lattice links. The two wavefunctions on replica $s$ in \eqref{eq:TrRhoAn} have link fields
\begin{align}
\begin{aligned}
h_{s,s'}&=\sfD_A\phi_{A,s}+\sfD_B\phi_{B,s'}+2\pi(q\mathsf  w+\mathsf W_A a_s+\mathsf W_B b_{s'})\, .    %
\end{aligned}
\end{align}
Expanding $\sum_{s=1}^n(h_{s,s}^\sfT\sfKK h_{s,s}+h_{s+1,s}^\sfT\sfKK h_{s+1,s})$
defines $\sfH_{n,N},\ \mathsf B_{n,N}, \ \mathsf C_{n,N}$, the field, field-charge, and charge blocks of the sewn quadratic form of Section \ref{sec:2.3.2}. Gaussian integration gives \eqref{eq:TrRhoDirNeuANn1}; its powers $4\pi^2/\eta$ cancel against the one-copy normalization.

\subsubsection*{(ii) Charge transfer at one replica frequency}
The sewn form is cyclic in the replica index $s$, so it is diagonalized by the Fourier modes $e^{-2\pi ijs/n},\ j=1,\dots,n-1$. We call $\alpha=j/n$ the replica frequency. Each replica frequency decouples. At fixed charge transfers $(a,b)$, the Gaussian fields relax to the minimum field energy; the intervals act as conductors and this energy defines the response $\sfE_{\alpha,N}$ on the lattice and its continuum limit $\sfE_\alpha$.
At replica frequency $\alpha$, the cross term between the $A$ and $B$ variables acquires the factor $1+e^{-2\pi i\alpha}=2e^{-\pi i\alpha}\cos (\pi\alpha)$. Rephasing the $B$ variables by $e^{-i\pi \alpha}$ leaves the real response
\begin{equation}
    \binom{a}{b}^{\!\!\sfT} \sfE_{\alpha,N}\binom{a}{b}=\min_{\phi_A,\phi_B} \left[\sigma^\sfT\sfKK\sigma+\tau^\sfT\sfKK\tau+2\cos (\pi\alpha)\sigma^\sfT \sfKK\tau\right]\,,
\end{equation}
where $\sigma=\sfD_A\phi_A/2\pi+\mathsf W_A a$ and $\tau =\sfD_B\phi_B/2\pi+\mathsf W_B b$ are the link densities on $A$ and $B$.

In the continuum limit, we use the same real-line coordinate and logarithmic kernel $G(s,s')$ as in Appendix \ref{app:A.2.}, now with $k$ intervals and ordered endpoints $\mathsf u_1<\mathsf v_1<\cdots<\mathsf u_k<\mathsf v_k$,
so that $A_i=(\mathsf u_i,\mathsf v_i)$, with infinity in $B_k$. Unlike in Appendix \ref{app:A.2.}, the densities are neutral on $A$ and $B$ separately, but not necessarily on each connected component. The charge constraints are $\int_{A_i}\sigma=a_i$, $ \int_{B_i}\tau=b_i$ for $i<k$, with  the last components ($i=k$) fixed by $\int_A\sigma=\int_B\tau=0$.

Stationarity requires that the potentials
\begin{equation}
    \lambda_A=G(\sigma+\cos(\pi\alpha)\tau)\,,\qquad
    \lambda_B=G(\cos(\pi\alpha)\sigma+\tau)
\end{equation}
be constant on each $A_i$ and $B_i$, respectively: each interval is a conductor.
Differentiating these potentials gives the same jump conditions for the Cauchy transform $\bm\Phi$ as in Appendix \ref{app:A.2.}, with $\cosh(\pi\omega)$ replaced by $\cos(\pi\alpha)$.
The general solution is obtained as in Appendix
\ref{app:A.2.}, with $i\omega$ replaced by $\alpha$
and the functions generalized to
\begin{equation}
    \mathcal U(z)=\prod_{i=1}^k(z-\mathsf u_i)\,,
    \qquad
    \mathcal V(z)=\prod_{i=1}^k(z-\mathsf v_i)\,,
    \qquad
    \mathcal R(z)=\frac{\mathcal U(z)}{\mathcal V(z)}\,.
\end{equation}
For $0<\alpha<1$, endpoint integrability
restricts the allowed poles of the rational functions.
Together with the decay condition at infinity, this gives 
\begin{equation}
    \tilde{\bm\Phi}(z)=\kappa_+\mathcal R(z)^\alpha\,\frac{\cP_+(z)}{\mathcal U(z)}+\kappa_-\mathcal R(z)^{-\alpha}\,\frac{\cP_-(z)}{\mathcal V(z)}\,,
\end{equation}
where $\cP_\pm(z)=\sum_{r=0}^{k-2}c_{\pm,r}\,z^{r}$.
The periods of Appendix \ref{app:A.2.} generalize
to $(k-1)\times(k-1)$ matrices:
\begin{align}
    (\mathfrak A_\alpha)_{i\ell}=\int_{\mathsf u_i}^{\mathsf v_i}ds\ \frac{|\mathcal R(s)|^\alpha }{\mathcal U(s)}\,s^{\ell-1}\, ,\qquad (\mathfrak  B_\alpha)_{i\ell}=\int_{\mathsf v_i}^{\mathsf u_{i+1}}ds\ \frac{|\mathcal R(s)|^\alpha }{\mathcal U(s)}\,s^{\ell-1}\,,
\end{align}
for $i,\ell=1,\dots,k-1$.
The charge constraints determine the coefficient vectors $ c_\pm$ of $\cP_\pm$ through
\begin{equation}\label{eq:Palpha(pq')}
    \Pi_\alpha \binom{c_+}{c_-}=-\frac{\pi}{\sin (\pi\alpha)}\binom{a}{b}\,.
\end{equation}
Here $\Pi_\alpha$ retains the same block structure as in Appendix \ref{app:A.2.}, but is now a $2(k-1)\times 2(k-1)$ matrix.
The same periods define the normalized period determinant
\begin{equation}\label{eq:Jalpha}
    \cJ_\alpha =\frac{(-1)^{k-1}}{2^{k-1}}\left(\frac{\sin( \pi \alpha)}{\pi}\right)^{2(k-1)}\left[\prod_{i<j}(\mathsf u_j-\mathsf u_i)(\mathsf v_j-\mathsf v_i)\right]\det \Pi_\alpha\,,
\end{equation}
which enters
the Gaussian normalization in \textbf{(v)}.
It is positive for real $0<\alpha<1$, invariant under $\alpha \mapsto 1-\alpha$, and has the zero-frequency limit $\cJ_0=k/2^{k-1}$. For $k=2$, it reduces to $\cJ_\alpha=F_\alpha(\X)F_\alpha(1-\X)$ by the period calculation of Appendix \ref{app:A.2.}.

To recover the energy, write $f_+=|\mathcal R|^\alpha \cP_+/\mathcal U$ and $f_-=|\mathcal R|^{-\alpha}\cP_-/\mathcal V$. The potential derivatives on the complementary regions are
\begin{equation}
\begin{aligned}
\lambda_A'(s)&=\frac{\sin^2(\pi\alpha)}{\pi}(f_++f_-)\, ,\qquad&s\in B\, ,\\
\lambda_B'(s)&=-\frac{\sin^2(\pi\alpha)}{\pi}(f_++f_{-})\, ,\qquad&s\in A\, .
\end{aligned}
\end{equation}
Integrating relative to the reference component introduces the $(k-1)\times(k-1)$ cumulative matrix $(\sfL_{k-1})_{ij}=1$ for $j\le i$, zero otherwise, and yields
\begin{equation}
    \sfE_\alpha=\sin(\pi \alpha)\begin{pmatrix}
        \sfL_{k-1}^\sfT \mathfrak B_{\alpha}  &  \sfL_{k-1}^\sfT \mathfrak B_{1-\alpha}\\
        \sfL_{k-1} \mathfrak A_{\alpha}  &  -\sfL_{k-1} \mathfrak A_{1-\alpha}
    \end{pmatrix}\Pi_\alpha^{-1}\,.
\end{equation}
The variational form makes $\sfE_\alpha$ symmetric and positive, and the lattice response $\sfE_{\alpha,N}$ converges to it at each fixed $0<\alpha<1$.

\subsubsection*{(iii) The response matrix}
For $\ell_s=(\ell_s^A,\ell_s^B), \ \ell_n=0$, use $\hat\ell_j=n^{-1/2} \sum_s\ell_s e^{-2\pi ijs/n}$, with $\ell_s$ the relative charges of Section \ref{sec:2.3.2}. Restoring the replica rephasing and the two wavefunctions per copy defines 
\begin{equation}
    \ell^\sfT \sfM_{k,n}\,\ell =2\sum_{j=1}^{n-1}\,\hat \ell^{\,\dagger}_j\, \sfD_{j/n}^\dagger \sfE_{j/n}\sfD_{j/n}\,\hat\ell_j\,,\qquad \sfD_\alpha=\operatorname{diag}(\mathsf I_{k-1},e^{-i\pi \alpha}\,\mathsf I_{k-1})\,.
\end{equation}
Conjugate modes make the form real. The common charges have precision $O(1/\log N)$; Poisson resummation removes their shifted centers, giving $\sum(p^\Dir_{q,a,b})^n[1+o(1)]$. Positivity bounds the remaining relative sum by a summable Gaussian, proving \eqref{eq:TrRhoDirNeuANn}.

Keeping $q$ fixed affects only the zero replica mode; fixing $a$ also sets $\ell^A=0$ and leaves $\mathsf M_{k,n}^{BB}$. The same Gaussian and conditional-charge factors occur in the ratios \eqref{eq:RtoTheta}. Explicitly, 
\begin{align}
\begin{aligned}
\Tr\,(\rho_A^{(q)})^n&=\big(\Tr\,\rho_0^n\big)\bigg[\sum_{a,b}p^n_{a,b|q}\bigg] \Theta(0|i\eta \sfM_{k,n}) \big[1+o(1)\big]\, ,\\
\Tr\,(\rho_A^{(q,a)})^n&=\big(\Tr\,\rho_0^n\big)\bigg[\sum_{b}p^n_{b|q,a}\bigg] \Theta(0|i\eta \sfM^{BB}_{k,n}) \big[1+o(1)\big]\, .
\end{aligned}
\end{align}
The dephased moments satisfy the exact identities
\begin{align}
\begin{aligned}
\Tr\,(\cD\rho_A^{(q)})^n&=\sum_{a}p^n_{a|q}\, \Tr\,(\rho_A^{(q,a)})^n\, , \\
\Tr\,(\cD\tilde \rho_A^{(q,a)})^n&=
\big(\Tr\,\rho_0^n\big)\bigg[\sum_{b}p^n_{b|q,a}\bigg] \, .
\end{aligned}
\end{align}
Using $p_{a|q}\,p_{b|q,a}=p_{a,b|q}$ and uniform Poisson resummation in the common-charge center gives the stated cancellation at fixed integer $n$.

\subsubsection*{(iv) Comparison with the replica surface}
To compare with the replica surface, order all $A$ transfers before $B$ transfers and use the unimodular cycle map $\mathsf U=\operatorname{diag}(\sfL_{n-1}^{-\sfT}\otimes \sfL_{k-1},\mathsf I_g)$, with $\sfL$ the cumulative matrix above. The harmonic field with these periods has the same minimizing energy. Writing the period matrix of the replica surface as $\Omega=\mathsf R+i\mathsf Y$, with $\mathsf R$ and $\mathsf Y$ real, the period construction of \cite{Coser:2013qda} gives
\begin{equation}\label{eq:Mk,n}
    \sfM_{k,n}=\mathsf U^\sfT \begin{pmatrix}
       \mathsf  Y+\mathsf R\,\mathsf Y^{-1}\mathsf R &\ \mathsf R\,\mathsf Y^{-1}\\
        \mathsf Y^{-1}\mathsf R &\ \mathsf Y^{-1}
    \end{pmatrix}\mathsf U\,,\qquad \prod_{j=1}^{n-1}\mathcal{J}_{j/n}=(\det \mathsf Y)|\Theta(0|\Omega)|^4\,.
\end{equation}
Partial Poisson resummation gives
\begin{equation}
    \cF_{k,n}^\Dir(\eta)=\frac{
\Theta\!\left(0\middle|\,
\begin{matrix}
i\eta \,\mathsf Y &\mathsf  R\\
\mathsf R & i\eta^{-1}\mathsf Y
\end{matrix}\right)
}{
\left|\Theta(0|\Omega)\right|^2
}=\cF^\Neu_{k,n}(\eta)\, .
\end{equation}
Exchanging the two integer vectors  gives T-duality
\begin{equation}
    \Theta(0|i\eta^{-1}\mathsf M_{k,n})=\eta^g\,\Theta(0|i\eta \mathsf M_{k,n})\, .
\end{equation}

\subsubsection*{(v) The Gaussian core}

The neutral part of the moments is the Gaussian core. Its spectrum follows from the scattering construction of Appendix \ref{app:A.2.}, now extended to $k$ intervals. The relevant Riemann--Hilbert problem has the jumps of \textbf{(ii)} at $\alpha=i\omega$, with neutrality imposed on each connected component.

The rational functions of Appendix \ref{app:A.2.} generalize to 
\begin{equation}
    r_+(z)=\frac{\cP_+(z)}{\mathcal U(z)}+\frac{\cQ_+(z)}{\mathcal V(z)}+\ell_+\frac{\mathcal R'(z)}{\mathcal R(z)}\,,
    \qquad
    r_-(z)=\frac{\cP_-(z)}{\mathcal V(z)}+\frac{\cQ_-(z)}{\mathcal U(z)}+\ell_-\frac{\mathcal R'(z)}{\mathcal R(z)}\,,
\end{equation}
where $\cP_\pm$ and $\cQ_\pm$ are polynomials of
degree at most $k-2$. The $2k-2$ independent neutrality constraints take the same form as \eqref{eq:period_constraint}, now with the coefficient vectors of these polynomials. Using the same endpoint wave basis as in Appendix \ref{app:A.2.}, we obtain
\begin{equation}\label{eq:J_alpha}
    \det\sfS_\mathrm{bulk}(\omega)
    =-\frac{\det\Pi_{i\omega}}{\det\Pi_{-i\omega}}
    =-\frac{\mathcal J_{i\omega}}{\mathcal J_{-i\omega}}\,.
\end{equation}

Combining the bulk scattering determinant with the endpoint reflections, and using the $k$-interval form of the identity of Appendix \ref{app:A.2.},
\begin{equation}
    \pi \Lambda=k\log (4e^{\gamma_\mathrm E}N)-\frac{1}{2}\sum_\mathsf{e} \log[\pi (1+\mathsf e^2)g_\mathsf{e}],
\end{equation}
we obtain the $k$-interval generalization of \eqref{eq:SumTheta}:
\begin{equation}
    \sum_{j=1}^{2k} \theta_j(\omega)=\pi+4\pi \Lambda\omega- 4k \varphi(\omega)+2\Im \log  \frac{\mathcal J_{i\omega}}{\cJ_0}\,.
\end{equation}
As in Appendix \ref{app:A.2.}, we have $\Pi_{-i\omega}^{-1}\Pi_{i\omega} \to-\mathsf I_{2k-2}$ as $\omega\to0$.
The eigenvalues of $\mathsf R_\mathrm{edge}\mathsf S_\mathrm{bulk}$ at zero frequency are thus $-1$ once and $+1$ with multiplicity $2k-1$. Neglecting the phase corrections defines the reference frequencies $k(r-\frac12)/\Lambda$ in one channel and $kr/\Lambda$ in the remaining $2k-1$ channels, with $r\geq1$.

Define the one-oscillator R\'enyi entropy and endpoint correction by
\begin{equation}
    s_n(\omega)=\frac{n\log (1-e^{-2\pi \omega})-\log (1-e^{-2\pi n\omega})}{1-n}\, ,\qquad
    \varsigma_{n}=\frac{2}{\pi}\int_0^\infty d\omega\ s'_n(\omega)\varphi(\omega)\, ,
\end{equation}
where
\begin{equation}
s'_n(\omega)=\frac{\pi n}{1-n}\big[\coth(\pi\omega)-\coth(\pi n\omega)\big]\,.
\end{equation}
The discrete reference towers and common charges give
\begin{equation}
\begin{aligned}
    &S_{n,\mathrm{ref}}=\frac{n+1}{6n}\pi\Lambda-\frac{2k-1}{2}\log \frac{\Lambda}{k}-\frac{1}{2}\log 2 -\frac{2k-1}{2(n-1)}\log n+o(1)\,,\\[.5em]
    &H_{n}^{\Dir/\Neu}(\mathsf{q,a,b})=\frac{2k-1}{2}\log \frac{\Lambda \eta^{\mp 1}}{2k} +\frac{1}{2}\log (2k)+ \frac{2k-1}{2(n-1)}\log n+o(1)\,.
    \end{aligned}
\end{equation}
The endpoint phase contributes $k \varsigma_{n}$. For $h(\alpha)=\log (\mathcal J_\alpha/\mathcal J_0)$, integration of $\pi [\cot(\pi \alpha) -\cot (\pi n\alpha)]h(\alpha)$ along the boundary of the strip $0<\Re \alpha<1$ gives
\begin{equation}
    -\frac{1}{\pi}\int_0^\infty  d\omega \ s'_n(\omega)\Im h(i\omega)=\frac{1}{2(n-1)}\sum_{j=1}^{n-1} h(j/n)\,.
\end{equation}
The logarithm is continued from real $\alpha$; $h(1-\alpha)=h(\alpha)$ combines the vertical sides, $h(0)=h(1)=0$ removes the endpoint terms, and the cotangent difference suppresses the horizontal sides. This uses fixed integer $n$, not replica continuation.

The $\log \Lambda$ and $\log n$ terms cancel. Using $\mathcal J_0=k/2^{k-1}$ and the compact sums gives

\begin{equation}\label{eq:SnDirNeuA}
\begin{aligned}
S_n^{\Dir/\Neu} (A)&=\frac{n+1}{6n}\pi \Lambda\mp \frac{2k-1}{2}\log \eta -\frac{k}{2}\log 2 +k\varsigma_{n}\\
&\qquad+\frac{1}{2(n-1)}\sum_{j=1}^{n-1}\log \mathcal{J}_{j/n}-\frac{1}{n-1}\log \Theta(0|i\eta^{\pm 1} \sfM_{k,n})+o(1)\, .
\end{aligned}
\end{equation}
Subtracting the single-interval terms for the $k$ intervals gives \eqref{eq:Fkn} and \eqref{eq:SnDirNeu(A)}.
At $n\to 1$, $s_n'\to s'$, and the left side of the strip identity becomes
\begin{equation}
-\frac{1}{\pi}\int_0^\infty d\omega\ s'(\omega) \Im \log \frac{\cJ_{i\omega}}{\cJ_0}=-\frac{i}{2}\int_{-\infty}^\infty d\omega\ \frac{\pi \omega}{\sinh^2(\pi \omega)} \log \frac{\cJ_{i\omega}}{\cJ_0}\,,
\end{equation}
the last term of the Gaussian core in Section~\ref{sec:2.3.3}. For $k=2$ it is $-C(\X)-C(1-\X)$ of Appendix~\ref{app:A.2.}.

\subsection{Displacement kernel}\label{app:A.4}
In this appendix, we derive the displacement kernel $\cW$ and the traces of products of displaced Gaussian states used in Section \ref{sec:largeEta}. Both follow from the core modes of Appendix~\ref{app:A.2.} and the charge response $\sfE_\alpha$ of Appendix \ref{app:A.3} \textbf{(ii)}, now at complex frequency $\alpha=\frac{1}{2}+\frac{iu}{\pi}$.

Let
$\delta c_A=c_A^{q,a,b+1}-c_A^{q,a,b}$ denote the displacement of the core produced by a unit transfer across $B_1$. Normalize the core modes by $f_r^\sfT\sfQ f_{r'}=\delta_{r,r'}$ and set $d_r=f_r^\sfT \sfQ (\delta c_A)$, so that $d_r$ is the component of $\delta c_A$ on the core mode $f_r$ of frequency $\omega_r$. Evaluating the charge response in the core-mode basis gives
\begin{equation}
\begin{gathered}
    \frac{1}{4\pi^2}\sum_r\frac{d_r^2\coth^2(\pi\omega_r)}{\coth^2(\pi\omega_r)-\tanh^2 u}=\sfE_{\frac{1}{2}+\frac{iu}{\pi},N}^{BB}- \sfE_{0,N}^{BB}\,.
\end{gathered}
\end{equation}
Taking the Fourier transform of the above spectral sum therefore gives
\begin{equation}
\begin{aligned}
    &\frac{1}{4\pi}\sum_r \frac{d_r^2\coth(\pi\omega_r)}{\coth[\pi\omega_r(\frac12+\frac{it}{\pi})]+\coth[\pi\omega_r(\frac12-\frac{it}{\pi})]}
    \\[.5em]
    &\,=
    \cosh t \int_0^\infty du\ \frac{ \cos(2tu/\pi)}{\cosh^3 u} \left(\sfE_{\frac{1}{2}+\frac{iu}{\pi},N}^{BB}- \sfE_{0,N}^{BB}\right)\,.
\end{aligned}
\end{equation}
Substituting $\sfE_\alpha^{BB}=\sin(\pi\alpha) \frac{F_\alpha(\X)}{F_\alpha(1-\X)}$ %
gives the continuum limit \eqref{eq:W1-X(t)}.
Since $0\le \frac{\coth^2(\pi\omega_r)}{\coth^2(\pi\omega_r)-\tanh^2 u}\le\cosh^2 u$, the integrand is bounded by a constant times $\operatorname{sech} u$, and the continuum limit can be taken inside the integral.

More generally, for  $\sum_js_j=1$, $\sum_jm_j=0$, $\Re s_j>0$, Gaussian contraction yields
\begin{equation}
    \Tr \Bigg(\prod_j \rho_0^{s_j} T_b^{m_j}\Bigg)=\exp \left[\frac{\eta}{2\pi} \sum_{j<\ell} m_j m_\ell \sum_r  \frac{d_r^2\coth (\pi\omega_r)}{\coth (\pi\omega_r\sigma_{j\ell})+\coth (\pi\omega_r(1-\sigma_{j\ell}))}\right]\,,
\end{equation}
where $\sigma_{j\ell}=s_{j+1}+\cdots+s_\ell$. %
Setting $t=i\pi (\frac12-\sigma_{j\ell})$ gives \eqref{eq:Tr(prodRho0Tm)}.%

\section{Newton series for entropy numerics}\label{app:B}
The replica expression determines $\cF_n(\eta,\X)$ for every integer $n\ge 2$, but in general does not give a convenient continuation $n\to 1$. To obtain the numerical values for the universal correction $f(\eta,\X)$ that we use as figure benchmarks throughout the paper, we use a Newton-series interpolation inspired by the method of \cite{DHoker:2020bcv}. Their starting point is the elementary expansion of $-\log \rho$ for a normalized density matrix $\rho$, which gives
\begin{equation}\label{eq:S(rho)Dong}
    S(\rho)=\sum_{m=1}^{\infty} \frac{1}{m}\,\Tr\big[\rho(1-\rho)^m\big]=\sum_{m=1}^\infty \frac{1}{m}\,\sum_{j=0}^m(-1)^j \binom{m}{j} \Tr\, \rho^{j+1}\,.
\end{equation}
The first expression has nonnegative terms and converges to $S(\rho)$ whenever the entropy is finite. Thus, the entropy can be reconstructed from integer moments without continuing the replica index explicitly. The same paper also used a related prescription for the two-interval mutual information, supporting it with numerical tests. \cite{DeNobili:2015dla} also used rational interpolation of the Rényi data to estimate the von Neumann limit.

\begin{figure}[h!]
    \centering
    \includegraphics[width=0.6\linewidth]{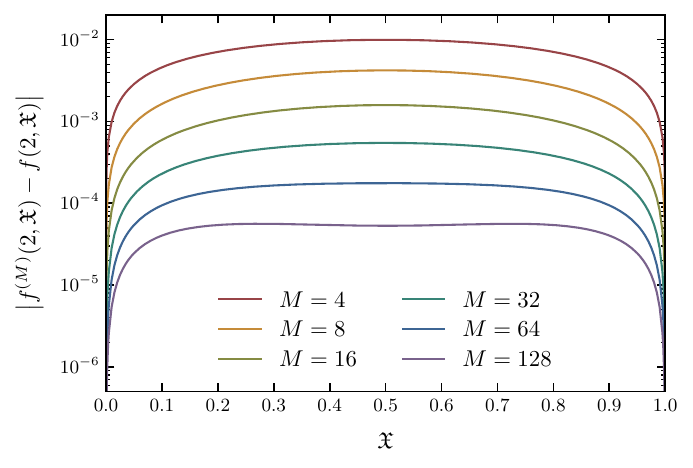}
    \caption{Benchmark of the Newton series at $\eta=2$. The absolute error of the $M$-term estimate $f^{(M)}(2,\X)$ relative to the exact result \eqref{eq:f(2,X)} is shown as a function of $\X$ for various truncation orders $M$.}
    \label{fig:eta2newton}
\end{figure}

For our purposes, it is more efficient to interpolate the compactification-dependent factor itself. Since $\cF_1=1$ and $f(\eta,\X)=\partial_n\log \cF_n(\eta,\X)\big|_{n=1}$, this avoids both the nonuniversal normalization of the Rényi moments and the subtraction of single-interval entropies. Recall that the Newton expansion of a function specified at consecutive integers is obtained by taking successive finite differences. Applied here, it reads
\begin{equation}\label{eq:logFnNewton}
    \log \cF_n(\eta,\X)=\sum_{m=0}^\infty \binom{n-1}{m} \sum_{j=0}^m\, (-1)^{m-j} \binom{m}{j} \log \cF_{j+1} (\eta,\X)\,.
\end{equation}
For every positive integer $n$, the series terminates and reproduces the known replica data exactly. Integer values alone do not fix the continuation, so using the series near $n=1$ is an extrapolation. Using $\partial_n \binom{n-1}{m}\big|_{n=1}=(-1)^{m-1}/m$ for $m\ge 1$, we arrive at the practical $M$-term estimate
\begin{equation}
    f^{(M)}(\eta,\X)=-\sum_{m=1}^M \frac{1}{m}\,\sum_{j=0}^m\,(-1)^j \binom{m}{j} \log \cF_{j+1}(\eta,\X)\,,
\end{equation}
such that
\begin{equation}\label{eq:f_eta=limfK}
    f(\eta,\X)=\lim_{M\to \infty}\, f^{(M)}(\eta,\X)\,.
\end{equation}
This equality requires the Newton interpolant to agree with the physical continuation near $n=1$, with termwise differentiation allowed. Unlike \eqref{eq:S(rho)Dong}, the terms in \eqref{eq:logFnNewton} are not manifestly positive, so the density matrix convergence argument does not prove \eqref{eq:f_eta=limfK}. 
Rather than establishing convergence analytically, we benchmark the truncated Newton series against the exact result at $\eta=2$ to provide numerical support for its application to other values of $\eta$.
Figure~\ref{fig:eta2newton} shows the absolute error of $f^{(M)}(2,\X)$, computed using the finite-product formula \eqref{eq:F2_finite}.
The error decreases steadily as $M$ increases.

\section{A special decompactification crossover}\label{app:C}

We report another exact result, which emerges if we separate the two intervals while approaching decompactification. At fixed radius, the mutual information vanishes as $\X \to 0$. However, increasing $\eta$ makes the compact operators lighter, so their correlations decay more slowly. We can balance these effects by taking $\eta\to \infty, \, \X\to 0$, with $t=\log (1/\X)/\eta \,>0$ held fixed. This limit captures a nontrivial regime in which the intervals become infinitely separated, yet their mutual information retains a finite contribution from the compactification-dependent spectrum.

At small $\X$, the hypergeometric functions appearing in the definition of the replica period matrix \eqref{eq:Gamma_n} simplify to 
\begin{equation}
    \frac{F_{j/n}(1-\X)}
{F_{j/n}(\X)}
=\frac{\sin(\pi j/n)}{\pi}\log(1/\X)+O(1)\,.
\end{equation}
The sum defining $\Gamma_n$ therefore reduces to a discrete Fourier transform of $\sin^2(\pi j/n)$, which can be evaluated to give
\begin{equation}
    (\eta^{-1}\Gamma_n(\X))_{r,s}\ \rightarrow\ \frac{it}{2\pi}(2\delta_{r,s}-\delta_{r,s+1}-\delta_{r,s-1})\,.
\end{equation}
In $\cF_n(\eta,\X)=\Theta(0|\eta\Gamma_n)\Theta(0|\eta^{-1}\Gamma_n)/\Theta(0|\Gamma_n)^2$, the matrices $\Gamma_n$ and $\eta\Gamma_n$ both diverge in this limit, so their theta functions tend to one. Only $ \Theta(0|\eta^{-1}\Gamma_n)$ survives. The surviving quadratic form is that of the $A_{n-1}$ root lattice,
$\{ q\in\mathbb Z^n:
    \sum_{j=1}^{n}q_j=0\}$.
With $q_j=m_j-m_{j-1}$ and $m_0=m_n=0$,
\begin{equation}
    m^\sfT (2\delta_{r,s}-\delta_{r,s+1}-\delta_{{r,s-1}})\,m=\sum_{j=1}^nq_j^2\,,
\end{equation}
so 
\begin{equation}
    \cF_n(\eta,\X)\ \rightarrow\ \sum_{
    q\in A_{n-1}
}
\exp\!\Bigg(\!
-\frac{t}{2}
\sum_{j=1}^n q_j^2
\Bigg)\,.
\end{equation}
The constraint can be imposed with $\delta_{\sum_jq_j,0}=\int_0^{2\pi}\!\frac{d\theta}{2\pi}\,e^{i\theta\sum_jq_j}$, after which the sums over $q_j$ factorize. This gives
\begin{equation}
    \cF_n(\eta,\X)\ \rightarrow\  \int_0^{2\pi} \frac{d\theta}{2\pi} \ \vartheta_3\!\left(\frac{\theta}{2\pi};e^{-t/2}\right)^n\,.
\end{equation}
The theta function is positive for $t>0$, and the integral equals one at $n=1$, giving a direct continuation in $n$. Taking $\partial_n\log \cF_n|_{n=1}$ then yields the limiting mutual information
\begin{equation}
    \lim_{\substack{\eta\to \infty \\ \X=e^{-\eta t}}}f(\eta,\X)=\int_0^{2\pi}\frac{d\theta}{2\pi}\  \vartheta_3\!\left(\frac{\theta}{2\pi};e^{-t/2}\right)\log \vartheta_3\! \left(\frac{\theta}{2\pi};e^{-t/2}\right)\,.
\end{equation}
The physical significance of this crossover limit comes from the competition between the increasing separation of the intervals and the increasing compactification radius. The compact boson has vertex operators $e^{ip\phi}$ with scaling dimension $\Delta_p=p^2/2\eta$ and $p\in \Z$. As $\eta\to \infty$ these dimensions approach zero, while the increasing separation suppresses their contributions through powers of $\X$. Holding $t=\log (1/\X)/\eta$ fixed balances these two effects, since $\X^{\Delta _p}=e^{-tp^2/2}$ remains finite for every fixed $p$. At large $t$, the nonzero-charge contributions are strongly suppressed and the limiting mutual information decays as $e^{-t}$. For small $t$, many charges contribute, producing a logarithmic growth of the mutual information as $\frac{1}{2}\log(2\pi/et)$. This small-$t$ form is the decompactified answer $\frac{1}{2}\log \eta+C(\X)+C(1-\X)$ of Section \ref{sec:2.4}, evaluated on the same curve. As $\X\to 0$, $C(\X)=O(\X)$ and $C(1-\X)=-\frac{1}{2}\log\log(1/\X)+\frac{1}{2}\log(2\pi/e)+o(1)$, so the decompactified answer tends to $\frac{1}{2}\log(2\pi/et)$ at every fixed $t$. At fixed $\eta$, it instead decreases without bound as $\X\to 0$, whereas $f(\eta,\X)\to 0$; the compactness correction $\Delta_\mathrm{cpt}$ cuts off this double-logarithmic divergence.

\bibliographystyle{JHEP}
\bibliography{biblio}
\end{document}